\RequirePackage{etoolbox}
\newtoggle{arxiv}
\toggletrue{arxiv}
\pdfoutput=1
\RequirePackage{etoolbox}

\providetoggle{review}       %
\providetoggle{conference}   %
\providetoggle{arxiv}        %
\providetoggle{edit}         %

\newtoggle{editnotes}        %
\newtoggle{editchanges}      %
\newtoggle{editlists}        %
\newtoggle{editkl}           %

  \documentclass[acmsmall,nonacm]{acmart}
\setcopyright{none}
\renewcommand\footnotetextcopyrightpermission[1]{}
\AtBeginDocument{}

\usepackage{stmaryrd}   %
\usepackage{amsmath}
\usepackage{amsfonts}
\usepackage{amsthm}
\usepackage{mathtools}  %
\usepackage[table]{xcolor}
\usepackage{hhline}%
\usepackage{tikz}       %
\usetikzlibrary{arrows.meta, calc} %
\usepackage{subcaption} %
\usepackage[most]{tcolorbox} %
\newtcolorbox{rulesbox}[1][]{sharp corners, colback=black!3, colframe=black!60,
  boxrule=.4pt, left=1mm, right=1mm, #1} %
\usepackage{fnpos}\makeFNbelow %
\usepackage{imakeidx}\makeindex[noautomatic,title=Index] %

\usepackage{hyperref}
\usepackage[nosort]{cleveref}
\MakeRobust{\ref}%

\newtheorem{theorem}{Theorem}
\newtheorem{lemma}[theorem]{Lemma}
\newtheorem{proposition}[theorem]{Proposition}
\newtheorem{corollary}[theorem]{Corollary}
\newtheorem{definition}[theorem]{Definition}
\newtheorem{hypothesis}[theorem]{Hypothesis}
\newtheorem*{claim}{Claim} %
\NewDocumentEnvironment{claimproof}{}{\begin{proof}[Proof of the claim]}{\end{proof}}
\newcommand{\restatedname}{}
\newtheorem*{restatedthm}{\restatedname}
\NewDocumentEnvironment{restated}{o m m}{\renewcommand{\restatedname}{\Cref{#2}}\IfValueTF{#1}{\begin{restatedthm}[#1, \cref{#3}]}{\begin{restatedthm}[\cref{#3}]}}{\end{restatedthm}}
\NewDocumentEnvironment{restatedbody}{o m}{\renewcommand{\restatedname}{\Cref{#2}}\IfValueTF{#1}{\begin{restatedthm}[#1]}{\begin{restatedthm}}}{\end{restatedthm}}
\NewDocumentCommand{\savestatement}{m +m}{\csgdef{ynstmt@#1}{#2}#2}
\NewDocumentCommand{\restatestatement}{m m}{\begin{restated}{#1}{#2}\begingroup\renewcommand{\label}[1]{}\csname ynstmt@#1\endcsname\endgroup\end{restated}}
\theoremstyle{remark}
\newtheorem{remark}[theorem]{Remark}
\newtheorem{example}[theorem]{Example}

\NewDocumentCommand{\fullcrefnames}{}{%
  \crefname{theorem}{Theorem}{Theorems}\crefname{proposition}{Proposition}{Propositions}\crefname{lemma}{Lemma}{Lemmas}%
  \crefname{corollary}{Corollary}{Corollaries}\crefname{definition}{Definition}{Definitions}\crefname{remark}{Remark}{Remarks}%
  \crefname{appendix}{Appendix}{Appendices}}
\NewDocumentCommand{\abbrevcrefnames}{}{%
  \crefname{theorem}{Thm.\@}{Thms.\@}\crefname{proposition}{Prop.\@}{Props.\@}\crefname{lemma}{Lem.\@}{Lems.\@}%
  \crefname{corollary}{Cor.\@}{Cors.\@}\crefname{definition}{Def.\@}{Defs.\@}\crefname{remark}{Rem.\@}{Rems.\@}%
  \crefname{appendix}{App.\@}{Apps.\@}}
\fullcrefnames
\crefname{hypothesis}{Hypothesis}{Hypotheses}
\crefname{example}{Example}{Examples}
\crefname{section}{\S}{\S\S}
\crefname{figure}{Fig.\@}{Figs.\@}
\crefname{table}{Table}{Tables}
\crefname{footnote}{Footnote}{Footnotes}
\AddToHook{env/figure/begin}{\abbrevcrefnames}
\AddToHook{env/table/begin}{\abbrevcrefnames}
\AddToHook{cmd/@makecaption/before}{\fullcrefnames}
\makeatletter
\def\pdfcref#1{\ifcsname r@#1@cref\endcsname\expandafter\pdfcref@a\csname r@#1@cref\endcsname\else ??\fi}
\def\pdfcref@a#1{\expandafter\pdfcref@b#1}
\def\pdfcref@b#1#2{\pdfcref@c#1\@nil}
\def\pdfcref@c[#1][#2][#3]#4\@nil{\csname cref@#1@name\endcsname\space#4}
\makeatother
\makeatletter
\def\pdfsup#1{\textasciicircum\pdfsup@a#1\@nil}
\def\pdfsup@a#1#2\@nil{\ifx\relax#2\relax#1\else(#1#2)\fi}
\makeatother
\newcommand{\crefaliashook}[1]{\AddToHook{env/#1/begin}{\crefalias{theorem}{#1}}}
\forcsvlist{\crefaliashook}{theorem,proposition,lemma,corollary,definition,hypothesis,remark,example}

\usepackage[xcolor, cleveref, notion, quotation, electronic]{knowledge}
\knowledgeconfigure {visible anchor points=false}

\knowledgedefault{index}
\ExplSyntaxOn
\clist_new:N \g__yn_index_basic_clist
\clist_new:N \g__yn_index_text_clist
\clist_new:N \g__yn_index_nolocal_clist
\clist_new:N \g__yn_index_hide_clist
\prop_new:N \g__yn_index_args_prop
\prop_new:N \g__yn_index_disp_prop
\prop_new:N \g__yn_index_desc_prop
\prop_new:N \g__yn_index_sort_prop
\prop_new:N \g__yn_index_cat_prop
\int_new:N \g__yn_index_catpos_int
\int_new:N \g__yn_index_pos_int
\tl_new:N \g__yn_index_cat_tl
\seq_new:N \g__yn_index_indents_seq
\str_new:N \l__yn_index_def_str
\tl_new:N \l__yn_index_pos_tl
\tl_new:N \l__yn_index_indent_tl
\keys_define:nn { yn/index }
  {
    basic .code:n = \clist_gput_right:NV \g__yn_index_basic_clist \l__yn_index_def_str ,
    text  .code:n = \clist_gput_right:NV \g__yn_index_text_clist \l__yn_index_def_str ,
    stay  .code:n = \clist_gput_right:NV \g__yn_index_nolocal_clist \l__yn_index_def_str ,
    arg   .code:n = \prop_gput:NVn \g__yn_index_args_prop \l__yn_index_def_str {#1} ,
    show  .code:n = \prop_gput:NVn \g__yn_index_disp_prop \l__yn_index_def_str {#1} ,
    desc  .code:n = \prop_gput:NVn \g__yn_index_desc_prop \l__yn_index_def_str {#1}
  }
\keys_define:nn { knowledge~directives }
  {
    basic .code:n = \clist_gput_right:Nx \g__yn_index_basic_clist { \tl_to_str:V \knowledge_knowledge_key_tl } ,
    stay  .code:n = \clist_gput_right:Nx \g__yn_index_nolocal_clist { \tl_to_str:V \knowledge_knowledge_key_tl } ,
    noindex .code:n = \clist_gput_right:Nx \g__yn_index_hide_clist { \tl_to_str:V \knowledge_knowledge_key_tl }
  }
\cs_new:Npn \__yn_index_pad:n #1
  { \int_compare:nNnT {#1} < { 100 } { 0 } \int_compare:nNnT {#1} < { 10 } { 0 } \int_eval:n {#1} }
\prop_new:N \g__yn_index_cattitle_prop
\clist_new:N \g__yn_index_headings_clist
\NewDocumentCommand \indexcategory { m }
  {
    \int_gincr:N \g__yn_index_catpos_int
    \int_gzero:N \g__yn_index_pos_int
    \str_gclear:N \g__yn_index_last_str
    \tl_gset:Nx \g__yn_index_cat_tl { \__yn_index_pad:n { \g__yn_index_catpos_int } }
    \prop_gput:NVn \g__yn_index_cattitle_prop \g__yn_index_cat_tl {#1}
    \str_if_eq:nnT {#1} { Others } { \tl_gset_eq:NN \g__yn_index_cat_misc_tl \g__yn_index_cat_tl }
  }
\str_new:N \g__yn_index_last_str
\tl_new:N \g__yn_index_last_tl
\cs_new_protected:Npn \__yn_index_file:n #1
  {
    \tl_if_empty:NF \g__yn_index_cat_tl
      {
        \str_set:Nn \l__yn_index_def_str {#1}
        \int_gincr:N \g__yn_index_pos_int
        \prop_gput:NVV \g__yn_index_cat_prop \l__yn_index_def_str \g__yn_index_cat_tl
        \tl_set:Nx \l__yn_index_pos_tl { \__yn_index_pad:n { \g__yn_index_pos_int } }
        \prop_gput:NVV \g__yn_index_sort_prop \l__yn_index_def_str \l__yn_index_pos_tl
        \str_gset_eq:NN \g__yn_index_last_str \l__yn_index_def_str
        \tl_gclear:N \g__yn_index_last_tl
      }
  }
\NewDocumentCommand \indexsymbol { m m }
  {
    \exp_args:Nx \__yn_index_file:n { \cs_to_str:N #1 }
    \str_set:Nx \l__yn_index_def_str { \cs_to_str:N #1 }
    \keys_set:nn { yn/index } {#2}
    \tl_gset:Nn \g__yn_index_last_tl {#1}
  }
\NewDocumentCommand \beginindexindent { }
  {
    \str_if_empty:NTF \g__yn_index_last_str
      { \msg_error:nn { yn/index } { indent-no-entry } }
      {
        \tl_if_empty:NTF \g__yn_index_last_tl
          { \tl_set:Nx \l_tmpa_tl { \tl_to_str:V \g__yn_index_last_str } }
          {
            \exp_after:wN \__yn_index_display:N \g__yn_index_last_tl
            \tl_set:Nx \l_tmpa_tl
              {
                \exp_not:N \ensuremath { \exp_not:V \l_tmpb_tl }
                \prop_if_in:NVT \g__yn_index_desc_prop \g__yn_index_last_str %
                  { \exp_not:N \ynidxdesc { \prop_item:NV \g__yn_index_desc_prop \g__yn_index_last_str } }
              }
          }
        \seq_gpush:Nx \g__yn_index_indents_seq
          { { \exp_not:V \g__yn_index_cat_tl } { \int_use:N \g__yn_index_pos_int } }
        \tl_gset:Nx \g__yn_index_cat_tl
          {
            \exp_not:V \g__yn_index_cat_tl \__yn_index_pad:n { \g__yn_index_pos_int }
            @ \exp_not:V \l_tmpa_tl !
          }
        \int_gzero:N \g__yn_index_pos_int
      }
  }
\msg_new:nnn { yn/index } { indent-no-entry }
  { \token_to_str:N \beginindexindent \ needs~an~entry~(\token_to_str:N \indexsymbol \ or~\token_to_str:N \knowledge)~before~it. }
\NewDocumentCommand \endindexindent { }
  {
    \seq_gpop:NN \g__yn_index_indents_seq \l__yn_index_indent_tl
    \exp_last_unbraced:NV \__yn_index_endindent:nn \l__yn_index_indent_tl
  }
\cs_new_protected:Npn \__yn_index_endindent:nn #1 #2
  { \tl_gset:Nn \g__yn_index_cat_tl {#1} \int_gset:Nn \g__yn_index_pos_int {#2} }
\cs_new_eq:NN \__yn_index_kl_process:nn \knowledge_knowledge_process:nn
\cs_gset:Npn \knowledge_knowledge_process:nn #1 #2
  {
    \__yn_index_kl_process:nn {#1} {#2}
    \bool_if:NF \knowledge_knowledgestyle_bool
      { \tl_if_in:nnF {#2} { synonym } { \__yn_index_file:n {#1} } }
  }
\AtBeginDocument { \tl_gclear:N \g__yn_index_cat_tl }
\DeclareRobustCommand{\ynidxdesc}[1]{\ (#1)}
\cs_new_protected:Npn \ynidxcat #1 #2 \ynidxnopage #3
  { \mode_if_vertical:T { \addvspace { 0.5 \baselineskip plus 2pt } } \textbf{#1} \par \nobreak }
\cs_new_protected:Npn \ynidxnopage #1 { }
\cs_set_protected:cpn { @idxitem } { \par \hangindent 20pt }
\cs_set_protected:Npn \subitem { \par \hangindent 30pt \hspace*{10pt} }
\cs_set_protected:Npn \subsubitem { \par \hangindent 40pt \hspace*{20pt} }
\DeclareRobustCommand{\ynidxapx}{\ (only~in~appendices)} %
\int_new:N \l__yn_index_args_int
\tl_new:N \l__yn_index_args_tl
\cs_new_protected:Npn \__yn_index_display:N #1
  {
    \prop_get:NeNTF \g__yn_index_args_prop { \cs_to_str:N #1 } \l__yn_index_args_tl
      { \tl_set:Nx \l__yn_index_args_tl { { \exp_not:V \l__yn_index_args_tl } } }
      {
        \tl_set:Nx \l_tmpa_tl { \cs_parameter_spec:N #1 }
        \int_set:Nn \l__yn_index_args_int { 0 }
        \regex_count:nVN { \# } \l_tmpa_tl \l__yn_index_args_int
        \tl_set:Nx \l__yn_index_args_tl
          { \prg_replicate:nn { \l__yn_index_args_int } { { \exp_not:N \ensuremath { \exp_not:N \cdot } } } }
      }
    \prop_get:NeNF \g__yn_index_disp_prop { \cs_to_str:N #1 } \l_tmpb_tl
      { \tl_set:Nx \l_tmpb_tl { \exp_not:N #1 \exp_not:V \l__yn_index_args_tl } }
    \exp_args:NNx \clist_if_in:NnT \g__yn_index_text_clist { \cs_to_str:N #1 }
      { \tl_set:Nx \l_tmpb_tl { \exp_not:N \text { \exp_not:V \l_tmpb_tl } } }
  }
\tl_new:N \g__yn_index_cat_misc_tl
\tl_gset:Nn \g__yn_index_cat_misc_tl { 900 }
\prop_gput:Nnn \g__yn_index_cattitle_prop { 900 } { Others }
\bool_new:N \l__yn_index_skip_bool
\bool_new:N \g__yn_index_basic_bool

\cs_new_protected:Npn \__yn_index_check:n #1
  {
    \bool_set_false:N \l__yn_index_skip_bool
    \exp_args:NNx \clist_if_in:NnT \g__yn_index_hide_clist { \tl_to_str:n {#1} }
      { \bool_set_true:N \l__yn_index_skip_bool }
    \bool_if:NT \g__yn_index_basic_bool
      {
        \exp_args:NNx \clist_if_in:NnT \g__yn_index_basic_clist { \tl_to_str:n {#1} }
          { \bool_set_true:N \l__yn_index_skip_bool }
      }
  }
\tl_new:N \l__yn_index_entry_tl
\tl_if_exist:NF \l_tmpc_tl { \tl_new:N \l_tmpc_tl }
\cs_set:Npn \knowledge_index:nn #1 #2 { \bool_if:NF \g__yn_index_off_bool { \__yn_index:nw {#1} #2 \q_stop } }
\cs_new_protected:Npn \__yn_index_heading:n #1
  {
    \tl_set:Nx \l_tmpa_tl { \tl_range:Nnn \l__yn_index_entry_tl { 1 } { 3 } }
    \clist_if_in:NVF \g__yn_index_headings_clist \l_tmpa_tl
      {
        \clist_gput_right:NV \g__yn_index_headings_clist \l_tmpa_tl
        \tl_set:Nx \l_tmpb_tl
          {
            \exp_not:V \l_tmpa_tl 000 @ \exp_not:N \ynidxcat
              { \exp_not:e { \prop_item:NV \g__yn_index_cattitle_prop \l_tmpa_tl } } | ynidxnopage
          }
        \exp_args:NnV \__yn_index_emit_aux:nn {#1} \l_tmpb_tl
      }
  }
\cs_new_protected:Npn \__yn_index_emit:nV #1 #2
  {
    \__yn_index_heading:n {#1}
    \regex_replace_once:nnN { \|\s*\Z } { \|hyperpage } #2
    \exp_args:NnV \__yn_index_emit_aux:nn {#1} #2
  }
\cs_new_protected:Npn \__yn_index_emit_aux:nn #1 #2
  { \tl_if_empty:nTF {#1} { \index {#2} } { \index [{#1}] {#2} } }
\prop_new:N \g__yn_index_secs_prop
\str_new:N \l__yn_index_key_str
\tl_new:N \l__yn_index_sec_tl
\tl_const:Nn \c__yn_index_cat_local_tl { 91@\textbf{Notions~used~in~a~single~section}! }
\bool_new:N \g__yn_index_off_bool
\AddToHook{env/theindex/begin}{ \bool_gset_true:N \g__yn_index_off_bool }
\AddToHook{cmd/@starttoc/before}{ \bool_gset_true:N \g__yn_index_off_bool }
\AddToHook{cmd/@starttoc/after}{ \bool_gset_false:N \g__yn_index_off_bool }
\cs_new_protected:Npn \ynidxsec #1 #2 #3
  {
    \prop_get:NnNTF \g__yn_index_secs_prop {#1} \l_tmpa_tl
      {
        \clist_if_in:NnF \l_tmpa_tl { #2 / #3 }
          { \prop_gput:Nnx \g__yn_index_secs_prop {#1} { \exp_not:V \l_tmpa_tl , \exp_not:n { #2 / #3 } } }
      }
      { \prop_gput:Nnn \g__yn_index_secs_prop {#1} { #2 / #3 } }
  }
\cs_new:Npn \__yn_index_secsort:
  { \int_compare:nNnTF { \value{section} } < { 10 } { 0 } { } \arabic{section} }
\cs_new_protected:Npn \__yn_index_record_split:w #1 / #2 \q_stop
  { \exp_args:Nc \iow_now:Nx { @auxout } { \token_to_str:N \ynidxsec { \l__yn_index_key_str } { \exp_not:n {#1} } { \exp_not:n {#2} } } }
\cs_new_protected:Npn \__yn_index_record:
  {
    \str_if_eq:eeTF { \thesection } { \arabic{section} }
      { \tl_set:Nx \l__yn_index_sec_tl { 0 - \__yn_index_secsort: / \exp_not:N \S \c_space_tl \thesection } }
      { \tl_set:Nx \l__yn_index_sec_tl { 1 - \__yn_index_secsort: / Appendix \c_space_tl \thesection } }
    \int_compare:nNnT { \value{section} } > { 0 }
      { \exp_last_unbraced:NV \__yn_index_record_split:w \l__yn_index_sec_tl \q_stop }
  }
\tl_new:N \l__yn_index_secs_tl
\seq_new:N \l__yn_index_secs_seq
\cs_new_protected:Npn \__yn_index_localise:N #1
  {
    \exp_args:NNV \clist_if_in:NnF \g__yn_index_nolocal_clist \l__yn_index_key_str
      {
        \prop_get:NVNT \g__yn_index_secs_prop \l__yn_index_key_str \l__yn_index_secs_tl
          {
            \bool_lazy_and:nnT
              { \int_compare_p:nNn { \clist_count:N \l__yn_index_secs_tl } = { 1 } }
              { \str_if_eq_p:ee { \tl_head:V \l__yn_index_secs_tl } { 0 } }
              {
                \seq_set_split:NnV \l__yn_index_secs_seq { / } \l__yn_index_secs_tl
                \tl_set:Nx #1
                  { \exp_not:V \c__yn_index_cat_local_tl
                    \seq_item:Nn \l__yn_index_secs_seq { 1 } @ \exp_not:N \textit { \seq_item:Nn \l__yn_index_secs_seq { 2 } } ! }
              }
          }
      }
  }
\bool_new:N \l__yn_index_apx_bool
\cs_new_protected:Npn \__yn_index_appendix_last:N #1
  {
    \bool_set_false:N \l__yn_index_apx_bool
    \exp_args:NNV \clist_if_in:NnF \g__yn_index_nolocal_clist \l__yn_index_key_str
      {
        \prop_get:NVNT \g__yn_index_secs_prop \l__yn_index_key_str \l__yn_index_secs_tl
          {
            \bool_set_true:N \l_tmpa_bool
            \clist_map_inline:Nn \l__yn_index_secs_tl
              { \str_if_eq:eeT { \tl_head:n {##1} } { 0 } { \bool_set_false:N \l_tmpa_bool } }
            \bool_if:NT \l_tmpa_bool { \tl_put_left:Nn #1 { 9 } \bool_set_true:N \l__yn_index_apx_bool }
          }
      }
  }
\tl_const:Nn \c__yn_index_apx_sub_tl { 999@(\emph{only~in~appendices})! }
\cs_new_protected:Npn \__yn_index_apx_cat:
  {
    \bool_if:NT \l__yn_index_apx_bool
      {
        \regex_count:nVN { ! } \l_tmpc_tl \l_tmpa_int
        \int_compare:nNnT { \l_tmpa_int } = { 0 }
          {
            \tl_put_right:NV \l_tmpc_tl \c__yn_index_apx_sub_tl
            \bool_set_false:N \l__yn_index_apx_bool
          }
      }
  }
\cs_new_protected:Npn \__yn_index_apx_mark:w #1 | #2 \q_stop
  {
    \tl_if_empty:nTF {#2}
      { \tl_set:Nn \l__yn_index_entry_tl { #1 \ynidxapx } }
      { \__yn_index_apx_rest:w #1 \ynidxapx | #2 \q_stop }
  }
\cs_new_protected:Npn \__yn_index_apx_rest:w #1 | #2 | \q_stop
  { \tl_set:Nn \l__yn_index_entry_tl { #1 | #2 } }
\cs_new_protected:Npn \__yn_index:nw #1 #2 #3 \q_stop
  {
    \bool_set_false:N \l__yn_index_apx_bool
    \bool_lazy_and:nnTF { \tl_if_single_token_p:n {#2} } { \token_if_cs_p:N #2 }
      {
        \str_set:Nx \l__yn_index_key_str { \cs_to_str:N #2 }
        \exp_args:Nx \__yn_index_check:n { \cs_to_str:N #2 }
        \__yn_index_display:N #2
        \prop_get:NeNF \g__yn_index_sort_prop { \cs_to_str:N #2 } \l_tmpa_tl
          { \tl_set:Nx \l_tmpa_tl { \cs_to_str:N #2 } }
        \__yn_index_appendix_last:N \l_tmpa_tl
        \prop_get:NeNF \g__yn_index_cat_prop { \cs_to_str:N #2 } \l_tmpc_tl
          { \tl_set_eq:NN \l_tmpc_tl \g__yn_index_cat_misc_tl }
        \__yn_index_apx_cat:
        \tl_set:Nx \l__yn_index_entry_tl
          {
            \exp_not:V \l_tmpc_tl \exp_not:V \l_tmpa_tl @ \exp_not:N \ensuremath { \exp_not:V \l_tmpb_tl }
            \prop_if_in:NeT \g__yn_index_desc_prop { \cs_to_str:N #2 }
              { \exp_not:N \ynidxdesc { \prop_item:Ne \g__yn_index_desc_prop { \cs_to_str:N #2 } } }
            \bool_if:NT \l__yn_index_apx_bool { \exp_not:N \ynidxapx }
            \exp_not:n {#3}
          }
      }
      {
        \tl_set:Nn \l__yn_index_entry_tl {#2#3}
        \seq_set_split:NnV \l_tmpa_seq { | } \l__yn_index_entry_tl
        \str_set:Nx \l__yn_index_key_str { \tl_trim_spaces:e { \seq_item:Nn \l_tmpa_seq { 1 } } }
        \exp_args:Nx \__yn_index_check:n { \tl_trim_spaces:e { \seq_item:Nn \l_tmpa_seq { 1 } } }
        \prop_get:NeNF \g__yn_index_cat_prop { \tl_trim_spaces:e { \seq_item:Nn \l_tmpa_seq { 1 } } } \l_tmpc_tl
          { \tl_set_eq:NN \l_tmpc_tl \g__yn_index_cat_misc_tl }
        \prop_get:NeNF \g__yn_index_sort_prop { \tl_trim_spaces:e { \seq_item:Nn \l_tmpa_seq { 1 } } } \l_tmpa_tl
          { \tl_set:Nx \l_tmpa_tl { \l__yn_index_key_str } } %
        \__yn_index_appendix_last:N \l_tmpa_tl
        \__yn_index_apx_cat:
        \bool_if:NT \l__yn_index_apx_bool
          { \exp_last_unbraced:NV \__yn_index_apx_mark:w \l__yn_index_entry_tl | \q_stop }
        \tl_put_left:Nx \l__yn_index_entry_tl { \exp_not:V \l_tmpa_tl @ }
        \tl_put_left:NV \l__yn_index_entry_tl \l_tmpc_tl
      }
    \__yn_index_record:
    \bool_if:NF \l__yn_index_skip_bool { \__yn_index_emit:nV {#1} \l__yn_index_entry_tl }
  }
\ExplSyntaxOff
 \knowledgestyle{intro notion}{index style=textbf}
\knowledgeconfigure{protect quotation={graph,tikzpicture,tikzcd}} %
\knowledgeconfigure{diagnose line=true, diagnose bar=true}

\definecolor{Dark Ruby Red}{HTML}{580507}
\definecolor{Dark Blue Sapphire}{HTML}{053641}

\IfKnowledgePaperModeTF{}{%
    \knowledgestyle{intro notion}{color={Dark Ruby Red}, emphasize}
    \knowledgestyle{notion}{color={Dark Blue Sapphire}}
  
}

\newcommand{\proofcasebase}[1]{\colorbox{black!10}{\vphantom{()}\hspace{.2em}\textsf{#1}\hspace{.2em}}~}
\newcommand{\proofcase}[1]{\noindent\setlength{\fboxsep}{0pt}\proofcasebase{#1}}
\newcommand{\subproofcase}[1]{\par\noindent\hspace*{1em}{\setlength{\fboxsep}{0pt}\proofcasebase{#1}}}

\newcommand{\const}[1]{\mathsf{#1}}

\newcommand{\defeq}{\coloneq}
\newcommand{\logicdash}{\mathord{\text{-}}}

\newcommand{\eps}{\varepsilon}
\newcommand{\asympO}{O}
\newcommand{\asympTheta}{\Theta}
\knowledgenewrobustcmd{\Ops}{\cmdkl{\mathcal{F}}} %
\knowledgenewrobustcmd{\poly}{\cmdkl{\operatorname{poly}}}
\knowledgenewrobustcmd{\matrixexponent}{\cmdkl{\omega}}
\knowledgenewrobustcmd{\matrixexponentupperbound}{\cmdkl{2.3714}}

\DeclarePairedDelimiter{\set}{\{}{\}}
\knowledgenewrobustcmd{\card}[1]{\cmdkl{|}#1\cmdkl{|}}
\knowledgenewrobustcmd{\subsets}[2]{\cmdkl{\binom{#1}{#2}}} %

\knowledgenewrobustcmd{\range}[2]{\cmdkl{[}#1\,\cmdkl{..}\,#2\cmdkl{]}} %
\knowledgenewrobustcmd{\rangeone}[1]{\cmdkl{[}#1\cmdkl{]}} %
\knowledgenewrobustcmd{\ith}[1]{\cmdkl{[}#1\cmdkl{]}}

\knowledgenewrobustcmd{\sig}{\cmdkl{\const{S}}} %
\knowledgenewrobustcmd{\Cand}{\cmdkl{\mathit{Cand}}} %
\knowledgenewrobustcmd{\arity}[1]{\cmdkl{\operatorname{ar}}_{#1}}
\knowledgenewrobustcmd{\sigarity}[1]{\cmdkl{\operatorname{ar}}_{#1}}

\NewDocumentCommand\struc{O{1}}{%
    \ifcase#1 undefined
    \or \mathbb{A}
    \or \mathbb{B}
    \or \mathbb{C}
    \else undefined \fi
}
\knowledgenewrobustcmd{\univ}[1]{\cmdkl{\mathcal{U}}_{#1}} %

\knowledgenewrobustcmd{\strucn}[1]{\cmdkl{n}_{#1}} %
\knowledgenewrobustcmd{\strucm}[1]{\cmdkl{m}_{#1}} %
\knowledgenewrobustcmd{\isom}{\mathrel{\cmdkl{\cong}}} %

\knowledgenewrobustcmd{\sem}[1]{\cmdkl{\llbracket}#1\cmdkl{\rrbracket}} %
\NewDocumentCommand\val{O{1}}{%
    \ifcase#1 undefined
    \or I
    \else undefined \fi
}

\NewDocumentCommand\fml{O{1}}{%
    \ifcase#1 undefined
    \or \varphi
    \or \psi
    \or \rho
    \else undefined \fi
}

\knowledgenewrobustcmd{\FV}{\cmdkl{\operatorname{FV}}}
\knowledgenewrobustcmd{\vars}{\cmdkl{\operatorname{Var}}}
\knowledgenewrobustcmd{\QLit}{\cmdkl{\operatorname{QLit}}} %
\knowledgenewrobustcmd{\DNF}{\cmdkl{\operatorname{DNF}}} %
\knowledgenewrobustcmd{\CNF}{\cmdkl{\operatorname{CNF}}} %

\knowledgenewrobustcmd{\len}[1]{\cmdkl{|}#1\cmdkl{|}} %
\knowledgenewrobustcmd{\treelen}[1]{\cmdkl{|}#1\cmdkl{|}_{\cmdkl{\mathrm{t}}}} %

\NewDocumentCommand\fmlclass{O{1}}{%
    \ifcase#1 undefined
    \or \mathcal{C}
    \else undefined \fi
}
\knowledgenewrobustcmd{\sigres}[1]{\cmdkl{[}#1\cmdkl{]}}

\knowledgenewrobustcmd{\FO}{\ensuremath{\mathsf{\cmdkl{FO}}}}
\knowledgenewrobustcmd{\kFO}[1]{\ensuremath{\mathsf{\cmdkl{FO}}^{#1}}}

\knowledgenewrobustcmd{\kPP}[1]{\ensuremath{\mathsf{\cmdkl{PP}}^{#1}}}

\knowledgenewrobustcmd{\kEP}[1]{\ensuremath{\mathsf{\cmdkl{EP}}^{#1}}}

\knowledgenewrobustcmd{\kPFO}[1]{\ensuremath{\mathsf{\cmdkl{PFO}}^{#1}}}

\knowledgenewrobustcmd{\CoR}{\ensuremath{\cmdkl{\mathrm{CoR}}}}

\NewDocumentCommand\term{O{1}}{%
    \ifcase#1
        undefined
    \or t
    \or s
    \or u
    \else undefined
    \fi
}
\newcommand{\termA}{t}
\newcommand{\termB}{s}
\knowledgenewrobustcmd{\compo}{\mathbin{\cmdkl{;}}}
\knowledgenewrobustcmd{\cordagger}{\mathbin{\cmdkl{\dagger}}} %

\knowledgenewrobustcmd{\cortop}{\cmdkl{\top}}
\knowledgenewrobustcmd{\corbot}{\cmdkl{\bot}}
\knowledgenewrobustcmd{\corid}{\cmdkl{\mathsf{id}}}
\knowledgenewrobustcmd{\corcup}{\mathbin{\cmdkl{\cup}}}   %
\knowledgenewrobustcmd{\corcap}{\mathbin{\cmdkl{\cap}}}   %
\knowledgenewrobustcmd{\corcompl}[1]{#1^{\cmdkl{-}}}       %
\knowledgenewrobustcmd{\corconv}[1]{#1^{\cmdkl{\smile}}}   %
\knowledgenewrobustcmd{\corproj}[2]{#1_{#2}}    %
\newrobustcmd{\corbigcup}{\mathop{\kl[\corcup]{\bigcup}}} %
\newrobustcmd{\corbigcap}{\mathop{\kl[\corcap]{\bigcap}}} %
\knowledgenewrobustcmd{\relatom}[2]{#1_{#2}}      %
\knowledgenewrobustcmd{\semeq}{\mathrel{\cmdkl{\equiv}}}  %
\knowledgenewrobustcmd{\satisfies}{\mathrel{\cmdkl{\models}}} %

\knowledgenewrobustcmd{\kCoR}[1]{\ensuremath{{\cmdkl{\mathrm{CoR}}}^{#1}}}
\knowledgenewrobustcmd{\kCoRq}[2]{\ensuremath{\kCoR{#1}_{\cmdkl{#2}}}} %
\knowledgenewrobustcmd{\kCoRcf}[1]{\ensuremath{\kCoR{#1}_{\cmdkl{-}}}} %
\knowledgenewrobustcmd{\kFOq}[2]{\ensuremath{\kFO{#1}_{\cmdkl{#2}}}} %
\newcommand{\qlang}{\mathcal{Q}} %
\knowledgenewrobustcmd{\trans}[1]{\cmdkl{\mathcal{T}}_{#1}} %
\knowledgenewrobustcmd{\trtwo}{\cmdkl{\mathrm{Tr}}_{1}} %
\knowledgenewrobustcmd{\trtarski}{\cmdkl{\mathrm{Tr}}_{2}} %
\knowledgenewrobustcmd{\trfo}[1]{\cmdkl{\mathrm{Tr}}_{3}^{#1}} %
\makeatletter
\newcommand{\circledop}[1]{\mathpalette\circledop@{#1}}
\newcommand{\circledop@}[2]{\vcenter{\hbox{\tikz[baseline]{\node[circle,draw,line width=.45pt,inner sep=0pt,minimum size=.85em] (c) {};\node[inner sep=0pt] at (c.center) {\scalebox{.8}{$\m@th\ifx#1\scriptstyle\scriptscriptstyle\else\ifx#1\scriptscriptstyle\scriptscriptstyle\else\textstyle\fi\fi#2$}};}}}}%
\makeatother
\knowledgenewrobustcmd{\gcomp}{\mathop{\cmdkl{\circledop{;}}}\nolimits}   %
\knowledgenewrobustcmd{\gcompdual}{\mathop{\cmdkl{\circledop{\dagger}}}\nolimits} %
\newrobustcmd{\gcompnolink}{\mathop{\circledop{;}}\nolimits}
\newrobustcmd{\gcompdualnolink}{\mathop{\circledop{\dagger}}\nolimits}
\knowledgenewrobustcmd{\kCoRstar}[1]{\ensuremath{{\cmdkl{\mathrm{CoR}}}^{#1}[\mathrm{TC}]}} %
\knowledgenewrobustcmd{\kFOtc}[1]{\ensuremath{\cmdkl{\mathsf{FO}^{#1}[\mathrm{TC}]}}} %
\knowledgenewrobustcmd{\omegak}[1]{\cmdkl{\omega}_{#1}}            %
\knowledgenewrobustcmd{\MP}{\cmdkl{\mathrm{MP}}}                  %
\knowledgenewrobustcmd{\Phk}[1][k]{\cmdkl{\#\mathrm{HC}}_{#1}}               %
\knowledgenewrobustcmd{\fSigma}[1]{\cmdkl{\Sigma}_{#1}}   %
\knowledgenewrobustcmd{\fPi}[1]{\cmdkl{\Pi}_{#1}}         %
\knowledgenewrobustcmd{\tSigma}[1]{\cmdkl{\Sigma}_{#1}}   %
\knowledgenewrobustcmd{\tPi}[1]{\cmdkl{\Pi}_{#1}}         %
\knowledgenewrobustcmd{\upd}[3]{#1\cmdkl{[}#2 \mathrel{\cmdkl{\mapsto}} #3\cmdkl{]}} %
\knowledgenewrobustcmd{\TC}{\cmdkl{\mathrm{TC}}}             %
\knowledgenewrobustcmd{\cstar}[1]{#1^{\cmdkl{*}}}               %
\knowledgenewrobustcmd{\cstard}[2]{#1^{\cmdkl{*}_{#2}}}         %
\knowledgenewrobustcmd{\gstar}{\mathop{\cmdkl{\circledop{;}}^{*}}\nolimits} %
\knowledgenewrobustcmd{\cstarduald}[2]{#1^{\cmdkl{*\dagger}_{#2}}} %
\knowledgenewrobustcmd{\CQ}[1]{\cmdkl{\mathrm{CQ}}(#1)}        %
\knowledgenewrobustcmd{\PhiFixed}[1]{\cmdkl{\Phi}_{#1}}      %
\knowledgenewrobustcmd{\pathpow}[2]{\cmdkl{P}_{#1}^{#2}}      %
\knowledgenewrobustcmd{\gdel}[2]{#1 \mathbin{\cmdkl{-}} #2}   %
\knowledgenewrobustcmd{\cfi}[1]{\cmdkl{(P_{L}^{k-1})}_{#1}}  %
\knowledgenewrobustcmd{\edgesat}[1]{\cmdkl{\delta}(#1)}       %
\knowledgenewrobustcmd{\unitat}[1]{\cmdkl{\mathbf{1}}_{#1}}   %
\knowledgenewrobustcmd{\cfibd}[1]{\cmdkl{\partial}#1}         %
\knowledgenewrobustcmd{\cfiiso}[1]{\cmdkl{\iota}_{#1}}        %
\knowledgenewrobustcmd{\cfidel}[2]{#1 \mathbin{\cmdkl{-}} #2} %
\knowledgenewrobustcmd{\flipwalk}[1]{\cmdkl{\pi}_{#1}}        %
\knowledgenewrobustcmd{\twistmaps}{\cmdkl{\Pi}}               %
\knowledgenewrobustcmd{\cordiag}[2]{\cmdkl{\mathsf{D}}_{#1#2}}  %

\newcommand{\KrOVHC}{\OVHyperCliqueProblem{(k,r)}}

\newcommand{\appendixgroup}[1]{\section*{Appendix to \cref{#1}}\addcontentsline{toc}{section}{Appendix to \cref{#1}}} %
\makeatletter
\newcommand{\printcontents}{\@starttoc{toc}{Table of Contents}} %
\makeatother
\knowledgenewrobustcmd{\iverson}[1]{\cmdkl{\mathbf{1}}[#1]} %

\knowledgenewrobustcmd{\OVHCHyp}[3]{\OVHyperCliqueProblem{}\text{-}\cmdkl{\mathsf{H}}_{#1,#2}(#3)}  %

\ExplSyntaxOn
\tl_new:N \l__yn_cites_tl
\NewDocumentCommand \cites { } { \tl_clear:N \l__yn_cites_tl \__yn_cites_item:w }
\NewDocumentCommand \__yn_cites_item:w { o m }
  {
    \tl_if_empty:NF \l__yn_cites_tl { \tl_put_right:Nn \l__yn_cites_tl { ;~ } }
    \IfNoValueTF {#1}
      { \tl_put_right:Nn \l__yn_cites_tl { \citealp {#2} } }
      { \tl_put_right:Nn \l__yn_cites_tl { \citealp [#1] {#2} } }
    \peek_charcode:NTF [ { \__yn_cites_item:w }
      { \peek_catcode:NTF \c_group_begin_token { \__yn_cites_item:w } { \exp_args:NV \citetext \l__yn_cites_tl } }
  }
\ExplSyntaxOff
\knowledge{text={i.e.\@}, italic}
  | ie
  | i.e.

\knowledge{text={I.e.\@}, italic}
  | Ie

\knowledge{text={s.t.\@}, italic}
  | st
  | s.t.

\knowledge{text={e.g.\@}, italic}
  | eg
  | e.g.

\knowledge{text={E.g.\@}, italic}
  | Eg
  | E.g.

\knowledge{text={vs.\@}, italic}
  | vs

\knowledge{text={w.r.t.\@}, italic}
  | wrt
  | w.r.t

\knowledge{text={a.k.a.\@}, italic}
  | aka
  | a.k.a

\knowledge{text={w.l.o.g.\@}, italic}
  | wlog
  | w.l.o.g.

\knowledge{text={W.l.o.g.\@}, italic}
  | Wlog
  | W.l.o.g.

\knowledge{text={cf.\@}, italic}
  | cf
  | cf.

\knowledge{text={Cf.\@}, italic}
  | Cf
  | Cf.

\knowledge{text={iff}, italic}
  | iff

\knowledge{text={r.e.\@}, italic}
  | r.e.
  | re

\knowledge{text={resp.\@}, italic}
  | resp

\knowledge{text={\ensuremath{\text{\textsc{NExpTime}}}}}
  | NEXPTIME
  | NExpTime

\knowledge{text={\ensuremath{\text{\textsc{FPT}}}}}
  | FPT

\knowledge{text={\ensuremath{\text{\textsc{AW}[$*$]}}}}
  | AW[*]
\indexcategory{Basics}

\indexsymbol{\range}{show=\range{a}{b}, desc=interval between $a$ and $b$}

\indexsymbol{\rangeone}{arg=b, desc={$= \set{1,\dots,b}$}}

\indexsymbol{\card}{arg=X, desc=cardinality}

\indexsymbol{\subsets}{show=\subsets{X}{j}, desc=$j$-subsets of $X$}

\knowledge{notion}
| vector
| vectors

\knowledge{notion}
| position
| positions

\indexsymbol{\ith}{show=a\ith{i}, desc=$i$-th entry of $a$}

\indexsymbol{\iverson}{show=\iverson{P}, desc=indicator of $P$}

\knowledge{notion}
| element
| elements

\knowledge{notion}
| relation
| relations

\indexsymbol{\unitat}{show=\unitat{u}, desc=indicator map of a vertex $u$ or an edge $e$}

\indexcategory{Structures and signatures}

\knowledge{notion, noindex}
| signature
| signatures
| relational signature
| relational signatures

\indexsymbol{\sig}{desc=signature}

\knowledge{notion}
| relation symbol
| relation symbols

\knowledge{notion, noindex}
| arity
| Arity
| arities

\indexsymbol{\arity}{arg=R, desc=arity}

\indexsymbol{\sigarity}{arg=\sig, desc=maximum arity}

\knowledge{notion}
| structure
| structures
| relational structure
| relational structures

\knowledge{notion, noindex}
| universe
| universes

\indexsymbol{\univ}{arg=\struc, desc=universe}

\indexsymbol{\strucn}{arg=\struc, desc=number of elements}

\indexsymbol{\strucm}{arg=\struc, desc=number of tuples}

\knowledge{notion}
| structure-homomorphism
| homomorphism@structure

\knowledge{notion}
| isomorphic
| isomorphism
| isomorphisms

\indexsymbol{\isom}{basic, show=\struc \isom \struc[2], desc=isomorphic}

\indexsymbol{\sigres}{show=\fmlclass\sigres{\sig}, desc=restriction to a signature}

\knowledge{notion}
| Gaifman graph

\knowledge{notion, noindex}
| canonical conjunctive query
| canonical conjunctive queries

\indexsymbol{\CQ}{arg=\struc, desc=canonical conjunctive query}

\knowledge{notion}
| treewidth

\indexsymbol{\gdel}{show=\gdel{G}{U}, desc=subgraph induced on $V \setminus U$}

\knowledge{notion}
| induced subgraph

\knowledge{notion}
| core

\knowledge{notion}
| endomorphism
| endomorphisms

\knowledge{notion}
| automorphism
| automorphisms
\indexcategory{Logics}

\knowledge{notion}
| variable
| variables
| variable@fo
| variables@fo

\indexsymbol{\FO}{basic, desc=first-order formulas}

\knowledge{notion, basic, noindex}
| first-order
| first-order formula
| first-order formulas
| first-order query
| first-order queries
| FO
| FO formula
| FO formulas
| FO query
| FO queries
| formula
| formulas
| Formulas
| query
| queries

\knowledge{notion, basic}
| equality
| equalities

\knowledge{notion, basic}
| atom@fo
| atoms@fo
| atom
| atoms
| Atoms

\knowledge{notion, basic}
| DAG
| DAGs
| directed acyclic graph
| directed acyclic graphs

\knowledge{notion, basic}
| subformula
| subformulas

\knowledge{notion, basic}
| quantifier@fo
| quantifiers@fo
| quantifier
| quantifiers

\knowledge{notion, basic}
| node
| nodes
| Nodes

\knowledge{notion, basic, noindex}
| size

\indexsymbol{\len}{basic, arg=\fml, desc=size}

\knowledge{notion}
| DAG size

\knowledge{notion}
| DAG-represented

\knowledge{notion}
| tree-represented

\indexsymbol{\treelen}{arg=\fml, desc=tree size}

\knowledge{notion, noindex}
| tree size

\indexsymbol{\FV}{desc=free variables}

\knowledge{notion, noindex}
| free variable
| free variables

\knowledge{notion, basic}
| first-order sentence
| first-order sentences
| sentence
| sentences

\indexsymbol{\vars}{basic, desc=all variables}

\indexsymbol{\kFO}{arg=k, desc=$k$-variable first-order logic}

\knowledge{notion, basic, noindex}
| primitive positive
| primitive positive formulas
| primitive positive formula
| primitive positive queries
| primitive positive query
| PP
| PP queries
| PP query
| PP formulas
| PP formula
| Primitive positive

\indexsymbol{\kPP}{arg=k, desc=primitive positive}

\knowledge{notion, basic, noindex}
| existential positive
| Existential positive

\indexsymbol{\kEP}{arg=k, desc=existential positive}

\knowledge{notion, basic, noindex}
| positive
| Positive

\indexsymbol{\kPFO}{arg=k, desc=positive}

\knowledge{notion, basic}
| prenex normal form
| prenex form
| PNF

\knowledge{notion, basic}
| negation normal form
| NNF

\knowledge{notion}
| quantifier language
| quantifier languages

\knowledge{notion}
| quantifier-free

\knowledge{notion, basic}
| quantifier rank
| quantifier ranks

\indexsymbol{\kFOq}{show=\kFOq{k}{\qlang}, desc=quantifier language in $\qlang$}

\knowledge{notion, basic}
| valuation
| valuations

\indexsymbol{\satisfies}{basic, show={\struc, \val \satisfies \fml}, desc=satisfaction}

\knowledge{notion, basic, noindex}
| semantically equivalent
| semantic equivalence
| Semantic equivalence

\indexsymbol{\semeq}{basic, show=\fml \semeq \fml[2], desc=semantic equivalence}

\knowledge{notion, basic, noindex}
| query evaluation
| query evaluation problem
| Query evaluation
| model checking
| model-checking problem

\knowledgenewrobustcmd{\MC}[1]{\ensuremath{#1}\logicdash\cmdkl{\text{\normalfont \textsc{MC}}}}
\indexsymbol{\MC}{arg=\fmlclass, desc={query evaluation problem, model checking problem of $\fmlclass$}}

\indexsymbol{\upd}{basic, show=\upd{\bar x}{i}{z}, desc=replacing the $i$-th entry by $z$}

\knowledge{notion}
| q-literal
| q-literals
| literal@propositional
| literals@propositional
\indexsymbol{\QLit}{show=\QLit(\theta), desc=set of q-literals}

\knowledge{notion}
| FO-definable operator
| FO-definable operators
| operator@CFI
| operators@CFI

\knowledge{notion}
| relation variable
| relation variables

\knowledge{notion, basic}
| variable@propositional
| variables@propositional

\indexsymbol{\fSigma}{arg=\ell, show=\fSigma{\ell}\text{-}\kFO{k}}

\indexsymbol{\fPi}{arg=\ell, show=\fPi{\ell}\text{-}\kFO{k}}

\knowledge{notion}
| quantifier-alternation hierarchy
| quantifier-alternation levels
| quantifier alternation

\knowledge{notion}
| conjunctive queries
| conjunctive query
\indexcategory{Boolean combinations}

\knowledge{notion}
| De Morgan's laws

\knowledge{notion, noindex}
| disjunctive normal form
| DNF

\indexsymbol{\DNF}{show=\DNF(\theta), desc=disjunctive normal form}

\knowledge{notion, noindex}
| conjunctive normal form
| CNF

\indexsymbol{\CNF}{show=\CNF(\theta), desc=conjunctive normal form}

\knowledge{notion}
| clause
| clauses
| clause@propositional
| clauses@propositional

\knowledge{notion}
| truth assignment
| truth assignments
\indexcategory{Calculi of relations}

\indexsymbol{\kCoR}{arg=k-1}
\beginindexindent

\indexsymbol{\relatom}{stay, show=\relatom{R}{\bar\imath}, desc=relation atom}

\indexsymbol{\cordiag}{stay, show=\cordiag{i}{j}, desc=diagonal}

\indexsymbol{\corcup}{stay, show=\termA \corcup \termB, desc=union}

\indexsymbol{\corcap}{stay, show=\termA \corcap \termB, desc=intersection}

\indexsymbol{\corcompl}{stay, show=\corcompl{\termA}, desc=complement}

\indexsymbol{\gcomp}{stay, show={\gcomp(\termA_1,\dots,\termA_{k-1})}, desc=$(k-1)$-wise composition}

\indexsymbol{\gcompdual}{stay, show={\gcompdual(\termA_1,\dots,\termA_{k-1})}, desc=dual $(k-1)$-wise composition}

\indexsymbol{\cortop}{stay, desc=full relation}

\indexsymbol{\corbot}{stay, desc=empty relation}

\endindexindent

\knowledge{notion}
| $\kCoR{k-1}$-term
| term@CoRk
| terms@CoRk

\knowledge{notion}
| atom of terms
| atom@CoR
| atoms@CoR
| Atoms@CoR

\knowledge{notion, noindex}
| relation atom
| relation atoms

\knowledge{notion, noindex}
| diagonal
| diagonals
| Diagonals

\knowledge{notion, noindex}
| union

\knowledge{notion, noindex}
| intersection

\knowledge{notion, noindex}
| complement
| complements
| Complement

\knowledge{notion}
| $(k-1)$-wise composition with a condition
| $(k-1)$-wise compositions with conditions
| $r$-wise composition with a condition
| $r$-wise compositions with conditions
| composition
| compositions
| Compositions

\knowledge{notion, noindex}
| dual
| duals
| Duals

\knowledge{notion}
| condition
| conditions
| Conditions

\knowledge{notion}
| literal@CoR
| literals@CoR

\knowledge{notion}
| positive literal@CoR
| positive literals@CoR

\knowledge{notion}
| negative literal@CoR
| negative literals@CoR

\knowledge{notion, noindex}
| empty relation

\knowledge{notion, noindex}
| full relation

\knowledge{notion, noindex}
| $(k-1)$-wise composition
| $(k-1)$-wise compositions
| $r$-wise composition
| $r$-wise compositions

\knowledge{notion}
| semantics of terms
| semantics@CoR

\knowledge{notion}
| semantics@BMLP

\indexsymbol{\sem}{basic, show=\sem{\termA}^{\struc}, desc=semantics of a term}

\knowledge{notion}
| equivalent

\knowledge{notion}
| express
| expresses
| expressed
| expressing

\knowledge{notion}
| express the same query
| express the same queries
| expresses the same query

\knowledge{notion}
| witness
| witnesses

\knowledge{notion}
| quantifier language of terms
| quantifier language@CoR
| quantifier languages@CoR

\indexsymbol{\kCoRq}{show=\kCoRq{k-1}{\qlang}, desc=quantifier language in $\qlang$}

\indexsymbol{\kCoRcf}{show=\kCoRcf{2}, desc=terms without conditions}

\knowledge{notion, noindex}
| Tarski's calculus of relations
| CoR

\indexsymbol{\CoR}{desc=Tarski's calculus of relations}
\beginindexindent

\indexsymbol{\corid}{stay, desc=identity}

\indexsymbol{\corconv}{stay, show=\corconv{\termA}, desc=converse}

\indexsymbol{\corproj}{stay, show=\corproj{\termA}{\pi}, desc=projection}

\indexsymbol{\compo}{stay, show=\termA \compo \termB, desc=composition}

\indexsymbol{\cordagger}{stay, show=\termA \cordagger \termB, desc=relative sum}

\knowledge{notion, noindex}
| composition@CoR

\knowledge{notion, noindex}
| converse
| converses
| Converse

\knowledge{notion, noindex}
| identity@CoR

\knowledge{notion, noindex}
| projection@CoR
| projections@CoR

\knowledge{notion, noindex}
| relative sum

\knowledge{notion}
| projection normal form

\endindexindent

\knowledge{notion}
| $\CoR$-term
| term@CoR
| terms@CoR

\knowledge{notion}
| position assignment
| position assignments

\knowledge{notion}
| remaining variable

\knowledge{notion}
| $i$-th part
| part
| parts

\indexsymbol{\trans}{show=\trans{\bar v}(\fml), desc=translation}

\indexsymbol{\trtwo}{show=\trtwo(\termA), desc=translation of $\CoR$ in projection normal form into $\kCoRcf{2}$}

\indexsymbol{\trtarski}{show=\trtarski(\termA), desc=translation of $\kCoRcf{2}$ into $\CoR$}

\indexsymbol{\trfo}{show=\trfo{\bar v}(\termA), desc=translation of $\kCoR{k-1}$ into $\kFO{k}$}

\indexsymbol{\Ops}{desc=set of FO-definable operators}

\knowledge{notion}
| $\Ops$-term
| $\Ops$-terms
| term@Ops
| terms@Ops

\indexcategory{Matrix products and exponents}

\indexsymbol{\matrixexponentupperbound}{basic, desc=known upper bound on $\omega$}

\knowledge{notion, noindex}
| $(k-1)$-wise matrix product
| $(k-1)$-wise matrix products
| $r$-wise matrix product
| $r$-wise matrix products

\indexsymbol{\MP}{desc=$r$-wise matrix product}

\knowledge{notion}
| Boolean $(k-1)$-wise matrix product
| Boolean $(k-1)$-wise matrix products
| Boolean $r$-wise matrix product
| Boolean $r$-wise matrix products

\knowledge{notion}
| Boolean matrix multiplication

\indexsymbol{\omegak}{arg=r, desc=exponent of $r$-wise matrix product}

\knowledge{notion, noindex}
| exponent of matrix multiplication

\indexsymbol{\matrixexponent}{desc=exponent of matrix multiplication}
\indexcategory{Evaluation}

\knowledge{notion, basic}
| word-RAM model

\indexsymbol{\poly}{basic, desc=polynomial}
\indexcategory{CFI structures}

\indexsymbol{\pathpow}{show=\pathpow{L}{k-1}, desc=power of a (directed) path}

\knowledge{notion, noindex}
| power of a path
| powers of paths

\knowledge{notion}
| vertex
| vertices

\knowledge{notion, noindex}
| Cai--F{\"u}rer--Immerman structure
| Cai--F{\"u}rer--Immerman structures
| CFI structure
| CFI structures

\indexsymbol{\edgesat}{show=\edgesat{v}, desc=edges at $v$}

\knowledge{notion}
| bit
| bits

\knowledge{notion}
| twisted
| twist

\knowledge{notion}
| base vertex
| base vertices

\knowledge{notion}
| flipping
| Flipping
| flipped
| flip
| flips

\indexsymbol{\cfidel}{show=\cfidel{\struc}{u}, desc=substructure induced on the elements whose base vertex is not $u$}

\indexsymbol{\flipwalk}{show=\flipwalk{\bar w}, desc=flipping the edges of the walk $\bar w$ in turn}

\indexsymbol{\twistmaps}{desc=the isomorphisms $\flipwalk{\bar w}$ from $\cfidel{\struc}{u}$ to $\cfidel{\struc[2]}{u}$}

\indexsymbol{\cfi}{show=\cfi{\xi}, desc=CFI structure}

\indexsymbol{\cfibd}{show=\cfibd{\sigma}, desc=boundary of $\sigma$ over $\mathbb{F}_2$}

\indexsymbol{\cfiiso}{show=\cfiiso{\sigma}, desc={isomorphism flipping the edges $e$ with $\sigma(e) = 1$}}

\indexcategory{Ehrenfeucht--Fra{\"\i}ss{\'e} games}

\knowledge{notion}
| EF game (Ehrenfeucht--Fra{\"\i}ss{\'e} game)
| EF game
| EF games

\knowledge{notion}
| Spoiler

\knowledge{notion}
| Duplicator

\knowledge{notion}
| round@EF
| rounds@EF

\knowledge{notion}
| partial isomorphism
| partial isomorphisms

\knowledge{notion}
| winning strategy
\indexcategory{Problems and hypotheses}

\knowledge{text={\ensuremath{\text{\textsc{NP}}}}}
  | NP

\knowledge{text={\ensuremath{\text{\textsc{PSpace}}}}}
  | PSPACE
  | PSpace

\knowledge{notion}
| hyperclique
| hypercliques

\knowledge{notion}
| uniform hypergraph
| uniform hypergraphs

\knowledgenewrobustcmd{\OVTriangle}{\cmdkl{\textsc{OV}\ensuremath{\Delta}}}
\indexsymbol{\OVTriangle}{desc=orthogonal-vector triangle problem}

\knowledge{notion, noindex}
| generalized inner product

\knowledge{notion}
| $r$-orthogonal
| orthogonal

\knowledge{notion}
| OV-hyperclique problem
| orthogonal-vector hyperclique problem

\knowledgenewrobustcmd{\OVHyperCliqueProblem}[1]{\cmdkl{\textsc{OVHC}\ensuremath{_{#1}}}}
\indexsymbol{\OVHyperCliqueProblem}{text, arg={(k,r)}, desc=orthogonal-vector hyperclique problem}

\knowledge{notion}
| dimension (OVHC)
| dimension
| dimensions
| dimensional

\knowledge{notion}
| orthogonal-vector hyperclique
| orthogonal-vector hypercliques

\knowledge{notion}
| well-formed (OVHC)
| well-formed
| well-formedness
| Well-formedness

\knowledge{notion}
| orthogonal-vector hyperclique hypothesis
| Orthogonal-Vector Hyperclique Hypothesis

\indexsymbol{\OVHCHyp}{show=\OVHCHyp{k}{r}{\gamma}, desc={orthogonal-vector hyperclique hypothesis, with exponent $\gamma$ and dimension $c\log N$}}

\indexsymbol{\PhiFixed}{arg=k, desc=fixed hard sentence}

\knowledgenewrobustcmd{\SparseMAXxSATHypothesis}[1]{\cmdkl{\textsc{Sparse MAX}-\ensuremath{#1}-\textsc{SAT}~hypothesis}}
\indexsymbol{\SparseMAXxSATHypothesis}{text, arg=r}

\knowledgenewrobustcmd{\MAXxSATProblem}[1]{\cmdkl{\textsc{MAX}-\ensuremath{#1}-\textsc{SAT}}}
\indexsymbol{\MAXxSATProblem}{text, arg=r}

\knowledge{notion}
| ETH (exponential time hypothesis)
| exponential time hypothesis
| ETH

\knowledge{notion}
| $k$-OV ($k$-orthogonal vector problem)
| $k$-OV problem

\knowledge{notion}
| $k$-OV hypothesis
| $k$-OV hypotheses

\knowledge{notion}
| low-dimensional $k$-OV hypothesis
\indexcategory{Others}

\knowledge{notion}
| relational algebra

\knowledge{notion}
| cylindric algebra
| cylindric algebras
| Cylindric algebras

\begin{document}

\title[A Calculus of $(k-1)$-ary Relations for $\mathsf{FO}^{k}$ Queries]{%
A Calculus of \texorpdfstring{$(k-1)$}{(k-1)}-ary Relations for \texorpdfstring{$k$}{k}-Variable First-Order Queries over Relations of Unbounded Arity}
\subtitle{Query Evaluation via \texorpdfstring{$(k-1)$}{(k-1)}-wise Matrix Products with Conditions}

\author{Yoshiki Nakamura}
\affiliation{%
  \institution{Chiba University}
  \city{Chiba}
  \country{Japan}}
\email{nakamura.yoshiki.ny@gmail.com}

\author{Yuya Uezato}
\affiliation{%
  \institution{CyberAgent, Inc.}
  \city{Tokyo}
  \country{Japan}}
\affiliation{%
  \institution{National Institute of Informatics}
  \city{Tokyo}
  \country{Japan}}
\email{uezato_yuya@cyberagent.co.jp}
\email{uezato@nii.ac.jp}

\begin{abstract}
Over \emph{binary} relations, three-variable first-order ($\mathsf{FO}^{3}$) queries with at most two free variables can be translated into equivalent terms of Tarski's calculus of relations ($\mathrm{CoR}$),
which yields a fast evaluation algorithm via Boolean matrix multiplication.
In this paper, we lift the results to $\mathsf{FO}^{k}$ over relations of \emph{unbounded arity}, for arbitrary $k \ge 2$.
To this end, we introduce $\mathrm{CoR}^{k-1}$, a calculus of $(k-1)$-ary relations whose terms serve as a normal form of $\mathsf{FO}^{k}$.
The central operator is the Boolean $(k-1)$-wise matrix product with a condition, for handling atoms in which all $k$ variables occur.
On expressive power,
we show that $\mathsf{FO}^{k}$ queries with at most $k-1$ free variables are exactly the queries expressed by $\mathrm{CoR}^{k-1}$-terms, level by level in the quantifier-alternation hierarchy.
On query evaluation,
we show that on structures with $n$ elements and $m$ tuples, $\mathrm{CoR}^{k-1}$-terms $t$ can be evaluated in $O_k(|t|\cdot(n^{\omega_{k-1}} + m))$ time,
whereas $\mathsf{FO}^{k}$-sentences $\varphi$ can be evaluated in $2^{O_k(|\varphi|)}\cdot(n^{\omega_{k-1}} + m)$ time, where $\omega_{k-1}$ is the exponent of the $(k-1)$-wise matrix product.

Toward more efficient evaluation, could we obtain a calculus of $(k-2)$-ary relations for $\mathsf{FO}^{k}$?
Unfortunately, we show that the arity $k-1$ is \emph{optimal}: there is no calculus of $(k-2)$-ary relations with finitely many first-order definable operators that expresses all primitive positive $\mathsf{FO}^{k}$-sentences, even over a single binary relation.
 \end{abstract}



\maketitle

\nointro{\poly}

\section{Introduction}\label{sec:intro}
Evaluating first-order ("FO") queries is a fundamental problem in database theory and logic.
In general, the problem is "PSPACE"-hard~\cite[Theorem 4.3]{stockmeyerWordProblemsRequiring1973}, \cite{vardiComplexityRelationalQuery1982} and "NP"-hard already for "conjunctive queries"~\cite[Theorem 3.1]{chandraOptimalImplementationConjunctive1977}.
Bounding the number of "variables" makes the problem polynomial:
$k$-variable "FO" ($\kFO{k}$) "sentences" $\fml$ can be evaluated in $\asympO_{k}(\len{\fml} \cdot (n^k + m))$ time (cf.~\cite[Proposition~3.1]{vardiComplexityBoundedvariableQueries1995})
by a bottom-up computation of $k$-ary "relations" for each "subformula",
on a "structure" with $n$ "elements" and $m$ tuples,
where $m$ is the number of tuples in the input "structure" and each input "relation" is given as a list of its tuples.

For $k = 3$, over binary "relations", $\kFO{3}$-"sentences" can be evaluated faster than by bottom-up evaluation, by translating them into a normal form, the ""terms@@CoR"" of \emph{"Tarski's calculus of
relations"} $\CoR$; these "terms@@CoR" "express the same queries" as $\kFO{3}$-"formulas" with at most two "free variables"~\cites{tarskiCalculusRelations1941}[\S3.9]{tarskiFormalizationSetTheory1987}, even level by level in the ""quantifier-alternation hierarchy""~\cite[Corollary~3.14]{nakamuraExpressivePowerSuccinctness2022}.
$\CoR$ has the ""identity@@CoR"", Boolean operators, and ""converse"", as well as ""composition@@CoR"", which is "Boolean matrix multiplication".
$\CoR$-"terms@@CoR" $\termA$ over binary "relations" can be evaluated in $\asympO(\len{\termA} \cdot n^{\matrixexponent})$ time~\cite[Proposition~20]{nakamuraFineGrainedDichotomyBoundedVariable2027}, and every $\kFO{3}$-"formula" $\fml$ with at most two "free variables" is translated into a $\CoR$-"term@@CoR" in $2^{\asympO({\len{\fml}})}$ time~\cite[Theorem~3.1]{nakamuraExpressivePowerSuccinctness2022}, so every $\kFO{3}$-"sentence" over binary "relations" can be evaluated in $2^{\asympO(\len{\fml})} \cdot n^{\matrixexponent}$ time~\cite[Theorem~10]{nakamuraFineGrainedDichotomyBoundedVariable2027}, where $\matrixexponent < \intro*\matrixexponentupperbound$~\cite[\S7]{almanMoreAsymmetryYields2025} (and $\matrixexponent \le 9/4$ recently announced~\cite[Theorem~1.1]{openaiUpperBoundMatrixMultiplication2026}) is the "exponent of matrix multiplication".

For $k \ge 4$, a calculus like $\CoR$ with the same expressive power as $\kFO{k}$ was left as future work in~\cites[\S6]{nakamuraExpressivePowerSuccinctness2020}[\S8]{nakamuraExpressivePowerSuccinctness2022}.
A result of Brijder et al.~\cite[Corollary~8]{brijderMatricesKRelations2022} gives such a calculus for "existential positive" $\kFO{k}$-"formulas" ($\kEP{k}$-"formulas") over "relations" of "arity" at most $k-1$, but not for full $\kFO{k}$ over "relations" of unbounded "arity".
For "query evaluation", faster algorithms than bottom-up evaluation are known for \emph{fragments} of $\kFO{k}$ (see also \cref{sec:relwork}).

This leads us to the following question for $k \ge 2$ over "relations" of unbounded "arity":
Is there a calculus such that (1) the calculus has the same expressive power as $\kFO{k}$-"formulas" with at most $k-1$ "free variables" and (2) terms can be evaluated faster than by bottom-up evaluation of $\kFO{k}$?

\subsection{Our contribution}

We give a calculus $\kCoR{r}$ of $r$-ary "relations" that lifts Tarski's $\CoR$ from binary to $r$-ary "relations".
$\kCoR{r}$ is built around the "$r$-wise composition" $\gcomp$, the "Boolean $r$-wise matrix product"~\cite{williamsFasterDecisionFirstorder2014,lincolnTightHardnessShortest2018,bringmannCurrentAlgorithmsDetecting2021,brijderMatricesKRelations2022}:
\[
  \gcomp(\termA_1,\dots,\termA_{r})(x_1,\dots,x_{r}) \;\semeq\; \exists z.\, \textstyle\bigwedge_{i=1}^{r} \termA_i(x_1,\dots,x_{i-1},z,x_{i+1},\dots,x_{r}).
\]
The "dual" $\gcompdual$ of $\gcomp$ has $\forall$ and $\lor$ in place of $\exists$ and $\land$.\footnote{For $r = 2$ over binary "relations", $\protect\gcomp$ and $\protect\gcompdual$ are the "composition@@CoR" of $\CoR$ (relative product) and its "dual" (relative sum).}
$\kCoR{r}$ also has Boolean operators and "atoms@@CoR": the "diagonals" $\cordiag{i}{j}$ (i.e., the $r$-tuples $\bar a$ whose entries $\bar a\ith{i}$ and $\bar a\ith{j}$ at "positions" $i, j \in \set{1,\dots,r}$ are equal), and the "relation atoms" $\relatom{R}{\bar\imath}$, the $r$-tuples $\bar a$ with $(\bar a\ith{i_1},\dots,\bar a\ith{i_{\arity{R}}}) \in R$ for a "relation" $R$ of any "arity" and a tuple $\bar\imath = i_1 \cdots i_{\arity{R}}$ of "positions".

With $r = k-1$, to handle "atoms" with $k$ "free variables" (i.e., all $k$ "variables" occur), we moreover introduce a generalization of $\gcomp$ (and dually of $\gcompdual$), the "$(k-1)$-wise composition with a condition" $\gcomp_{\Gamma}$, where $\Gamma$ is an "intersection" of "literals@@CoR" (that is, "atoms@@CoR" and their "complements") over $k$-tuples $(x_1,\dots,x_{k-1},z)$ in which all $k$ "positions" $1,\dots,k$ occur.
For example, for $k = 4$ and a 4-ary "relation" $U$, the "condition" $\Gamma = \corcompl{\relatom{U}{1234}}$ gives
\[
  \gcomp_{\Gamma}(\termA_1,\termA_2,\termA_3)(x_1,x_2,x_3) \;\semeq\; \exists z.\, \bigl(\ensuremath{\lnot U(x_1,x_2,x_3,z) \land (\termA_1(z,x_2,x_3) \land \termA_2(x_1,z,x_3) \land \termA_3(x_1,x_2,z))}\bigr).
\]

\paragraph{Expressive power.}
$\kCoR{k-1}$ captures $\kFO{k}$ exactly, where "composition" $\gcomp$ and the "dual" $\gcompdual$ play the roles of $\exists$ and $\forall$, and "complement" that of $\lnot$ (see \cref{sec:translation} for the "quantifier-alternation hierarchy" in $\kCoR{k-1}$):
\begin{theorem}[simplified, \cref{sec:translation}]\label{thm:fok-to-cork}
Fix $k \ge 2$. $\kFO{k}$-"formulas" with at most $k-1$ "free variables" and $\kCoR{k-1}$-"terms@@CoRk" "express the same queries", level by level in the "quantifier-alternation hierarchy".
For such a "formula" $\fml$, a "term@@CoRk" "expressing" $\fml$ is computed in $2^{\asympO_k(\len{\fml})}$ time.
\end{theorem}

\cref{thm:fok-to-cork} shows that "relations" of "arity" $k-1$ suffice for $\kFO{k}$.
Can the "arity" be reduced to $k-2$?
A calculus of $(k-2)$-ary "relations" could also make evaluation faster, as its intermediate results would have only $n^{k-2}$ entries instead of $n^{k-1}$.
However, the "arity" $k-1$ cannot be reduced even for "primitive positive" $\kFO{k}$-"sentences" ($\kPP{k}$-"sentences")~\cite{berkholzCompilingExistentialPositive2019,bulatovClassifyingComplexityConstraints2005}, i.e., "formulas" consist of "atoms" and "equalities" with only $\land$ and $\exists$:
\begin{theorem}[simplified, \cref{sec:dimension}]\label{thm:dimension}
Fix $k \ge 2$.
No finite set of "FO-definable operators" on $(k-2)$-ary "relations" "expresses" all $\kPP{k}$-"sentences" over one binary "relation".
\end{theorem}
\noindent
Hence, over every finite "signature", some finite set of "FO-definable operators" on $(k-1)$-ary "relations" "expresses" all $\kFO{k}$-"formulas" with at most $k-1$ "free variables", whereas no such set on $(k-2)$-ary "relations" does.

\paragraph{Query evaluation.}
A "composition" without a "condition" is computed by one "Boolean $r$-wise matrix product".
Let $\omegak{r}$ denote the exponent of the "$r$-wise matrix product"~\cite{williamsFasterDecisionFirstorder2014,lincolnTightHardnessShortest2018,bringmannCurrentAlgorithmsDetecting2021}.
For a "composition" with a "condition", if the "condition" has a "positive literal@@CoR", we can check the tuples of the "relation" of that "positive literal@@CoR" in $\asympO_r(m)$ time.
Otherwise, for example, for $r = 3$ and $\Gamma = \corcompl{\relatom{U}{1234}}$ with a 4-ary "relation" $U$, for ternary $R, S, T$, the number of "witnesses" of $\gcomp_{\Gamma}(\relatom{R}{123},\relatom{S}{123},\relatom{T}{123})$ at $(a,b,c)$ is
\[
  \MP_3(R,S,T)(a,b,c) \;-\; \card{\set{d \mid U(a,b,c,d) \land R(d,b,c) \land S(a,d,c) \land T(a,b,d) }},
\]
where $\MP_3(R,S,T)(a,b,c) = \card{\set{d \mid R(d,b,c) \land S(a,d,c) \land T(a,b,d)}}$ is the "$r$-wise matrix product" of the $0/1$ tensors of $R,S,T$.
For all $(a,b,c)$ together, the products $\MP_3(R,S,T)(a,b,c)$ take $\asympO(n^{\omegak{3}})$ time, and the subtracted one can be computed in $\asympO_r(m)$ time.
Each further "positive literal@@CoR" $\alpha$ or "negative literal@@CoR" $\corcompl{\alpha}$ of the "condition" adds $\asympO_r(\len{\alpha}\cdot m + n)$ time, which gives the following bound.
\begin{theorem}[simplified, \cref{sec:eval}]\label{thm:transfer}
Fix $r \ge 1$. On "structures" with $n$ "elements" and $m$ tuples, every ("DAG-represented") $\kCoR{r}$-"term@@CoRk" $\termA$ can be evaluated in $\asympO_r(\len{\termA}\cdot (n^{\omegak{r}} + m))$ time.
\end{theorem}

\noindent
Thus, if $\omegak{k-1} < k$, then $\kCoR{k-1}$-"terms@@CoRk" can be evaluated faster than by bottom-up evaluation of $\kFO{k}$.\footnote{For $k \le 3$, this holds as $\omegak{1} = 1$ and $\omegak{2} = \matrixexponent < 3$. Even for $k \ge 4$, $\omegak{k-1} < k$ has recently been announced (see \cref{sec:relwork}).}
Together with the translation of \cref{thm:fok-to-cork}, we have:
\begin{corollary}[simplified, \cref{sec:eval}]\label{cor:fok-upper}
Fix $k \ge 2$.
Every $\kFO{k}$-"sentence" $\fml$ can be evaluated in $2^{\asympO_k(\len{\fml})}\cdot(n^{\omegak{k-1}} + m)$ time on "structures" with $n$ "elements" and $m$ tuples.
\end{corollary}

\noindent
For $k \ge 3$, under the "orthogonal-vector hyperclique hypothesis" $\OVHCHyp{k}{k-1}{\omegak{k-1}}$ (see \cref{sec:lower-summary}), there is a fixed "sentence" over one binary "relation" whose "query evaluation" cannot be solved in $\asympO(m^{\omegak{k-1}-\eps})$ time for any $\eps > 0$ (\cref{thm:lower-summary}, by the reduction of~\cite[Lemma~69]{nakamuraFineGrainedDichotomyBoundedVariable2027}).
For $k = 3$, \Cref{cor:fok-upper} improves the bound $2^{\asympO(\len{\fml})}\cdot m^{\matrixexponent}$ of Nakamura and Uezato~\cite[Theorem~10]{nakamuraFineGrainedDichotomyBoundedVariable2027}.

\paragraph{Key ideas of the proofs.}
\begin{itemize}
\item \cref{thm:fok-to-cork}: \emph{"Atoms" with $k$ "free variables" as "conditions".}
$\kCoR{k-1}$ newly adds "conditions" to "compositions".
The translation turns each "quantifier@@fo" into "compositions" or their "duals", built from the scope of the "quantifier@@fo", which is a Boolean combination of "atoms" and maximally quantified "subformulas".
Among them, those with at most $k-1$ "free variables" fit into $(k-1)$-ary arguments of the "compositions",
but "atoms" with $k$ "free variables" do not.
We treat these "atoms" as "conditions" of the "compositions".
\item \cref{thm:dimension}: \emph{"Cai--F{\"u}rer--Immerman structures" over "powers of paths".}
Given a finite set of "FO-definable operators" on $(k-2)$-ary "relations",
to separate a $\kPP{k}$-"sentence" from all "terms@@Ops" of these "operators@@CFI", we use "Cai--F{\"u}rer--Immerman structures" (in the style of~\cite[Definition~5.4]{rossmanEquiRankHomomorphismPreservation2025}; cf.~\cite{furerCombinatorialPowerWeisfeilerLehman2017,neuenHomomorphismDistinguishingClosednessGraphs2024}) over a \kl[power of a path]{power of a sufficiently long path}.
We show that every "term@@Ops" preserves a correspondence between the $(k-2)$-tuples of these "structures".
Hence no such "term@@Ops" "expresses" that "sentence".
\item \cref{thm:transfer}: \emph{Evaluating "compositions" with "conditions".}
The "witnesses" of a "composition" whose "condition" has a "positive literal@@CoR" lie among the listed tuples of that "positive literal@@CoR"; otherwise, they are counted by one "$r$-wise matrix product", minus those among the listed tuples of the "negative literals@@CoR".
This argument is inspired by $\kFO{2}$ "query evaluation" in the sparse setting~\cite[Proposition~28]{nakamuraFineGrainedDichotomyBoundedVariable2027} (cf.~\cite[Lemma~9.1]{gaoCompletenessFirstorderProperties2018}).
\end{itemize}
\subsection{Related work}\label{sec:relwork}

\paragraph{Calculi of relations and relational algebra.}\AP
Tarski and Givant~\cite[\S3.9]{tarskiFormalizationSetTheory1987} presented a translation of $\kFO{3}$ into $\CoR$, by eliminating each "quantifier@@fo" with a "composition@@CoR".
The "$(k-1)$-wise composition" $\gcomp$ carries this idea to $k$ "variables".
The intermediate results of $\kCoR{k-1}$ are $(k-1)$-ary "relations", as those of Tarski's $\CoR$ are for $k = 3$,
whereas those of ""relational algebra"" with $k$ attributes~\cite{coddRelationalModelData1970,abiteboulFoundationsDatabases1995} and of ""cylindric algebras""~\cite{henkinCylindricAlgebrasPart1971} of dimension $k$~\cite[\S4.1]{venemaManyDimensionalModalLogic1991} are $k$-ary.
Brijder et al.~\cite[Corollary~8]{brijderMatricesKRelations2022} also showed that, for input "relations" and outputs of "arity" at most $k-1$, annotated "relational algebra" with $k$ attributes is as expressive as its fragment with $k-1$ attributes and a "composition" of the same form as $\gcomp$,
but their algebra has no "complement", and their result covers only inputs of "arity" at most $k-1$.
In our $\kCoR{k-1}$, we consider "complement" (with a level-by-level correspondence) and inputs of "arity" at least $k$ (through "conditions").
Additionally, the matrix query language MATLANG expresses all $\kFO{3}$-"formulas" with at most two "free variables" over binary "signatures"~\cite[Theorem~9]{brijderExpressivePowerQuery2019}, and its fragment without arbitrary pointwise functions corresponds to the positive "relational algebra" on $K$-relations with three attributes~\cite[Theorem~14]{brijderMatricesKRelations2022}.

\paragraph{Finite sets of first-order definable operators.}
Hodkinson showed that, over a class of partial orders with unary "relations", no finite set of "FO-definable operators" on unary "relations" "expresses" all $\kFO{3}$-"formulas" with one "free variable"~\cite[Theorems~7.3 and~7.4]{hodkinsonFiniteHDimensionDoes1994}.
In \Cref{thm:dimension}, we give a result of this kind for every $k \ge 2$: over finite "structures" with one binary "relation", no finite set of "FO-definable operators" on $(k-2)$-ary "relations" "expresses" all $\kPP{k}$-"sentences".

\paragraph{Algorithms for fragments of $\kFO{k}$.}\AP
There exist faster algorithms than bottom-up evaluation, e.g., for ""conjunctive queries"" via matrix multiplication~\cite{deepFastJoinProject2020,abokhamisFastMatrixMultiplication2025}, and for "prenex normal form"~\cites[Theorem~1.4]{gaoCompletenessFirstorderProperties2018}[Corollary~1.3]{williamsFasterDecisionFirstorder2014}.
Bringmann and Slusallek~\cite[\S\S5.2 and~5.3]{bringmannCurrentAlgorithmsDetecting2021} give a dynamic programming algorithm for the colored version of subgraph isomorphism with pattern graphs of ""treewidth"" at most $k-1$, using the "Boolean $(k-1)$-wise matrix product".
Such graphs correspond to the $\kPP{k}$-"sentences"~\cite[Theorem~12]{dalmauConstraintSatisfactionBounded2002}.
Bringmann and Slusallek also showed that this product can be computed in $\asympO(n^{k-\eps})$ time for some $\eps > 0$ iff $k$-""hypercliques"" in $(k-1)$-""uniform hypergraphs"" can be detected in $\asympO(n^{k-\eps'})$ time for some $\eps' > 0$~\cite[Theorem~49]{bringmannCurrentAlgorithmsDetecting2021}.
In contrast, our bounds cover full $\kFO{k}$.

\paragraph{Fine-grained dichotomy and recent algorithms.}
Over sparse "structures", Nakamura and Uezato~\cite[Lemma~18]{nakamuraFineGrainedDichotomyBoundedVariable2027} 
showed that for $k\ge 4$, the class of $\kPP{k}$-"sentences" cannot be evaluated in $\asympO(m^{k-\eps})$ time for any $\eps > 0$ under the "orthogonal-vector hyperclique hypothesis" $\OVHCHyp{k}{k-1}{k}$~\cite[\S4.1]{nakamuraFineGrainedDichotomyBoundedVariable2027} (see \cref{hyp:ovhc}).\footnote{In \cite[Theorem~8]{nakamuraFineGrainedDichotomyBoundedVariable2027}, the same lower bound is stated under the \SparseMAXxSATHypothesis{(k-1)} (see also \Cref{app:sparse-maxsat}).}
In contrast, recent preprints announced faster algorithms for "hypercliques"~\cite{almanFindingHypercliquesFaster2026,fischerHypercliqueHypothesisFalse2026,chanThreeUniformHypercliqueHypothesis2026}, including $\asympO(n^{k-\eps})$ time for $\MP_{k-1}$ (\cref{sec:gp}) for every $k \ge 4$~\cite[Theorem~3]{almanFindingHypercliquesFaster2026} (\cite[Theorem~3]{almanFindingHypercliquesFaster2026} is stated for $0/1$ tensors; binary expansion of the entries extends it to tensors with polynomially bounded integer entries).
By \cref{cor:fok-upper,thm:lower-summary}, $\OVHCHyp{k}{k-1}{\gamma}$ fails for every $\gamma > \omegak{k-1}$.
Hence the algorithm gives $\omegak{k-1} < k$, which refutes $\OVHCHyp{k}{k-1}{k}$ for $k \ge 4$.
Thus the exponent $k$ is replaced by $\omegak{k-1}$ even for $k \ge 4$ (\cref{sec:lower-summary}), as Alman and Vassilevska Williams did for $k = 3$ with the \intro*\OVTriangle{} hypothesis~\cite[\S1.1]{almanOVGraphsAre2020}.
\subsection{Organization}\label{sec:organization}
\Cref{sec:prelim} fixes notation.
\Cref{sec:cork} defines $\kCoR{r}$.
\Cref{sec:translation} shows that $\kCoR{k-1}$-"terms@@CoRk" and $\kFO{k}$-"formulas" have the same expressive power (\cref{thm:fok-to-cork}).
\Cref{sec:dimension} shows that the "arity" $k-1$ is optimal (\cref{thm:dimension}).
\Cref{sec:eval} shows that $\kCoR{r}$-"terms@@CoRk" $\termA$ can be evaluated in $\asympO_r(\len{\termA}\cdot (n^{\omegak{r}} + m))$ time and gives a conditional lower bound.
\Cref{sec:conclusion} concludes this paper.
\section{Preliminaries}\label{sec:prelim}\AP
For an integer $b \ge 0$, let $\intro*\rangeone{b} \defeq \set{1,\dots,b}$.
Let $X$ be a set. We write $\intro*\card{X}$ for its cardinality.
For a ""vector"" $v$, we write $v\intro*\ith{i}$ for the entry of $v$ at ""position"" $i$.
For a statement $P$, $\intro*\iverson{P}$ is $1$ if $P$ holds and $0$ otherwise.
We write $\asympO_{k}(-)$ instead of $\asympO(-)$ to denote that the parameter $k$ is fixed, and similarly for several parameters, such as $\asympO_{k,\eps}(-)$.

\paragraph{Structures.}\AP
A ""relational signature"" (henceforth, \reintro*\kl{signature}) $\intro*\sig$ is a set of ""relation symbols"".
Each $R \in \sig$ has a nonnegative integer ""arity"", denoted by $\intro*\arity{R}$.
We write $\intro*\sigarity{\sig}$ for the supremum of the "arities" in $\sig$, taken in $\mathbb{N} \cup \set{\infty}$.
A ""structure"" $\struc$ over $\sig$ is a tuple $(\univ{\struc}, \set{R^{\struc}}_{R \in \sig})$, where the ""universe"" $\intro*\univ{\struc}$ is a nonempty finite set of ""elements"" and each $R^{\struc} \subseteq \univ{\struc}^{\arity{R}}$ is an $\arity{R}$-ary ""relation"".
We use two size measures for $\struc$:
\[
  \intro*\strucn{\struc} \defeq \card{\univ{\struc}}, \qquad \intro*\strucm{\struc} \defeq \max\bigl(1, \textstyle\sum_{R \in \sig} \card{R^{\struc}}\bigr).
\]
When there is no ambiguity, we simply write $n$ and $m$ for $\strucn{\struc}$ and $\strucm{\struc}$, respectively.
The input consists of $n$ together with explicit lists of the tuples of the "relations".
A ""structure-homomorphism"" from $\struc$ to a "structure" $\struc[2]$ over $\sig$ is a map $h\colon \univ{\struc} \to \univ{\struc[2]}$ such that $(h(a_1),\dots,h(a_r)) \in R^{\struc[2]}$ for every $R \in \sig$ and $(a_1,\dots,a_r) \in R^{\struc}$.
The ""Gaifman graph"" of $\struc$ is the undirected graph on $\univ{\struc}$ with an edge $\set{a,b}$ for all distinct $a, b$ that occur in a common tuple of some $R^{\struc}$.

\paragraph{Syntax of $\kFO{k}$.}\AP
We use $x, y, z, \dots$ to denote ""variables"".
We write $\intro*\FO\intro*\sigres{\sig}$ for the set of ""first-order formulas"" with ""equality"" (henceforth, \reintro*\kl{formulas}) over $\sig$, given by the following grammar:
\[
  \fml, \fml[2] ~\Coloneqq~ R(x_1,\dots,x_{\arity{R}}) \mid x = y \mid \top \mid \bot \mid \fml \land \fml[2] \mid \fml \lor \fml[2] \mid \exists x.\, \fml \mid \forall x.\, \fml \mid \lnot \fml \qquad (R \in \sig).
\]
An ""atom"" is either $R(x_1,\dots,x_{\arity{R}})$ or $x = y$.
We represent "formulas" as "directed acyclic graphs" (""DAGs"") to allow sharing of common ""subformulas"".
The semantics are defined on the unfolded tree of the "DAG", i.e., each bound "variable" is captured by a single ""quantifier@@fo"".
The ""nodes"" of the "DAG" are "relation symbols", "variables", and logical connectives.
The ""size"" $\intro*\len{\fml}$ (or ""DAG size"") of a "formula" $\fml$ is defined as the number of edges in the "DAG" representation of $\fml$.
We say that $\fml$ is ""DAG-represented"" in general, and ""tree-represented"" if its "DAG" is a tree.
The ""tree size"" $\intro*\treelen{\fml}$ of $\fml$ is the "size" of the unfolded tree of its "DAG"; thus $\len{\fml} \le \treelen{\fml}$, with equality if $\fml$ is "tree-represented".

\AP
We write $\intro*\FV(\fml)$ for the set of ""free variables"" in $\fml$. A ""sentence"" is a "formula" without "free variables".
We write $\intro*\vars(\fml)$ for the set of "variables" (free or bound) occurring in $\fml$.
We denote by $\intro*\kFO{k}$ the set of "formulas" using at most $k$ distinct "variables", i.e., $\card{\vars(\fml)} \le k$.
We consider the following syntactic fragments of $\kFO{k}$.
""Primitive positive"" "formulas" ($\intro*\kPP{k}$) are built from "atoms" using $\land$ and $\exists$.
""Existential positive"" "formulas" ($\intro*\kEP{k}$) additionally allow $\lor$, and ""positive"" "formulas" ($\intro*\kPFO{k}$) additionally allow $\forall$~\cite{kozenPositiveFirstOrderLogic1981}.
We also consider "formulas" in ""prenex normal form"".
A "formula" is in ""negation normal form"" ("NNF") if $\lnot$ occurs only in front of "atoms"; pushing negations inward by ""De Morgan's laws"" gives the "NNF" of a "formula", which has the same "variables".

\AP
A ""quantifier language"" is a set of words over $\set{\exists,\forall}$; we write a word $w$ also for $\set{w}$.
The "quantifier language" of a "formula" consists of the subsequences of the words read along its root-to-leaf paths in the "DAG",
where each "quantifier@@fo" $\exists x$ or $\forall x$ is read as $\exists$ or $\forall$ if it is below an even number of negations, and as $\forall$ or $\exists$ if it is below an odd number of negations.
A "formula" is ""quantifier-free"" if its "quantifier language" consists of the empty word only, and its ""quantifier rank"" is the maximal length of the words in its "quantifier language", i.e., the maximal nesting depth of "quantifiers@@fo".
For a "quantifier language" $\qlang$, $\intro*\kFOq{k}{\qlang}$ is the set of $\kFO{k}$-"formulas" whose "quantifier language" is included in the set of subsequences of the words in $\qlang$.
For $\ell \ge 0$, let $\intro*\fSigma{\ell} \defeq \exists^*\forall^*\exists^*\cdots$ and $\intro*\fPi{\ell} \defeq \forall^*\exists^*\forall^*\cdots$, with $\ell$ factors each;
then, $\kFOq{k}{\fSigma{\ell}}$ and $\kFOq{k}{\fPi{\ell}}$ form the levels of the "quantifier-alternation hierarchy" of $\kFO{k}$.

\paragraph{Semantics of $\kFO{k}$.}\AP
For a "formula" $\fml \in \FO\sigres{\sig}$, a "structure" $\struc$ over $\sig$, and a ""valuation"" $\val$ (a partial map from "variables" to $\univ{\struc}$ whose domain contains $\FV(\fml)$), we write $\struc, \val \intro*\satisfies \fml$ to mean that $\fml$ is true in $\struc$ under $\val$.
We simply write $\struc \satisfies \fml$ when $\fml$ is a "sentence".
For a "formula" $\fml(x_1,\dots,x_\ell)$ with pairwise distinct $x_1,\dots,x_\ell$ such that $\FV(\fml) \subseteq \set{x_1,\dots,x_\ell}$ and "elements" $a_1,\dots,a_\ell \in \univ{\struc}$, we write $\struc \satisfies \fml(a_1,\dots,a_\ell)$ for $\struc, \set{x_i \mapsto a_i \mid i \in \rangeone{\ell}} \satisfies \fml$.
Two "formulas" $\fml$ and $\fml[2]$ are ""semantically equivalent"", written $\fml \intro*\semeq \fml[2]$, if they are satisfied by the same "structures" and "valuations".
The ""canonical conjunctive query"" of a "structure" $\struc$ with "elements" $v_1,\dots,v_n$ (regarded as "variables") is the "sentence"
\[\intro*\CQ{\struc} \defeq \exists v_1 \cdots \exists v_n.\, \bigwedge_{R \in \sig,\ \bar u \in R^{\struc}} R(\bar u).\]
Note that $\struc[2] \satisfies \CQ{\struc}$ iff there is a "structure-homomorphism" from $\struc$ to $\struc[2]$.

\paragraph{Query evaluation.}\AP
For a class $\fmlclass \subseteq \FO\sigres{\sig}$, the ""model-checking problem"" $\intro*\MC{\fmlclass}$ is the following decision problem:
given a "sentence" $\fml$ in $\fmlclass$ and a "structure" $\struc$ over $\sig$, decide whether $\struc \satisfies \fml$.
We use Boolean "query evaluation" and "sentence" "model checking" interchangeably.
Throughout the paper, we work in the ""word-RAM model"" with words of $\asympTheta_k(\log(n+m))$ bits.
We restrict the input "structure" to the "relation symbols" occurring in $\fml$, so $m$ counts only their tuples.
For $\kFO{k}$-"sentences" we may assume $n \le k(m+1) = \asympO_k(m)$, as all but at most $k$ isolated "elements" can be removed in linear time, cf.~\cite[Proposition~6]{nakamuraFineGrainedDichotomyBoundedVariable2027}.\footnote{\cite[Proposition~6]{nakamuraFineGrainedDichotomyBoundedVariable2027} uses the bound $n \le \sigarity{\sig}\cdot m + k$, by eliminating isolated "elements". Tuples with more than $k$ distinct entries satisfy no "atom" of an $\kFO{k}$-"formula", as in the projection of~\cite[Lemma~23]{nakamuraFineGrainedDichotomyBoundedVariable2027}; removing them first, we obtain $n \le k(m+1)$.}

\paragraph{Matrix products and their exponents.}\label{sec:gp}\AP
For a tuple $\bar a$, a "position" $i$ and an "element" $c$, $\intro*\upd{\bar a}{i}{c}$ is the tuple obtained by replacing $\bar a\ith{i}$ with $c$.
For $r \ge 1$ and tensors $A_1,\dots,A_{r}\colon \rangeone{n}^{r} \to \mathbb{Z}$, the ""$r$-wise matrix product""~\cite{gnangSpectralTheoryTensors2011,williamsFasterDecisionFirstorder2014,lincolnTightHardnessShortest2018,bringmannCurrentAlgorithmsDetecting2021} is the tensor
\[
  \intro*\MP_{r}(A_1,\dots,A_{r})(\bar a) \defeq \sum_{c \in \rangeone{n}} \prod_{i=1}^{r} A_i(\upd{\bar a}{i}{c}) \qquad (\bar a \in \rangeone{n}^{r}).
\]
For $r = 2$, $\MP_2(A_1,A_2) = A_2 A_1$ is ordinary matrix multiplication, with the factors swapped.
For $0/1$ tensors, the support of $\MP_{r}$ is the ""Boolean $r$-wise matrix product""; for $r = 2$, it is ""Boolean matrix multiplication"".
We identify an $r$-ary "relation" on an $n$-element "universe" with its $0/1$ tensor.

\AP
As for matrix multiplication~\cite[\S1]{almanMoreAsymmetryYields2025}, let $\intro*\omegak{r}$ be the infimum of all real numbers $\beta$ such that $\MP_{r}$ of tensors with polynomially bounded integer entries can be computed in $\asympO(n^{\beta})$ time.
For $r = 2$, this is the definition of the ""exponent of matrix multiplication"" $\intro*\matrixexponent$ in~\cite[\S1]{almanMoreAsymmetryYields2025}, so $\omegak{2} = \matrixexponent$.
Clearly $r \le \omegak{r} \le r+1$, as the product has $n^{r}$ entries, each a sum of $n$ products; in particular, $\omegak{1} = 1$.
As usual, in upper bounds, $\asympO(n^{\omegak{r}})$ means $\asympO_{r,\eps}(n^{\omegak{r}+\eps})$ for every $\eps > 0$, also inside larger bounds.
\section{\texorpdfstring{$\kCoR{r}$: A Calculus of $r$-ary Relations}{CoR\textasciicircum r: A calculus of r-ary relations}}\label{sec:cork}
In this section, we define $\kCoR{r}$, a calculus of $r$-ary "relations"; $\kCoR{k-1}$ serves as a normal form of $\kFO{k}$-"formulas" with at most $k-1$ "free variables".

\begin{definition}[$\kCoR{r}$]\label{def:cork}
\AP
Let $r \ge 1$. $\intro*\kCoR{r}$-""terms@@CoRk"" over an (arbitrary) "signature" $\sig$ are generated by%
\phantomintro(CoR){atoms}\phantomintro{relation atoms}\phantomintro{diagonals}\phantomintro{union}\phantomintro{intersection}%
\phantomintro{complement}\phantomintro{$r$-wise compositions with conditions}\phantomintro{duals}%
\rlap{$\phantomintro*\relatom{}{}\phantomintro*\cordiag{}{}\phantomintro*\corcup\phantomintro*\corcap\phantomintro*\corcompl{}$}%
\begin{align*}
  \termA ~\Coloneqq~ & \relatom{R}{\bar\imath} \mid \reintro*\cordiag{i}{j} \quad (\bar\imath \in \rangeone{r}^{\arity{R}}, i, j \in \rangeone{r}) \tag*{[\reintro(CoR){atoms} over $\rangeone{r}$: \reintro{relation atoms} $\reintro*\relatom{R}{\bar\imath}$ and \reintro{diagonals} $\cordiag{i}{j}$]}\\
  \mid~ & \termA \corcup \termA \mid \termA \corcap \termA \mid \corcompl{\termA} \tag*{[\reintro{union} $\reintro*\corcup$, \reintro{intersection} $\reintro*\corcap$, and \reintro{complement} $\reintro*\corcompl{}$]}\\
  \mid~ & \gcomp_{\Gamma}(\termA_1,\dots,\termA_{r}) \mid \gcompdual_{\Gamma}(\termA_1,\dots,\termA_{r}) \tag*{[\reintro{$r$-wise compositions with conditions} $\gcomp_{\Gamma}$ and \reintro{duals} $\gcompdual_{\Gamma}$],}
\end{align*}
where the ""condition"" $\Gamma$ is a $\kCoR{r+1}$-"term@@CoRk" that is an "intersection" of ""literals@@CoR"" ($\cordiag{1}{1}$ if there is none) in which every "position" of $\rangeone{r+1}$ occurs;
here, a "literal@@CoR" is either a ""positive literal@@CoR"", an "atom@@CoR" $\alpha$ over the "positions" $\rangeone{r+1}$ ($\relatom{R}{\bar\imath}$ with $\bar\imath \in \rangeone{r+1}^{\arity{R}}$, or $\cordiag{i}{j}$ with $i, j \in \rangeone{r+1}$), or a ""negative literal@@CoR"", the "complement" $\corcompl{\alpha}$ of such an "atom@@CoR" $\alpha$.\footnote{For $r \ge 2$, a "diagonal" has only two "positions", so "conditions" contain no "diagonals" and no "complements" of "diagonals".}
\end{definition}
We write $\intro*\corbot$ for the ""empty relation"" $\corcompl{\cordiag{1}{1}}$ and $\intro*\cortop$ for the ""full relation"" $\cordiag{1}{1}$.
We write the (pure) ""$r$-wise composition"" $\intro*\gcomp$ and its "dual" $\intro*\gcompdual$ for the case where the "conditions" are empty.

Given a "structure" $\struc$ over $\sig$, the ""semantics@@CoR"" $\intro*\sem{\termA}^{\struc} \subseteq \univ{\struc}^{r}$ is defined by
\begin{align*}
  \sem{\relatom{R}{i_1 i_2 \cdots i_{\arity{R}}}}^{\struc} &\defeq \set{\bar a \mid (\bar a\ith{i_1},\bar a\ith{i_2},\dots,\bar a\ith{i_{\arity{R}}}) \in R^{\struc}}, &
  \sem{\termA \corcup \termB}^{\struc} &\defeq \sem{\termA}^{\struc} \cup \sem{\termB}^{\struc},\\
  \sem{\cordiag{i}{j}}^{\struc} &\defeq \set{\bar a \mid \bar a\ith{i} = \bar a\ith{j}}, &
  \sem{\termA \corcap \termB}^{\struc} &\defeq \sem{\termA}^{\struc} \cap \sem{\termB}^{\struc},\\
  & &
  \sem{\corcompl{\termA}}^{\struc} &\defeq \univ{\struc}^{r} \setminus \sem{\termA}^{\struc},\\
  \sem{\gcomp_{\Gamma}(\termA_1,\dots,\termA_{r})}^{\struc} &\defeq \set{\bar a \in \univ{\struc}^{r} \mid \exists c \in \univ{\struc},~ (\bar a, c) \in \sem{\Gamma}^{\struc} \text{ and } \forall i \in \rangeone{r},~ \upd{\bar a}{i}{c} \in \sem{\termA_i}^{\struc}},\span\span\\
  \sem{\gcompdual_{\Gamma}(\termA_1,\dots,\termA_{r})}^{\struc} &\defeq \set{\bar a \in \univ{\struc}^{r} \mid \forall c \in \univ{\struc},~ (\bar a, c) \in \sem{\Gamma}^{\struc} \text{ implies } \exists i \in \rangeone{r},~ \upd{\bar a}{i}{c} \in \sem{\termA_i}^{\struc}}.\span\span
\end{align*}
Here, $\sem{\Gamma}^{\struc} \subseteq \univ{\struc}^{r+1}$ is the "semantics@@CoR" of the $\kCoR{r+1}$-"term@@CoRk" $\Gamma$.

\noindent\AP
For "variables" $\bar y = y_1,\dots,y_{r}$, the $\kCoR{r}$ atomic "formula" $\termA(y_1,\dots,y_{r})$ (written $\termA(\bar y)$) holds in $\struc$ under a "valuation" $\val$ iff $(\val(y_1),\dots,\val(y_{r})) \in \sem{\termA}^{\struc}$.
"Semantic equivalence" $\semeq$ extends to these "formulas" and to "first-order formulas" built from them, and two "terms@@CoRk" $\termA$ and $\termB$ are "semantically equivalent", written $\termA \semeq \termB$, if they have the same "semantics@@CoR" in every "structure".
For distinct "variables" $y_1,\dots,y_{r}$,
a "term@@CoRk" $\termA$ \intro{expresses} a "formula" $\fml$ with $\FV(\fml) \subseteq \set{y_1,\dots,y_{r}}$ if $\termA(y_1,\dots,y_{r}) \semeq \fml$, that is, if they ""express the same query"".
The "size" $\len{\termA}$ is the number of edges of the "DAG" representation of $\termA$, as for "formulas": the "positions" are "nodes", like "variables", and an "atom@@CoR" has an edge to each "position" in it, counted with multiplicity.
In this "DAG", each "condition" is a "node" whose children are its "literals@@CoR", and each "negative literal@@CoR" $\corcompl{\alpha}$ is a "node" whose child is $\alpha$; different "compositions" may share these "nodes".
For "variables" $\bar x = (x_1,\dots,x_{r})$ and a "variable" $z$ not in $\bar x$, the "compositions" and their "duals" satisfy
\begin{align}
  \gcomp_{\Gamma}(\termA_1,\dots,\termA_{r})(x_1,\dots,x_{r}) &\;\semeq\; \exists z.\, \bigl(\Gamma(\bar x, z) \land \textstyle\bigwedge_{i} \termA_i(\upd{\bar x}{i}{z})\bigr), \tag{$\gcompnolink_{\Gamma}$-eq}\label{eq:comp}\\
  \gcompdual_{\Gamma}(\termA_1,\dots,\termA_{r})(x_1,\dots,x_{r}) &\;\semeq\; \forall z.\, \bigl(\Gamma(\bar x, z) \to \textstyle\bigvee_{i} \termA_i(\upd{\bar x}{i}{z})\bigr), \tag{$\gcompdualnolink_{\Gamma}$-eq}\label{eq:dual}
\end{align}
and these "formulas" use at most $r+1$ "variables".
An "element" $c$ with $(\bar a, c) \in \sem{\Gamma}^{\struc}$ and $\upd{\bar a}{i}{c} \in \sem{\termA_i}^{\struc}$ for all $i \in \rangeone{r}$ is a ""witness"" of the "composition" at $\bar a$.

\begin{remark}\label{rem:conditions-needed}
The "conditions" are needed when $\sigarity{\sig} \ge r+1$: for an $(r+1)$-ary $R \in \sig$, no "term@@CoRk" without "conditions" "expresses" $\exists x_1 \cdots \exists x_{r+1}.\, R(x_1,\dots,x_{r+1})$.
Let $R^{\struc}$ be a singleton "relation" whose tuple has $r+1$ distinct entries.
Deleting this tuple makes the "sentence" false but, by induction on "terms@@CoRk", does not change the value of any "term@@CoRk" without "conditions": outside "conditions", a "relation atom" has only $r$ "positions", so it tests only tuples with at most $r$ distinct entries.
\end{remark}

\begin{remark}\label{rem:conditions-equality}
For $r = 1$, "equality" is also used in "conditions": over the empty "signature", every $\kCoR{1}$-"term@@CoRk" without "conditions" denotes $\cortop$ or $\corbot$, by induction on "terms@@CoRk", so none "expresses" $\exists x_1 \exists x_2.\, x_1 \ne x_2$.
\end{remark}

\AP
For $r = 2$ and binary "signatures", the $\intro*\kCoRcf{2}$-"terms@@CoRk", i.e., the $\kCoR{2}$-"terms@@CoRk" without "conditions", are ""Tarski's calculus of relations"" $\intro*\CoR$~\cite{tarskiCalculusRelations1941}, up to linear-time translations in both directions:

\begin{proposition}[\cref{app:guard-free}]\label{prop:cork-basics}
\savestatement{prop:cork-basics}{Over binary "signatures", $\CoR$-"terms@@CoR" and $\kCoRcf{2}$-"terms@@CoRk" translate into each other in linear time, preserving the "semantics@@CoR".}
\end{proposition}
\section{\texorpdfstring{Expressive Power Equivalence of $\kFO{k}$ and $\kCoR{k-1}$}{Expressive Power Equivalence of FO\textasciicircum k and CoR\textasciicircum(k-1)}}\label{sec:translation}
In this section, we show that $\kFO{k}$-"formulas" with at most $k-1$ "free variables" and $\kCoR{k-1}$-"terms@@CoRk" "express the same queries", level by level in "quantifier languages".
\AP
The ""quantifier language@@CoR"" of a "term@@CoRk" is defined as for "formulas" (\cref{sec:prelim}), reading $\gcomp_{\Gamma}$ as $\exists$, $\gcompdual_{\Gamma}$ as $\forall$, and "complements" as negations.
For a "quantifier language" $\qlang$, $\intro*\kCoRq{r}{\qlang}$ is the set of $\kCoR{r}$-"terms@@CoRk" whose "quantifier language@@CoR" is included in the set of subsequences of the words in $\qlang$.

From "terms@@CoRk" to "formulas", 
the standard bottom-up translation using the equivalences \eqref{eq:comp} and \eqref{eq:dual} shows the following.
\begin{proposition}[\cref{app:cor-to-fo}]\label{prop:cor-to-fo}
\savestatement{prop:cor-to-fo}{Every $\kCoR{k-1}$-"term@@CoRk" $\termA$ over a "signature" $\sig$ "expresses" an $\kFO{k}\sigres{\sig}$-"formula" with the same "quantifier language" and of "DAG size" $\asympO(k\cdot k!\cdot\len{\termA}) = \asympO_k(\len{\termA})$, which is computed in the same time.}
\end{proposition}

From "formulas" to "terms@@CoRk", we first give some examples.
\begin{example}[Paths, $k = 3$]\label{ex:paths}
Let $E$ be binary.
The "formula" $\fml(x_1,x_2)$ below, which reuses $x_1$, states that there is a path of length $3$ from $x_1$ to $x_2$,
which is translated as follows:
\[
  \fml(x_1,x_2) = \exists x_3.\,\bigl(E(x_1,x_3) \land \exists x_1.\,(E(x_3,x_1) \land E(x_1,x_2))\bigr) \;\semeq\; \gcomp\bigl(\gcomp(\relatom{E}{12}, \relatom{E}{12}),\, \relatom{E}{12}\bigr)(x_1,x_2).
\]
Indeed, by \eqref{eq:comp}, the "term@@CoRk" unfolds to $\exists z.\,\bigl(\exists z'.\,(E(z',x_2) \land E(z,z')) \land E(x_1,z)\bigr)$, which is $\fml$ up to the order of conjuncts when the "variables" $z$ and $z'$ are named $x_3$ and $x_1$.
So each "witness" takes the "position" of a "variable" that does not occur free in the "subformula" at hand; for instance, $x_3$ takes "position" $2$ in $E(x_1,x_3)$, where $x_2$ does not occur.
\end{example}

\begin{example}[Conditions, $k = 4$]\label{ex:conditions}
Let $R, S, T, P$ be ternary and $U$ of "arity" $4$, and let $\theta = R(x_4,x_2,x_3) \land S(x_1,x_4,x_3) \land T(x_1,x_2,x_4) \land \lnot U(x_1,x_2,x_3,x_4) \land P(x_1,x_2,x_3)$.
Then
\[
  \fml(x_1,x_2,x_3) = \exists x_4.\,\theta \;\semeq\; \bigl(\relatom{P}{123} \corcap \gcomp_{\corcompl{\relatom{U}{1234}}}(\relatom{R}{123}, \relatom{S}{123}, \relatom{T}{123})\bigr)(x_1,x_2,x_3).
\]
As in \cref{ex:paths}, the "variable" $z$ stands for $x_4$ and takes "positions" $1$, $2$ and $3$ in $R(x_4,x_2,x_3)$, $S(x_1,x_4,x_3)$ and $T(x_1,x_2,x_4)$, the "positions" of the absent $x_1$, $x_2$ and $x_3$.
The "atom" $P(x_1,x_2,x_3)$, in which $x_4$ does not occur, can stay outside the "composition".
In $\lnot U(x_1,x_2,x_3,x_4)$, all four "variables" occur free, so no "position" is left for $x_4$, and the "negative literal@@CoR" $\corcompl{\relatom{U}{1234}}$, with $z$ at "position" $4$, becomes the "condition".
\end{example}

\subsection{Translating \texorpdfstring{$\kFO{k}$}{FO\textasciicircum k} into \texorpdfstring{$\kCoR{k-1}$}{CoR\textasciicircum(k-1)}}\label{sec:translation-def}\AP
\AP
The ""q-literals"" of a "formula" $\theta$ in "NNF" are its "atoms", negated "atoms" and maximally quantified "subformulas", and we write $\intro*\QLit(\theta)$ for the set of "q-literals" of $\theta$.
If $\vars(\theta) \subseteq \set{x_1,\dots,x_k}$, each quantified "subformula" of $\theta$ has at most $k-1$ "free variables", so a "q-literal" of $\theta$ with $k$ "free variables" is an "atom" or a negated "atom".
For a "formula" $\theta$,
the ""disjunctive normal form"" $\intro*\DNF(\theta)$ and the ""conjunctive normal form"" $\intro*\CNF(\theta)$ of $\theta$ are sets of conjunctions and of disjunctions of "q-literals", respectively.

\AP
A ""position assignment"" is a tuple $\bar v = v_1 \cdots v_{k-1}$ of distinct "variables" among $x_1,\dots,x_k$.
We use $v_k$ to denote the "variable" among $x_1,\dots,x_k$ that is not in $\bar v$.

\AP
For a "position assignment" $\bar v$ and a conjunction $\Gamma$ of "q-literals" with $\vars(\Gamma) \subseteq \set{x_1,\dots,x_k}$, the ""$i$-th part"" $\Gamma_i$ of $\Gamma$, for $i \in \set{0,\dots,k}$, is the conjunction of some of the "q-literals" of $\Gamma$ and is given by
\[
\begin{aligned}
  \Gamma_0 &\defeq \textstyle\bigwedge\set{u \in \QLit(\Gamma) \mid \card{\FV(u)} = k}, \\
  \Gamma_i &\defeq \textstyle\bigwedge\set{u \in \QLit(\Gamma) \mid i = \min\set{j \in \rangeone{k} \mid v_j \notin \FV(u)}} \qquad \text{for } i \in \rangeone{k}.
\end{aligned}
\]
By definition, $\FV(\Gamma_i) \subseteq \set{v_1, \dots, v_k} \setminus \set{v_i}$ for each $i \in \rangeone{k}$
and $\FV(u) = \set{v_1,\dots,v_k}$ for every $u \in \QLit(\Gamma_0)$.
For a disjunction $\Delta$ of "q-literals", the disjunctions $\Delta_i$ are defined in the same way with $\protect\bigvee$ in place of $\protect\bigwedge$, and we write $\lnot\Delta_0$ also for the "NNF" of $\lnot\Delta_0$.

\Cref{fig:translation} gives the translation
from a "formula" in "NNF" with $\FV(\fml[2]) \subseteq \set{v_1,\dots,v_{k-1}}$
to a "term@@CoRk" $\intro*\trans{\bar v}(\fml[2])$, where $\bar v$ is a "position assignment".
Here, $\trans{\bar v v_k}$ applies the rules of \cref{fig:translation} with "positions" in $\rangeone{k}$; this is well defined, as quantified "formulas" are not in $\Gamma_0$ and $\Delta_0$.

\begin{figure}[!h]
\begin{rulesbox}
\small
\setlength{\abovedisplayskip}{1pt}\setlength{\belowdisplayskip}{1pt}
\[
\begin{aligned}
  \trans{\bar v}(R(v_{i_1},v_{i_2},\dots,v_{i_{\arity{R}}})) &\defeq \relatom{R}{i_1 i_2 \cdots i_{\arity{R}}} \\
  \trans{\bar v}(\lnot R(v_{i_1},v_{i_2},\dots,v_{i_{\arity{R}}})) &\defeq \corcompl{\relatom{R}{i_1 i_2 \cdots i_{\arity{R}}}}
\end{aligned}
\quad
\begin{aligned}
  \trans{\bar v}(v_i = v_j) &\defeq \cordiag{i}{j} \\
  \trans{\bar v}(v_i \ne v_j) &\defeq \corcompl{\cordiag{i}{j}}
\end{aligned}
\quad
\begin{aligned}
  \trans{\bar v}(\top) &\defeq \cortop \\
  \trans{\bar v}(\bot) &\defeq \corbot
\end{aligned}
\quad
\begin{aligned}
  \trans{\bar v}(\fml[2] \land \fml[3]) &\defeq \trans{\bar v}(\fml[2]) \corcap \trans{\bar v}(\fml[3])\\
  \trans{\bar v}(\fml[2] \lor \fml[3]) &\defeq \trans{\bar v}(\fml[2]) \corcup \trans{\bar v}(\fml[3])
\end{aligned}
\]
\[
\begin{aligned}
  \trans{\bar v}(\exists v_k.\,\theta) &\defeq \textstyle\corbigcup_{\Gamma \in \DNF(\theta)} \bigl(\trans{\bar v}(\Gamma_k) \corcap \gcomp_{\trans{\bar v v_k}(\Gamma_0)}\bigl(\trans{\upd{\bar v}{1}{v_k}}(\Gamma_1),\dots,\trans{\upd{\bar v}{k-1}{v_k}}(\Gamma_{k-1})\bigr)\bigr)\\
  \trans{\bar v}(\forall v_k.\,\theta) &\defeq \textstyle\corbigcap_{\Delta \in \CNF(\theta)} \bigl(\trans{\bar v}(\Delta_k) \corcup \gcompdual_{\trans{\bar v v_k}(\lnot\Delta_0)}\bigl(\trans{\upd{\bar v}{1}{v_k}}(\Delta_1),\dots,\trans{\upd{\bar v}{k-1}{v_k}}(\Delta_{k-1})\bigr)\bigr)\\
  \trans{\bar v}(Q v_i.\,\theta) &\defeq \trans{\upd{\bar v}{i}{v_k}}(Q v_i.\,\theta) \qquad (Q \in \set{\exists,\forall},\ i \in \rangeone{k-1})
\end{aligned}
\]
\end{rulesbox}
\caption{$\trans{\bar v}$: Translation from $\kFO{k}$ "formulas" with at most $k-1$ "free variables" in "NNF" into $\kCoR{k-1}$ (\cref{thm:fok-to-cork}).}
\label{fig:translation}
\Description{Inductive definition of the translation T_v of k-variable formulas into terms, with one case per connective; an existential quantifier over the variable outside v becomes a union, over the conjunctions of the disjunctive normal form of the scope, of compositions with conditions, whose arguments are the q-literals translated with the quantified variable at the position of a variable that does not occur free in them, and whose conditions are the intersections of the q-literals with k free variables; a universal quantifier dually becomes an intersection of duals, whose conditions are the intersections of the negations of such literals.}
\end{figure}
 
\begin{lemma}[\cref{app:fo-to-cor}]\label{lem:fo-to-cor}
\savestatement{lem:fo-to-cor}{For every $\kFO{k}\sigres{\sig}$-"formula" $\fml$ with at most $k-1$ "free variables", a $\kCoR{k-1}$-"term@@CoRk" over $\sig$ that "expresses" $\fml$ and whose "quantifier language" is included in that of $\fml$ is computed in $k\cdot k!\cdot 2^{\asympO(\len{\fml})} = 2^{\asympO_k(\len{\fml})}$ time.}
\end{lemma}
\begin{proof}[Proof sketch]
After renaming bound "variables" and passing to "NNF",
a "formula" $\fml$ with $\FV(\fml) \subseteq \set{y_1,\dots,y_{k-1}}$ becomes $\trans{y_1 \cdots y_{k-1}}(\fml)$.
By induction, $\trans{\bar v}(\fml[2])(\bar v) \semeq \fml[2]$ for every "position assignment" $\bar v$ and every "formula" $\fml[2]$ in "NNF" with $\FV(\fml[2]) \subseteq \set{v_1,\dots,v_{k-1}}$.
The main case is $\fml[2] = \exists v_k.\,\theta$.
Then 
\begin{align*}
  \trans{\bar v}(\fml[2])(\bar v)
  &\;\semeq\; \textstyle\bigvee_{\Gamma \in \DNF(\theta)} \bigl(\trans{\bar v}(\Gamma_k)(\bar v) \land \exists v_k.\, \bigl(\Gamma_0 \land \bigwedge_{i \in \rangeone{k-1}} \trans{\upd{\bar v}{i}{v_k}}(\Gamma_i)(\upd{\bar v}{i}{v_k})\bigr)\bigr)\\
  &\;\semeq\; \textstyle\bigvee_{\Gamma \in \DNF(\theta)} \exists v_k.\, \Gamma \;\semeq\; \exists v_k.\,\theta,
\end{align*}
by \eqref{eq:comp} with $z$ renamed to $v_k$, and by induction, as the "free variables" of $\Gamma_i$ are among $\upd{\bar v}{i}{v_k}$ for $i \in \rangeone{k-1}$ and among $\bar v$ for $i = k$: $v_k$ is at "position" $i$, where the "composition" puts its "witness".
Each "quantifier@@fo" becomes a "union" of "compositions" or an "intersection" of "duals", and distribution preserves the polarities of $\theta$, so the "quantifier language" does not grow.

For the "size", we memoize one "term@@CoRk" for each "node" of $\fml$ and each of the at most $k!$ "position assignments".
Only the steps for $\exists v_k.\,\theta$ and $\forall v_k.\,\theta$ blow up: 
$\DNF(\theta)$ and $\CNF(\theta)$ have at most $2^{\card{\QLit(\theta)}}$ elements and are computed in $2^{\asympO(\card{\QLit(\theta)})} \cdot \len{\theta}$ time, so such a step has "size" and time $2^{\asympO(\card{\QLit(\theta)})} \cdot \asympO(k + \len{\theta})$.
As $\card{\QLit(\theta)} \le \len{\fml}$, summing over the at most $\len{\fml}$ "quantifiers@@fo" and the "position assignments" gives a "DAG size" and running time of $k\cdot k!\cdot 2^{\asympO(\len{\fml})} = 2^{\asympO_k(\len{\fml})}$.
\end{proof}

\begin{restatedbody}[Expressive power equivalence]{thm:fok-to-cork}
\savestatement{thm:fok-to-cork}{Fix $k \ge 2$, a "signature" $\sig$ and a "quantifier language" $\qlang$.
Every $\kCoRq{k-1}{\qlang}$-"term@@CoRk" $\termA$ over $\sig$ "expresses" an $\kFOq{k}{\qlang}\sigres{\sig}$-"formula" of "DAG size" $\asympO(k\cdot k!\cdot\len{\termA}) = \asympO_k(\len{\termA})$.
Conversely, for every $\kFOq{k}{\qlang}\sigres{\sig}$-"formula" $\fml$ with at most $k-1$ "free variables",
a $\kCoRq{k-1}{\qlang}$-"term@@CoRk" "expressing" $\fml$ is computed in $k\cdot k!\cdot 2^{\asympO(\len{\fml})} = 2^{\asympO_k(\len{\fml})}$ time, so its "DAG size" is $2^{\asympO_k(\len{\fml})}$.}
\end{restatedbody}
\begin{proof}
By \cref{prop:cor-to-fo,lem:fo-to-cor}, as the "quantifier language" of the "formula" of \cref{prop:cor-to-fo} is that of the "term@@CoRk", and that of the "term@@CoRk" of \cref{lem:fo-to-cor} is included in that of the "formula".
\end{proof}
With $\qlang = \fSigma{\ell}$ and $\qlang = \fPi{\ell}$, \cref{thm:fok-to-cork} gives the levels of the "quantifier-alternation hierarchy".
Additionally, with $\qlang$ the words of length at most $q$, it bounds the "quantifier rank" by $q$.

The translation of \cref{fig:translation} generalizes the translation of Nakamura~\cite[Corollary~3.14]{nakamuraExpressivePowerSuccinctness2022} for $k = 3$ and binary "signatures".
For general $k$, "position assignments" place the "q-literals" at "positions", and "conditions" take the "q-literals" with $k$ "free variables", so that "relations" of any "arity" are covered.

\noindent
For $k \ge 3$, over "signatures" of "arity" at most $k-1$, there are no "q-literals" with $k$ "free variables", so the "conditions" of \cref{fig:translation} are empty, and "$(k-1)$-wise compositions" and their "duals" suffice.
For $\kEP{k}$-"formulas", this is the Boolean case of~\cite[Corollary~8]{brijderMatricesKRelations2022}.

Additionally, over a fixed finite "signature", the translation of \cref{thm:fok-to-cork} also takes $2^{\asympO_{k,\sig}(\treelen{\fml}/\log\treelen{\fml})}$ time, where $\treelen{\fml}$ is the "tree size" of $\fml$ (\cref{cor:sizes-fixed} in \cref{app:sizes-fixed}); for "tree-represented" "formulas", where $\treelen{\fml} = \len{\fml}$, this improves the bound $2^{\asympO_k(\len{\fml})}$.
\section{\texorpdfstring{$(k-1)$-ary Is Optimal: Inexpressibility by Operators on $(k-2)$-ary Relations}{(k-1)-ary is optimal: inexpressibility by operators on (k-2)-ary relations}}\label{sec:dimension}
In this section, we prove \cref{thm:dimension}: the "arity" $k-1$ in \cref{thm:fok-to-cork} cannot be reduced, even when "expressing" $\kPP{k}$-"sentences" over one binary "relation".

\subsection{First-order definable operators}\label{sec:fo-ops}\AP
We consider operators defined by  "FO formulas".
For $p, j \ge 0$,
an ""FO-definable operator"" on $j$-ary "relations" over a "signature" $\sig$ is a symbol $g$ given together with an "FO formula" $\fml[2]_g$.
Here $\fml[2]_g$ has $p$ fresh $j$-ary ""relation variables"" $X_1,\dots,X_p$, that is, $\fml[2]_g$ is over $\sig \cup \set{X_1,\dots,X_p}$, and $\FV(\fml[2]_g) \subseteq \set{y_1,\dots,y_j}$.
The "quantifier rank" of $g$ is that of $\fml[2]_g$.
For a set $\intro*\Ops$ of such "operators@@CFI", the ""$\Ops$-terms"" are built inductively: if $g \in \Ops$, $\fml[2]_g$ has $p \ge 0$ "relation variables", and $\termA_1,\dots,\termA_p$ are "$\Ops$-terms", then $g(\termA_1,\dots,\termA_p)$ is an "$\Ops$-term".
The value of an "$\Ops$-term" on a "structure" $\struc$ over $\sig$ is the $j$-ary "relation" inductively defined by
\[ \sem{g(\termA_1,\dots,\termA_p)}^{\struc} = \set{\bar a \mid (\struc, \set{X_1 \mapsto \sem{\termA_1}^{\struc},\dots,X_p \mapsto \sem{\termA_p}^{\struc}}) \satisfies \fml[2]_g(\bar a)}. \]
We say that an "$\Ops$-term" $\termA$ "expresses" a "formula" $\fml$ with $\FV(\fml) \subseteq \set{y_1,\dots,y_j}$ if $\sem{\termA}^{\struc} = \set{\bar a \mid \struc \satisfies \fml(\bar a)}$ for every "structure" $\struc$ over $\sig$.
We say that $\Ops$ "expresses" $\fml$ if some "$\Ops$-term" "expresses" $\fml$.

$\kCoR{k-1}$ over a finite $\sig$
is an example of the "$\Ops$-terms", with a set $\Ops$ of "FO-definable operators" of "quantifier rank" at most $1$ on $(k-1)$-ary "relations", where $\Ops$ is finite up to "semantic equivalence" of the "conditions".
However, the "arity" cannot be reduced to $k-2$ for any bound on the "quantifier rank", even over one binary "relation":

\begin{restatedbody}[Optimality of the arity]{thm:dimension}
Fix $k \ge 2$ and $q \ge 1$. No set of "FO-definable operators" of "quantifier rank" at most $q$ on $(k-2)$-ary "relations" "expresses" all $\kPP{k}$-"sentences"
over one binary "relation".
\end{restatedbody}
Every finite set $\Ops$ is covered by \Cref{thm:dimension},
since a finite set of "FO-definable operators" has bounded "quantifier rank".

To prove \cref{thm:dimension},
we employ the \emph{Cai--F\"urer--Immerman (CFI) construction}~\cites[\S6]{caiOptimalLowerBound1992}[Definition~5.4]{rossmanEquiRankHomomorphismPreservation2025} on "powers of paths" (\cref{sec:cfi}) and show that "$\Ops$-terms" cannot distinguish the two "CFI structures" (see, e.g., \cref{fig:cfi-example}), via \kl[EF game]{Ehrenfeucht--Fra\"iss\'e games} restarted at each "operator@@CFI" of a "term@@Ops" (\cref{sec:twist}).
The two "CFI structures" differ only in a ``"twist"'' (see, e.g., \cref{fig:cfi-example}) at one "vertex".
Because of the "twist", a $\kPP{k}$-"sentence" $\fml$ holds in $\struc$ but not in $\struc[2]$ (\cref{lem:dimension-sep}).
However, the "twist" moves freely along the "Gaifman graph" up to "isomorphism", and removing $k-2$ "vertices" leaves this graph connected,
i.e., the "twist" can escape every $(k-2)$-tuple.
Thus, "$\Ops$-terms", whose values are sets of $(k-2)$-tuples, cannot detect the "twist" (\cref{lem:matched}).
\cref{thm:dimension} is shown by the two lemmas.

\subsection{Powers of paths and the CFI construction}\label{sec:cfi}
\begin{figure}[t]
\centering
\tikzset{cfiex/.style={every node/.style={font=\footnotesize}, >={Stealth[length=1.3mm, width=1.1mm]},
  base/.style={->, black!45, line width=0.45pt},
  halo/.style={preaction={draw=white, line width=2.2pt, arrows=-, shorten >=1.2pt}},
  gadget/.style={circle, fill=black!8, minimum size=6.0mm, inner sep=0pt},
  twisted/.style={gadget, draw=red!70!black, line width=1.3pt},
  el/.style={circle, fill=black, inner sep=0pt, minimum size=2.2pt},
  bits/.style={font=\scriptsize, inner sep=0.5pt},
  e7/.style={->, orange!85!black, line width=0.35pt, shorten >=0.6pt},
  e6/.style={->, blue!60!black, line width=0.35pt, shorten >=0.6pt},
  e67/.style={->, black!55, line width=0.3pt, shorten >=0.6pt}}}
\begin{subfigure}[t]{0.36\textwidth}
\centering
\begin{tikzpicture}[cfiex, baseline=0pt, remember picture]
  \path (0.96,-1.45) (0.96,3.55); %
  \foreach \i in {1,...,5} { \node[circle, fill=black, inner sep=1.1pt, label={[inner sep=1pt]below:{$v_{\i}$}}] (c\i) at (0.96*\i,2.9) {}; }
  \foreach \i [evaluate=\i as \j using int(\i+1)] in {1,...,4} { \draw[base] (c\i) -- (c\j); }
  \foreach \i [evaluate=\i as \j using int(\i+2)] in {1,...,3} { \draw[base] (c\i) to[out=40, in=140] (c\j); }
  \node[anchor=east] at (0.5,2.9) {$\pathpow{5}{2}$};
  \foreach \row/\y in {a/1.45, b/0} {
    \draw[black!35, fill=black!0.7, rounded corners=3pt] (2.32,\y-0.42) rectangle (5.24,\y+0.86);
    \coordinate (cfizoom\row) at (5.24,\y-0.42); %
    \coordinate (cfizoomtop\row) at (5.24,\y+0.86); %
    \foreach \i in {1,...,5} { \node[gadget] (\row\i) at (0.96*\i,\y) {}; }
    \foreach \i [evaluate=\i as \j using int(\i+1)] in {1,...,4} { \draw[base, halo] (\row\i) -- (\row\j); }
    \foreach \i [evaluate=\i as \j using int(\i+2)] in {1,...,3} { \draw[base, halo] (\row\i) to[out=45, in=135] (\row\j); }
  }
  \node[twisted] at (b5) {};
  \node[font=\scriptsize, text=red!70!black, anchor=north, align=center, inner sep=1pt] at (4.8,-0.47) {twisted\\at $v_5$};
  \foreach \row/\y in {a/1.45, b/0} {
    \foreach \i/\c in {1/2, 2/4, 3/8, 4/4, 5/2} {
      \node[inner sep=0pt, font=\scriptsize] at (0.96*\i,\y) {${\bullet}{\times}\c$};
    }
  }
  \node[anchor=east] at (0.5,1.45) {$\struc$};
  \node[anchor=east] at (0.5,0) {$\struc[2]$};
\end{tikzpicture}
\caption{$\pathpow{5}{2}$ and the "elements" of $\struc$ and $\struc[2]$, grouped by "base vertex"; ${\bullet}{\times}c$ stands for $c$ "elements" with the same "base vertex".}
\end{subfigure}\hfill
\begin{subfigure}[t]{0.62\textwidth}
\centering
\hfill\begin{tikzpicture}[cfiex, baseline=0pt, remember picture]
  \path (6,-1.45) (6,3.55); %
  \foreach \row/\y/\pa/\qa/\pty in {a/2.3/0/1/even, b/-0.3/1/0/{\textcolor{red!70!black}{odd (twisted)}}} {
    \draw[black!35, fill=black!0.7, rounded corners=4pt] (5.55,\y-0.97) rectangle (12.45,\y+1.08); %
    \draw[black!45, dotted, overlay] (cfizoomtop\row) -- (5.55,\y+1.08) (cfizoom\row) -- (5.55,\y-0.97);
    \fill[black!8] (6.84,\y-0.07) ellipse (0.52 and 0.67); %
    \fill[black!8] (9.1,\y-0.07) ellipse (0.52 and 0.67);
    \fill[black!8] (11.08,\y-0.12) ellipse (0.36 and 0.6);
    \node[font=\scriptsize] at (6.87,\y-0.85) {$v_3$: even};
    \node[font=\scriptsize] at (8.93,\y-0.85) {$v_4$: even};
    \node[font=\scriptsize] at (11.08,\y-0.85) {$v_5$: \pty};
    \foreach \g/\b/\n in {0/0/1, 1/0/2, 0/1/3, 1/1/4} {
      \node[el, label={[bits]above left:${\ast}{\ast}{\color{blue!60!black}\b}{\color{black!65}\g}$}] (\row w\g\b) at (7.03,{\y + 0.3 - 0.3*(\n-1)}) {};
    }
    \foreach \g/\o/\n in {0/0/1, 1/0/2, 0/1/3, 1/1/4} {
      \node[el, label={[bits]above right:${\ast}{\color{black!65}\g}{\color{orange!85!black}\o}$}] (\row x\g\o) at (8.93,{\y + 0.3 - 0.3*(\n-1)}) {};
    }
    \foreach \b/\o/\n in {\pa/0/1, \qa/1/2} {
      \node[el, label={[bits, yshift=2.6pt]above:${\color{orange!85!black}\o}{\color{blue!60!black}\b}$}] (\row y\b\o) at (11.08,{\y - 0.5*\o}) {};
    }
    \foreach \g/\b in {0/0, 0/1, 1/0, 1/1} {
      \foreach \o in {0,1} { \pgfmathsetmacro{\lw}{(\g == 0 && \b == 0 && \o == 0) ? 1 : 0.3} \draw[e67, line width=\lw pt] (\row w\g\b) -- (\row x\g\o); }
    }
    \foreach \g/\o in {0/0, 1/0, 0/1, 1/1} {
      \pgfmathsetmacro{\lw}{(\g == 0 && \o == 0) ? 1 : 0.35}
      \pgfmathsetmacro{\yo}{\y - 0.5*\o + 0.085*(1 - 2*\g)}
      \foreach \b in {0,1} { \ifnum\pa=\b \ifnum\o=0 \draw[e7, line width=\lw pt, rounded corners=0.1cm] (\row x\g\o) -- (10.2,\yo) -- (10.72,\yo) -- (\row y\b\o); \fi\fi \ifnum\qa=\b \ifnum\o=1 \draw[e7, line width=\lw pt, rounded corners=0.1cm] (\row x\g\o) -- (10.2,\yo) -- (10.72,\yo) -- (\row y\b\o); \fi\fi }
    }
    \foreach \pass in {1,2,3} {
      \foreach \g/\b/\r in {0/0/0, 1/0/1, 0/1/2, 1/1/3} {
        \foreach \o in {0,1} {
          \pgfmathtruncatemacro{\on}{(\pa == \b && \o == 0) || (\qa == \b && \o == 1)}
          \ifnum\on=1
            \pgfmathsetmacro{\ys}{\y + 0.3 - 0.3*\r}
            \pgfmathsetmacro{\yt}{\y - 0.5*\o}
            \pgfmathsetmacro{\levl}{\r + 0.25 - 0.5*mod(\r,2)}
            \pgfmathsetmacro{\levr}{0.25 + 2*\o + 0.5*mod(\r,2)}
            \pgfmathtruncatemacro{\up}{\pa == 1 && \r < 2}
            \pgfmathsetmacro{\lw}{(\g == 0 && \b == 0) ? 1 : 0.35}
            \pgfmathsetmacro{\xl}{6.24 - 0.13*\levl}
            \pgfmathsetmacro{\yl}{\y + 0.62 + 0.13*\levl}
            \pgfmathsetmacro{\rl}{0.12 + 0.13*\levl}
            \pgfmathsetmacro{\xa}{11.64 + 0.13*\levl}
            \pgfmathsetmacro{\xr}{11.64 + 0.13*\levr}
            \pgfmathsetmacro{\yba}{\y + 0.42}
            \pgfmathsetmacro{\ybb}{\y + 0.14}
            \pgfmathsetmacro{\ybm}{\y + 0.28}
            \pgfmathsetmacro{\ye}{\yt + 0.06*(1 - 2*mod(\r,2))}
            \ifnum\pass=1
              \draw[blue!60!black, line width=\lw pt, line cap=round, rounded corners=0.06cm] (\row w\g\b) -- (\xl,\ys) -- (\xl,\ys+0.08);
              \draw[blue!60!black, line width=\lw pt, line cap=round, rounded corners=\rl cm] (\xl,\ys+0.08) -- (\xl,\yl) -- (\xa,\yl) -- (\xa,\yba);
              \draw[blue!60!black, line width=\lw pt, line cap=round] (\xa,\yba) .. controls (\xa,\ybm) and (\xr,\ybm) .. (\xr,\ybb);
              \draw[blue!60!black, line width=\lw pt, line cap=round, rounded corners=0.06cm] (\xr,\ybb) -- (\xr,\ye) -- (11.4,\ye);
              \draw[e6, line width=\lw pt] (11.4,\ye) -- (\row y\b\o);
            \fi
            \ifnum\up=1
              \ifnum\pass=2 \draw[white, line width=2.6pt] (\xa,\yba) .. controls (\xa,\ybm) and (\xr,\ybm) .. (\xr,\ybb); \fi
              \ifnum\pass=3 \draw[blue!60!black, line width=\lw pt] (\xa,\yba) .. controls (\xa,\ybm) and (\xr,\ybm) .. (\xr,\ybb); \fi
            \fi
          \fi
        }
      }
    }
  }
  \draw[red!70!black, line width=1.3pt] (11.08,-0.42) ellipse (0.36 and 0.6);
\end{tikzpicture}
\caption{Example of the "elements" with "base vertices" $v_3$, $v_4$ and $v_5$; each "bit" has the color of the arrows of its edge (${\ast}$ denotes an edge to $v_1$ or $v_2$.).
Three thick edges form a triangle in $\struc$, while not in $\struc[2]$ due to the "twist" at $v_5$.}
\end{subfigure}
\caption{The "CFI structures"~\cite[Definition~5.4]{rossmanEquiRankHomomorphismPreservation2025} $\struc$ and $\struc[2]$ over $\pathpow{5}{2}$ for $k = 3$; $\struc[2]$ is "twisted" at $v_5$. Arrows are $E$-edges.}
\label{fig:cfi-example}
\Description{Three rows. Top: five vertices v1 to v5 labeled P5 squared, with arrows from each vertex to the next two. Below, rows A and B of five gray discs under v1 to v5, labeled with the numbers of their elements, a dot times 2, 4, 8, 4 and 2, with arrows between the discs as in the top row; in row B, the disc of v5 has a red rim and the label twisted at v5. Right, in a second panel with one row for A and one for B, the gadgets of v3, v4 and v5 are magnified side by side, each with its elements in a column and marked with the parity of its bits: v3 with four elements labeled star star, a blue bit and a gray bit, each standing for two elements; v4 with four elements labeled star, a gray bit and an orange bit; v5 with two elements labeled with an orange and a blue bit. All gadgets are even, except v5 in B, which is marked odd (twisted) and has a red rim. Gray arrows lead from v3 to v4, and orange arrows from v4 to v5, where the two arrows into the same element run in parallel before they enter it; both are the same in A and B. Blue arrows run in lanes like a running track: they leave v3 to the left, the arrows from the two upper and from the two lower elements as two pairs of parallel lanes, go around the top and enter v5 from the right; in A the pairs run on in parallel, in B they cross once on the way down right of v5. In both rows, the gray arrow from the top element of v3 to the top element of v4 and the blue and orange arrows at its ends are thick; in A they meet at the element 00 of v5, forming a triangle, in B they end at different elements of v5.}
\end{figure}
 \AP
For $L \ge 1$, let $\intro*\pathpow{L}{k-1}$ be the $(k-1)$-th \intro[power of a path]{power of the directed path} on $L$ "elements" $v_1,\dots,v_L$, called \intro[vertex]{vertices}, i.e., the "structure" over one binary "relation symbol" $E$ with $(v_i,v_{i'}) \in E^{\pathpow{L}{k-1}}$ iff $1 \le i'-i \le k-1$ (see \cref{fig:cfi-example} for $\pathpow{5}{2}$).
Then $\CQ{\pathpow{L}{k-1}} = \exists v_1 \cdots \exists v_L.\, \bigwedge_{1 \le i'-i \le k-1} E(v_i,v_{i'})$.
Because $\pathpow{L}{k-1}$ has "treewidth" at most $k-1$, 
the "sentence" $\CQ{\pathpow{L}{k-1}}$ is "semantically equivalent" to a $\kPP{k}$-"sentence"~\cites[Lemma~5.2]{kolaitisConjunctiveQueryContainmentConstraint2000}[Theorem~12]{dalmauConstraintSatisfactionBounded2002}, which is also "expressed" by a $\kCoR{k-1}$-"term@@CoRk" (\cref{thm:fok-to-cork}).
\AP
For $L \ge 2$ and a map $\xi$ from the "vertices" of $\pathpow{L}{k-1}$ to $\mathbb{F}_2$, we define the ""CFI structure"" $\intro*\cfi{\xi}$ over $\pathpow{L}{k-1}$ as follows.
For a "vertex" $v$, let $\intro*\edgesat{v}$ be the set of edges of the "Gaifman graph" of $\pathpow{L}{k-1}$ at $v$.
The "elements" of $\cfi{\xi}$ are the pairs $(v,\chi)$ of a "vertex" $v$ in $\pathpow{L}{k-1}$ and a map $\chi\colon \edgesat{v} \to \mathbb{F}_2$ with $\sum_{e \in \edgesat{v}} \chi(e) = \xi(v)$; the value $\chi(e)$ is the ""bit"" of $(v,\chi)$ on the edge $e$.
There is an $E$-edge from $(v,\chi)$ to $(w,\chi')$ iff $(v,w) \in E^{\pathpow{L}{k-1}}$ and $\chi$ and $\chi'$ agree on the "bit" of the edge $\set{v,w}$.

We say that $v$ is the ""base vertex"" of $(v,\chi)$ and that $(v,\chi)$ is an "element" \emph{over} $v$.
We say that $\cfi{\xi}$ is ""twisted"" at a "vertex" $u$ if $\xi(u) = 1$ and $\xi(v) = 0$ for all "vertices" $v \ne u$.

We let $\struc \defeq \cfi{0}$ for the constant map $0$, and let $\struc[2]$ be the "CFI structure" "twisted" at a fixed "vertex" $u^{\ast}$.
\Cref{fig:cfi-example} shows $\struc$ and $\struc[2]$ for $k = 3$ and $L = 5$.
In $\struc$, the "elements" whose "bits" are all $0$ form a copy of $\pathpow{L}{k-1}$, whereas, because of the "twist", there is no "structure-homomorphism" from $\pathpow{L}{k-1}$ to $\struc[2]$:
\begin{lemma}[By {\cite[Lemma~5.5]{rossmanEquiRankHomomorphismPreservation2025}}, see also \cref{app:cfi-sep}]\label{lem:dimension-sep}
\savestatement{lem:dimension-sep}{For every $L \ge 2$, the "CFI structures" $\struc$ and $\struc[2]$ over $\pathpow{L}{k-1}$ satisfy $\struc \satisfies \CQ{\pathpow{L}{k-1}}$ and $\struc[2] \not\satisfies \CQ{\pathpow{L}{k-1}}$.}
\end{lemma}

\subsection{Partial isomorphisms covering any \texorpdfstring{$k-2$}{k-2} elements}\label{sec:twist-maps}\AP
Although $\struc$ and $\struc[2]$ are not ""isomorphic"" by \cref{lem:dimension-sep}, they are "isomorphic" except at the "elements" over one "vertex", via the following maps.

""Flipping"" an edge $e$ of the "Gaifman graph" of $\pathpow{L}{k-1}$ is the map that sends each pair $(v,\chi)$ of a "vertex" $v$ and a map $\chi\colon \edgesat{v} \to \mathbb{F}_2$ to $(v,\chi')$, where $\chi'(e') \defeq \chi(e') + \iverson{e' = e}$ in $\mathbb{F}_2$ for $e' \in \edgesat{v}$.
For a walk $\bar w = w_0 w_1 \cdots w_\ell$ in the "Gaifman graph" from $w_0 = u^{\ast}$ to $w_\ell = u$, let $\intro*\flipwalk{\bar w}$ be the map on these pairs that "flips" the edges $\set{w_0,w_1},\dots,\set{w_{\ell-1},w_\ell}$ in turn (the identity if $\ell = 0$); as "flips" commute, $\flipwalk{\bar w}$ "flips" exactly the edges that $\bar w$ traverses an odd number of times, and call $u$ the "twist" of $\flipwalk{\bar w}$.
\emph{Moving the "twist"} of $\flipwalk{\bar w}$ from $u$ to a neighbor $u'$ extends $\bar w$ by the edge $\set{u,u'}$, that is, composes $\flipwalk{\bar w}$ with "flipping" $\set{u,u'}$.
A ""partial isomorphism"" from a "structure" to another is an injective map from a set of "elements" of the first "structure" to the second that preserves each "relation" and its complement on the tuples over its domain.
For a set $U$ of "vertices", let $\intro*\cfidel{\struc}{U}$ and $\cfidel{\struc[2]}{U}$ be the substructures of $\struc$ and $\struc[2]$ induced on the "elements" whose "base vertex" is not in $U$, and write $\cfidel{\struc}{u}$ and $\cfidel{\struc[2]}{u}$ for $\cfidel{\struc}{\set{u}}$ and $\cfidel{\struc[2]}{\set{u}}$.
For a walk $\bar w$ from $u^{\ast}$ to $u$, $\flipwalk{\bar w}$ is an "isomorphism" from $\cfidel{\struc}{u}$ to $\cfidel{\struc[2]}{u}$ (\cref{lem:twist}).
Let $\intro*\twistmaps \defeq \set{\flipwalk{\bar w} \mid \bar w \text{ is a walk from } u^{\ast} \text{ to a "vertex" } u}$, where each $\flipwalk{\bar w}$ is regarded as the "isomorphism" from $\cfidel{\struc}{u}$ to $\cfidel{\struc[2]}{u}$.
Since $\cfidel{\struc}{u}$ and $\cfidel{\struc[2]}{u}$ are induced substructures of $\struc$ and $\struc[2]$, each $\flipwalk{\bar w} \in \twistmaps$ for a walk $\bar w$ from $u^{\ast}$ to $u$ is a "partial isomorphism" from $\struc$ to $\struc[2]$ with "twist" $u$.

\begin{lemma}[Flipping gives partial isomorphisms, \cref{app:cfi-maps}]\label{lem:twist}
\savestatement{lem:twist}{For every "vertex" $u$ and every walk $\bar w$ from $u^{\ast}$ to $u$, $\flipwalk{\bar w}$ is an "isomorphism" from $\cfidel{\struc}{u}$ to $\cfidel{\struc[2]}{u}$.}
\end{lemma}

Each move of the "twist" from $u$ to $u'$ changes the parity of the "bits" over $u$ and over $u'$, so $\flipwalk{\bar w}$, as a map on all pairs $(v,\chi)$, is an "isomorphism" from $\struc[2]$ to the "CFI structure" "twisted" at $u$.
As the "Gaifman graph" is connected, the "twist" can be moved to every "vertex" $u$, so the "CFI structure" "twisted" at any "vertex" $u$ is "isomorphic" to $\struc[2]$: the place of the "twist" can be chosen freely, and only the existence of a "twist" tells $\struc[2]$ from $\struc$.
A move across an edge $\set{u,u'}$ changes the map only at the "elements" over $u$ and $u'$.
Hence moving the "twist" along a path that avoids a set $U$ of "vertices" does not change the map at the "elements" over $U$.

\begin{lemma}[Covering every $k-2$ elements]\label{lem:twist-total}
Let $L \ge k$.
Every $(k-2)$-tuple of $\struc$ lies in the domain of some $\pi \in \twistmaps$, and every $(k-2)$-tuple of $\struc[2]$ lies in the image of some $\pi \in \twistmaps$.
\end{lemma}

\begin{proof}
Let $\bar a$ be a $(k-2)$-tuple of $\struc$.
As $L > k-2$, some "vertex" $u$ is the "base vertex" of no entry of $\bar a$.
Since the "Gaifman graph" of $\pathpow{L}{k-1}$ is connected, the "twist" can be moved from $u^{\ast}$ to $u$, which gives a partial isomorphism in $\twistmaps$ defined at the entries of $\bar a$.
For a $(k-2)$-tuple $\bar b$ of $\struc[2]$, choose $u$ in the same way; by \cref{lem:twist}, $\bar b$ lies in the image of the partial isomorphism in $\twistmaps$ with "twist" $u$.
\end{proof}

\subsection{Winning strategy in the EF games}\label{sec:twist}\AP
We also show that "$\Ops$-terms" cannot distinguish $\struc$ and $\struc[2]$, while $\kPP{k}$-"sentences" can (\cref{lem:dimension-sep}).
Let $q \ge 1$, and let $\Ops$ be a set of "FO-definable operators" of "quantifier rank" at most $q$ on $(k-2)$-ary "relations" over $\set{E}$.

Since the "formula" $\fml[2]_g$ of every $g \in \Ops$ has "quantifier rank" at most $q$, we compare tuples of two "structures" by the "formulas" of "quantifier rank" at most $q$ that the tuples satisfy.
The $q$-round \intro[EF game]{Ehrenfeucht--Fra\"iss\'e game} on two "structures" from tuples $\bar a$ and $\bar b$ of the same length is played by ""Spoiler"" and ""Duplicator"".
In each ""round@@EF"", "Spoiler" picks an "element" of one "structure", and "Duplicator" picks an "element" of the other.
Let $c_i$ and $d_i$ be the "elements" of $\struc$ and $\struc[2]$ picked in "round@@EF" $i$.
"Duplicator" wins if, after $q$ "rounds@@EF", the map sending $\bar a$ to $\bar b$ and each $c_i$ to $d_i$ is a "partial isomorphism" of the two "structures".
\AP
Then $\bar a$ and $\bar b$ satisfy the same "formulas" of "quantifier rank" at most $q$ iff "Duplicator" has a ""winning strategy""~(see, e.g., \cite[Theorem~2.2.8]{ebbinghausFiniteModelTheory1995}).

\begin{figure}[t]
\centering
\colorlet{HLC}{yellow!55}
\tikzset{every node/.style={font=\footnotesize},
  VX/.style={circle, fill=white, draw=black, inner sep=1.4pt},
  PK/.style={circle, fill=black, draw=black, inner sep=1.4pt},
  TW/.style={circle, fill=white, draw=red!70!black, line width=1.3pt, inner sep=1.6pt},
  GE/.style={black!30, line width=0.5pt},
  HL/.style={HLC, blend mode=multiply, line width=5pt, line cap=round, line join=round, shorten <=6pt, shorten >=6pt},
  VL/.style={font=\scriptsize, inner sep=1pt},
  RL/.style={font=\scriptsize, inner sep=1pt, text=red!70!black}}
\begin{tikzpicture}
  \foreach \i in {1,...,17} { \coordinate (c\i) at (0.8*\i,0); }
  \foreach \i [evaluate=\i as \j using int(\i+1)] in {1,...,16} { \draw[GE] (c\i) -- (c\j); }
  \foreach \i [evaluate=\i as \j using int(\i+2)] in {1,...,15} { \draw[GE] (c\i) to[out=60, in=120, looseness=1.1] (c\j); }
  \draw[HL] (c17) to[out=120, in=60, looseness=1.1] (c15) to[out=120, in=60, looseness=1.1] (c13) to[out=120, in=60, looseness=1.1] (c11) to[out=120, in=60, looseness=1.1] (c9);
  \draw[HL] (c9) to[out=120, in=60, looseness=1.1] (c7) to[out=120, in=60, looseness=1.1] (c5);
  \draw[HL] (c5) to[out=120, in=60, looseness=1.1] (c3);
  \draw[HL] (c3) -- (c2);
  \foreach \i/\r in {9/1, 5/2, 3/3, 2/4} { \node[RL, anchor=south, fill=white, inner sep=0.6pt] at ([yshift=0.1cm]c\i) {\r}; }
  \foreach \i in {1,...,17} { \node[VX] at (c\i) {}; \node[VL, below=4pt] at (c\i) {$v_{\i}$}; }
  \foreach \i/\l in {1/$\bar a$, 10/$1$, 6/$2$, 4/$3$, 3/$4$} { \node[PK] at (c\i) {}; \node[VL, below=14pt] at (c\i) {\l}; }
  \node[RL, anchor=south west] at ([xshift=0.02cm, yshift=0.05cm]c17) {start}; %
\end{tikzpicture}

\medskip
\begin{tikzpicture}[baseline=-0.6ex]
  \node[PK] at (0,0) {}; \node[VL, right=3pt] at (0.05,0) {vertex of the picks of both players (label: round), or of $\bar a$};
  \draw[HL, shorten <=0pt, shorten >=0pt] (7.0,0) -- (7.6,0); \node[VL, right=6pt] at (7.6,0) {moves of the twist, flipping edges (label: round)};
\end{tikzpicture}
\caption{"Duplicator"'s strategy in the game of \cref{sec:twist} for $k = 3$, $q = 4$ and $L = 17$, on the "Gaifman graph" of $\pathpow{17}{2}$ (gray lines: edges); $\bar a$ is over $v_1$. Each pick halves the path of "vertices" without picks that holds the "twist", from $16$ to $8$, $4$, $2$ and $1$ "vertices".}
\label{fig:twist-game}
\Description{The seventeen vertices v1 to v17 of the Gaifman graph of P17 squared in a row, with gray edges between vertices whose indices differ by one or two, the longer ones as arcs above the row. Black vertices: v1 labeled a-bar, v10 labeled 1, v6 labeled 2, v4 labeled 3, v3 labeled 4. v17 is labeled start above right of the vertex. The moves of the twist are highlighted along the edges that they flip, one stroke per round: the arcs from v17 to v9 in steps of two, from v9 to v5, from v5 to v3, and the edge from v3 to v2; the end points v9, v5, v3 and v2 are labeled 1, 2, 3 and 4 above the vertex.}
\end{figure}
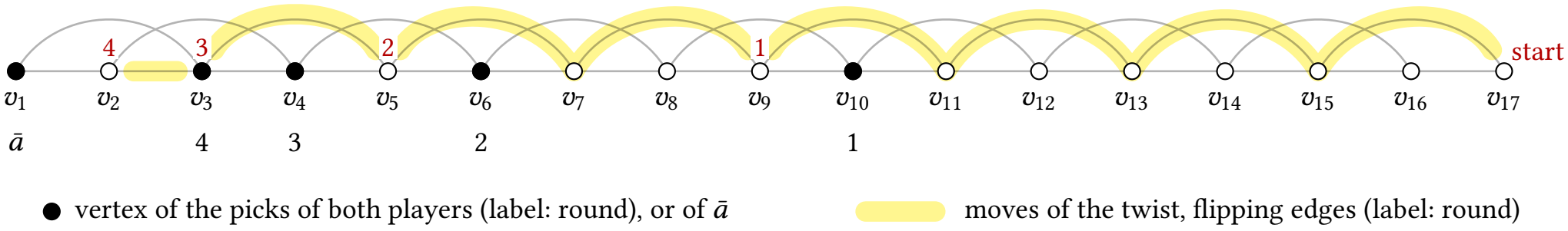
 
Since the place of the "twist" can be chosen freely, "Duplicator" can choose a new partial isomorphism in $\twistmaps$ before each answer, which moves the "twist" away from the "vertex" over which "Spoiler" picks.
The new map must agree with the old one over the earlier picks, so the "twist" moves only along paths of "vertices" without picks; "Duplicator" keeps the "twist" on one such path, which a pick over one of its "vertices" cuts into at most two parts, and moves the "twist" into the longer part, so that the path at least halves in each "round@@EF".
In the game of \cref{fig:twist-game}, for $k = 3$, $q = 4$ and $L = 17$, $\bar a$ is over $v_1$ and the "twist" starts at $v_{17}$, so the "vertices" without picks form the path $v_2,\dots,v_{17}$ of $16$ "vertices".
When "Spoiler" picks over $v_{10}$, "Duplicator" moves the "twist" to $v_9$, into the longer part $v_2,\dots,v_9$, of $8$ "vertices".
The picks over $v_6$, $v_4$ and $v_3$ halve this part to $v_2,\dots,v_5$, to $v_2,v_3$ and to $v_2$, and each time the "twist" moves into the remaining part, ending at $v_2$.
A fifth pick, over $v_2$, would leave no "vertex" for the "twist", as all neighbors of $v_2$ ($v_1$, $v_3$ and $v_4$) have picks.
Although $\struc$ and $\struc[2]$ are not "isomorphic", \cref{lem:matched} says that "$\Ops$-terms" cannot tell a $(k-2)$-tuple of $\struc$ from the image of the tuple under a partial isomorphism in $\twistmaps$.
"Duplicator" can keep the "twist" away from the picks as long as the path of "vertices" without picks is nonempty, and each pick removes one "vertex" of this path, so with unboundedly many "rounds@@EF" "Spoiler" eventually leaves no "vertex" for the "twist"; this agrees with $\struc$ and $\struc[2]$ not being "isomorphic".
With $q$ "rounds@@EF", this strategy leaves a "vertex" for the "twist" on a path of $2^q$ "vertices", which explains the bound on $L$ in \cref{lem:matched}.

\begin{lemma}[Flipping preserves term values, \cref{app:dimension}]\label{lem:matched}
\savestatement{lem:matched}{Let $k \ge 2$ and $q \ge 1$, let $\Ops$ be a set of "FO-definable operators" of "quantifier rank" at most $q$ on $(k-2)$-ary "relations" over $\set{E}$, let $L \ge k-2 + 2^{q}$, and let $\struc$ and $\struc[2]$ be the "CFI structures" over $\pathpow{L}{k-1}$ above.
Then for every "$\Ops$-term" $\termA$, every $\pi \in \twistmaps$ and every $(k-2)$-tuple $\bar a$ in the domain of $\pi$, we have $\bar a \in \sem{\termA}^{\struc}$ iff $\pi(\bar a) \in \sem{\termA}^{\struc[2]}$.}
\end{lemma}

\begin{proof}[Proof sketch]
\AP
\Cref{lem:matched} is proved by induction on $\termA = g(\termA_1,\dots,\termA_p)$.
Whether $\bar a \in \sem{\termA}^{\struc}$ is decided by the "formula" $\fml[2]_g$, of "quantifier rank" at most $q$, on $\struc$ expanded by the values of the $\termA_i$.
By induction, every partial isomorphism in $\twistmaps$ preserves these values.
It therefore suffices to show that $\bar a$ and $\bar b = \pi(\bar a)$ satisfy the same "formulas" of "quantifier rank" at most $q$ in the expanded "structures", that is, that "Duplicator" wins the $q$-round game on the expanded "structures" from $\bar a$ and $\bar b$.

"Duplicator" keeps a map $\pi \in \twistmaps$ that maps each picked $c_i$ to $d_i$; initially, $\pi$ maps $\bar a$ to $\bar b$.
Such a $\pi$ is a "partial isomorphism" of the expanded "structures": $\pi$ preserves $E$, and, by induction, the values of the $\termA_i$.
"Duplicator" also keeps the "twist" $u$ of $\pi$ on a path of "vertices" that are the "base vertices" of no picked "elements".
When "Spoiler" picks over a "vertex" of this path, the pick splits the path into at most two parts.
Before answering, "Duplicator" moves the "twist" along the path into the longer part, through the picked "vertex" if needed.
These moves avoid the earlier picks, so $\pi(c_j) = d_j$ still holds for the earlier "rounds@@EF" $j$.
Then "Duplicator" answers a pick $c_i$ in $\struc$ by $d_i = \pi(c_i)$ and a pick $d_i$ in $\struc[2]$ by $c_i = \pi^{-1}(d_i)$; since the partial isomorphisms in $\twistmaps$ fix the "base vertex" of each "element", both picks lie over the same "vertex".
The longer part of a path of $N$ "vertices" has at least $\lceil (N-1)/2 \rceil$ "vertices", so a path of $2^q$ "vertices" still has $2^{q-i}$ "vertices" after "round@@EF" $i$ and suffices for $q$ "rounds@@EF" (\cref{fig:twist-game}).

The "vertices" that are the "base vertices" of no entry of $\bar a$, in increasing order, form a path, as consecutive ones differ in index by at most $k-1$.
Since $\bar a$ has at most $k-2$ "base vertices", this path has at least $L-(k-2) \ge 2^q$ "vertices" by the choice of $L$ in \cref{lem:matched}.
It contains the "twist" of $\pi$, as $\pi$ is defined at the entries of $\bar a$.

The induction over "terms@@Ops" starts a new game for each "operator@@CFI" from only the $k-2$ pairs of $\bar a$ and $\bar b$.
Hence the "quantifier ranks" do not add up along the "term@@Ops", and $L$ does not depend on the "term@@Ops".
\end{proof}

\begin{proof}[Proof of \cref{thm:dimension}]
Let $\Ops$ be a set of "FO-definable operators" of "quantifier rank" at most $q$ on $(k-2)$-ary "relations" over $\set{E}$.
Let $L \defeq k-2+2^{q}$, which satisfies $L \ge k$ as $q \ge 1$, let $\struc$ and $\struc[2]$ be the "CFI structures" over $\pathpow{L}{k-1}$, and let $\fml$ be a $\kPP{k}$-"sentence" "semantically equivalent" to $\CQ{\pathpow{L}{k-1}}$ (\cref{sec:cfi}).
We show that $\fml$ is true in $\struc$ and false in $\struc[2]$, whereas no "$\Ops$-term" is nonempty in $\struc$ and empty in $\struc[2]$.

\proofcase{The "sentence" $\fml$}
By \cref{lem:dimension-sep}, $\struc \satisfies \fml$ and $\struc[2] \not\satisfies \fml$.
So an "$\Ops$-term" $\termA$ "expressing" $\fml$ would have $\sem{\termA}^{\struc}$ equal to the set of all $(k-2)$-tuples of $\struc$, which is nonempty, and $\sem{\termA}^{\struc[2]} = \emptyset$.

\proofcase{"$\Ops$-terms"}
Let $\termA$ be an "$\Ops$-term" and $\bar a \in \sem{\termA}^{\struc}$.
By \cref{lem:twist-total}, some $\pi \in \twistmaps$ is defined at the entries of $\bar a$, and by \cref{lem:matched}, $\pi(\bar a) \in \sem{\termA}^{\struc[2]}$.
So $\sem{\termA}^{\struc} \ne \emptyset$ implies $\sem{\termA}^{\struc[2]} \ne \emptyset$.

By the two cases, no "$\Ops$-term" "expresses" $\fml$.
\end{proof}
\section{\texorpdfstring{Query Evaluation via $(k-1)$-wise Compositions with Conditions}{Query evaluation via (k-1)-wise compositions with conditions}}\label{sec:eval}
In this section, we show that $\kCoR{r}$-"terms@@CoRk" can be evaluated in the following time.

\begin{restatedbody}[Evaluating terms, \cref{app:eval}]{thm:transfer}
\savestatement{thm:transfer}{Fix $r \ge 1$ and a "signature" $\sig$.
Let $\struc$ be a "structure" over $\sig$ with $n$ "elements" and $m$ tuples.
Given a "DAG-represented" $\kCoR{r}$-"term@@CoRk" $\termA$,
we can compute $\sem{\termA}^{\struc}$ in $\asympO(\len{\termA} \cdot (n^{\omegak{r}} + (r+1)^{r+1} m)) = \asympO_r(\len{\termA} \cdot (n^{\omegak{r}} + m))$ time.}
\end{restatedbody}

\begin{proof}[Proof sketch]
We evaluate the "nodes" of the "DAG" of $\termA$ bottom-up.
The value of a "node" outside the "conditions" is an $r$-ary "relation", represented by a Boolean array with $n^{r}$ entries,
and thus "diagonals" and Boolean operators take $\asympO(n^{r})$ time; a "relation atom" $\relatom{R}{\bar\imath}$ is filled from the tuples of $R^{\struc}$, whatever the "arity" of $R$, in $\asympO(n^{r} + \len{\relatom{R}{\bar\imath}}\cdot m)$ time.

The main case is a "composition" $\gcomp_{\Gamma}(\termB_1,\dots,\termB_{r})$ with a "condition" $\Gamma$, possibly empty.
As all $r+1$ "positions" occur in an "atom@@CoR" $\alpha$ of $\Gamma$, each tuple of $\struc$ gives at most one tuple $(\bar a, c)$ at which $\alpha$ holds (for $r = 1$, a "diagonal" holds at the $n$ tuples $(a,a)$), so these tuples are listed in $\asympO(\len{\alpha}\cdot m + n)$ time.
We distinguish two cases:
\begin{itemize}
\item If $\Gamma$ has a "positive literal@@CoR" $\alpha$, then $\Gamma$ holds only at listed tuples of $\alpha$, and one radix sort of the lists of the "literals@@CoR" of $\Gamma$ gives the list of the tuples at which $\Gamma$ holds. Every "witness" $c$ at $\bar a$ has $(\bar a, c)$ in this list, so checking $\upd{\bar a}{i}{c} \in \sem{\termB_i}^{\struc}$ for all $i$ at each tuple of the list gives the value in $\asympO_r(n^{r} + m)$ time.
\item Otherwise, $\Gamma$ is the "intersection" of "negative literals@@CoR" $\corcompl{\alpha_1},\dots,\corcompl{\alpha_\ell}$ and $\Gamma$ fails only at the listed tuples of $\alpha_1,\dots,\alpha_\ell$, which we merge into one list without repetitions; the list has at most $(r+1)^{r+1} m + n$ tuples, as one tuple of $\struc$ gives at most $(r+1)^{r+1}$ tuples $(\bar a, c)$. The number of "witnesses" at $\bar a$ is $\MP_{r}(\sem{\termB_1}^{\struc},\dots,\sem{\termB_{r}}^{\struc})(\bar a)$, the number of $c$ with $\upd{\bar a}{i}{c} \in \sem{\termB_i}^{\struc}$ for all $i$, minus the number of such $c$ with $(\bar a, c)$ in the merged list. The products take $\asympO(n^{\omegak{r}})$ time, and one scan of the merged list gives the subtracted numbers.
\end{itemize}
"Duals" $\gcompdual$ reduce to "compositions" by "complement", $\gcompdual_{\Gamma}(\termB_1,\dots,\termB_{r}) \semeq \corcompl{\gcomp_{\Gamma}(\corcompl{\termB_1},\dots,\corcompl{\termB_{r}})}$, with the same "condition" and hence the same two cases.
The lists depend only on the "condition" and are computed once for each "condition", so summing over the "nodes" gives the bound.
\end{proof}

\noindent
For $r = 2$ and binary "signatures", where all "conditions" are empty, \cref{thm:transfer} is~\cite[Proposition~20]{nakamuraFineGrainedDichotomyBoundedVariable2027} (via the translations of \cref{prop:cork-basics}).

\begin{restatedbody}{cor:fok-upper}
\savestatement{cor:fok-upper}{Fix $k \ge 2$.
Then $\MC{\kFO{k}}$ is solvable in $2^{\asympO_k(\len{\fml})} \cdot (n^{\omegak{k-1}} + m)$ time on "structures" with $n$ "elements" and $m$ tuples.}
\end{restatedbody}

\begin{proof}
Translate the "sentence" $\fml$ into a "term@@CoRk" by \cref{thm:fok-to-cork}, in $2^{\asympO_k(\len{\fml})}$ time and with "DAG size" $2^{\asympO_k(\len{\fml})}$, evaluate the "term@@CoRk" by \cref{thm:transfer} with $r = k-1$, and check whether the value of the "term@@CoRk" is nonempty.
\end{proof}

\noindent
In particular, for $k = 3$, this improves the bound $2^{\asympO(\len{\fml})}\cdot m^{\matrixexponent}$ of~\cite[Theorem~10]{nakamuraFineGrainedDichotomyBoundedVariable2027} over "signatures" with "relation symbols" of "arity" at least $3$; for example, if $m = n^3$, then the bound only gives $2^{\asympO(\len{\fml})}\cdot n^{3\matrixexponent}$.

\begin{corollary}[Fixed finite signature]\label{cor:fok-upper-fixed}
\savestatement{cor:fok-upper-fixed}{Fix $k \ge 2$ and a finite "signature" $\sig$.
Then $\MC{\kFO{k}\sigres{\sig}}$ is solvable in $2^{\asympO_{k,\sig}(\treelen{\fml}/\log\treelen{\fml})} \cdot (n^{\omegak{k-1}} + m)$ time.}
\end{corollary}

\begin{proof}
By \cref{cor:sizes-fixed} and \cref{thm:transfer}, as in the proof of \cref{cor:fok-upper}.
\end{proof}
\subsection{A conditional lower bound}\label{sec:lower-summary}\AP
Complementing \cref{cor:fok-upper}, we show that the exponent $\omegak{k-1}$ cannot be improved, even for a single fixed "sentence", if "orthogonal-vector hypercliques" cannot be detected in $\asympO(N^{\omegak{k-1}-\eps})$ time for any $\eps > 0$.
For "vectors" $v_1,\dots,v_r \in \set{0,1}^d$, their ""generalized inner product"" is the number of coordinates $\ell \in \rangeone{d}$ with $v_1\ith{\ell} = \dots = v_r\ith{\ell} = 1$; they are ""orthogonal"" if this number is $0$. The ""orthogonal-vector hyperclique problem""
$\intro*\OVHyperCliqueProblem{(k,r)}$ asks, given $N$ "vectors" in $\set{0,1}^d$ (of ""dimension"" $d$), for $k$ distinct ones, an ""orthogonal-vector hyperclique"", such that every $r$ of these have "generalized inner product" $0$.
We adopt the ""well-formed"" instances of~\cite[\S4.1]{nakamuraFineGrainedDichotomyBoundedVariable2027}, in which every nonempty set of fewer than $r$ "vectors" has a positive "generalized inner product".
The following is the ""orthogonal-vector hyperclique hypothesis"" of~\cite[\S4.1]{nakamuraFineGrainedDichotomyBoundedVariable2027} with the exponent replaced by a parameter $\gamma$.
There, the exponent is $k$ for $r \ge 3$, and $\matrixexponent$ for $(k,r) = (3,2)$; we use $r = k-1$.
\begin{hypothesis}[Orthogonal-Vector Hyperclique Hypothesis $\intro*\OVHCHyp{k}{r}{\gamma}$]\label{hyp:ovhc}
Let $k > r \ge 2$ and $\gamma > 1$. For every $\eps > 0$ there is $c > 0$ such that $\KrOVHC$ on "well-formed" instances of "dimension"
at most $c\log N$ cannot be solved in $\asympO(N^{\gamma-\eps})$ time.
\end{hypothesis}

\begin{proposition}[{Corollary of~\cite[Lemma~69]{nakamuraFineGrainedDichotomyBoundedVariable2027}}]\label{thm:lower-summary}
\savestatement{thm:lower-summary}{Fix $k \ge 3$. There is a fixed $\kPFO{k}$-"sentence" $\PhiFixed{k}$ in $\kFOq{k}{\exists^k\forall}$ over one binary "relation" with the following property.
For every $\gamma > 1$ and every $c > 0$, an $\asympO(m^{\gamma})$-time algorithm for $\MC{\set{\PhiFixed{k}}}$ solves $\OVHyperCliqueProblem{(k,k-1)}$ on "well-formed" instances of "dimension" at most $c\log N$ in $N^{\gamma+o(1)}$ time.
In particular, under $\OVHCHyp{k}{k-1}{\omegak{k-1}}$, $\MC{\set{\PhiFixed{k}}}$ cannot be solved in $\asympO(m^{\omegak{k-1}-\eps})$ time for any $\eps > 0$.}
\end{proposition}

\begin{proof}
By~\cite[Lemma~69]{nakamuraFineGrainedDichotomyBoundedVariable2027} for $r = k-1$, with $\intro*\PhiFixed{k}$ the "sentence" given there, a "well-formed" instance of $N$ "vectors" of "dimension" $d$ yields, in $\asympO(N(d+1))$ time, a "structure" with $n = N + d$ "elements" and $m \le N(d+1)$ tuples that satisfies $\PhiFixed{k}$ iff the instance has an "orthogonal-vector hyperclique".
For $d \le c\log N$, we have $m = \asympO(N\log N)$, which gives the first statement, and the second follows from the first with $\gamma = \omegak{k-1} - \eps$ for small $\eps > 0$.
\end{proof}

\noindent
So, under the hypothesis, $\MC{\set{\PhiFixed{k}}}$ cannot be solved in $\asympO(n^{\omegak{k-1}-\eps})$ time for any $\eps > 0$ either, on "structures" with $m = \asympO(n\log n)$; this form is directly comparable with \cref{cor:fok-upper}.

One "$(k-1)$-wise matrix product" of the $0/1$ tensor of "orthogonal" $(k-1)$-tuples of "vectors" detects "orthogonal-vector hypercliques" of "dimension" $c\log N$ in $N^{\omegak{k-1}+o(1)}$ time, so $\OVHCHyp{k}{k-1}{\omegak{k-1}}$ states that this algorithm cannot be improved polynomially; as \cref{thm:lower-summary} holds for every $\gamma$, the lower bound for $\PhiFixed{k}$ follows the true exponent of $\OVHyperCliqueProblem{(k,k-1)}$, whatever its value.
The hypothesis is no stronger than the original one of~\cite[\S4.1]{nakamuraFineGrainedDichotomyBoundedVariable2027}: they coincide for $k = 3$, where both are the \OVTriangle{} hypothesis of Alman and Vassilevska Williams~\cite[\S1.1]{almanOVGraphsAre2020} on "well-formed" instances, and for $k \ge 4$ the original one implies the hypothesis.
The original hypothesis is implied by the \SparseMAXxSATHypothesis{(k-1)}~\cite[Proposition~14]{nakamuraFineGrainedDichotomyBoundedVariable2027}, which fails by the subexponential SAT algorithms that OpenAI~\cite[Theorem~1.1]{openaiETHFalse2026} and Anthropic~\cite[Theorem~1]{anthropicETHFalse2026} announced~\cite[\S1]{almanFindingHypercliquesFaster2026} (see also \cref{app:sparse-maxsat}).
For $k \ge 4$, the original hypothesis also fails if $\omegak{k-1} < k$.
Neither fact refutes $\OVHCHyp{k}{k-1}{\omegak{k-1}}$, but beyond these stronger hypotheses we know of no evidence for $\OVHCHyp{k}{k-1}{\omegak{k-1}}$.
\section{Conclusion}\label{sec:conclusion}

We have introduced $\kCoR{k-1}$, a calculus of $(k-1)$-ary "relations" that captures $\kFO{k}$-"formulas" with at most $k-1$ "free variables" level by level in the "quantifier-alternation hierarchy" (\cref{thm:fok-to-cork}).
The "arity" $k-1$ cannot be reduced, even for $\kPP{k}$-"sentences" over one binary "relation" (\cref{thm:dimension}).

$\kCoR{k-1}$ also yields $2^{\asympO_k(\len{\fml})}\cdot(n^{\omegak{k-1}} + m)$-time "query evaluation" for $\kFO{k}$-"sentences" $\fml$ (\cref{cor:fok-upper}).
The resulting algorithm is faster than bottom-up evaluation if $\omegak{k-1} < k$.
For $k \ge 3$, under $\OVHCHyp{k}{k-1}{\omegak{k-1}}$, the exponent $\omegak{k-1}$ cannot be improved, already for a fixed "sentence" over one binary "relation" (\cref{thm:lower-summary}).

A natural further direction is to lift $\kCoR{k-1}$ to extensions of $\kFO{k}$, for example with transitive closure, fixed points, counting quantifiers, or aggregation.
For such extensions, we leave open whether there is a calculus of tight "arity", as \cref{thm:fok-to-cork,thm:dimension} give for $\kFO{k}$.

\bibliographystyle{ACM-Reference-Format}
\bibliography{main}

\clearpage
\appendix
\crefalias{section}{appendix}
\crefalias{subsection}{appendix}
\crefalias{subsubsection}{appendix}
\clearpage
\appendixgroup{sec:relwork}
\section{Note: Sparse MAX-SAT Hypotheses,
the Orthogonal-Vector Hyperclique Hypothesis, and
the $\omegak{k-1}$-parameterized Orthogonal-Vector Hyperclique Hypothesis}\label{app:sparse-maxsat}

\AP
For $r \ge 3$, the \intro*\SparseMAXxSATHypothesis{r}~\cite[\S3]{nakamuraFineGrainedDichotomyBoundedVariable2027} (for $r = 3$, \cite[Hypothesis~3]{almanOVGraphsAre2020}) asserts that, for each $\eps > 0$, \intro*\MAXxSATProblem{r} at some constant ""clause"" density cannot be solved in $\asympO(2^{(1-\eps)s})$ time on $s$ ""variables@@propositional"".
For $r = 2$, the \SparseMAXxSATHypothesis{2} of Alman and Vassilevska Williams~\cite[Hypothesis~4]{almanOVGraphsAre2020} asserts that, for each $\eps > 0$, \MAXxSATProblem{2} at some constant "clause" density cannot be solved in $\asympO(2^{(\matrixexponent/3-\eps)s})$ time on $s$ "variables@@propositional"; the algorithm of Williams~\cite[Theorem~3.1]{williamsNewAlgorithmOptimal2005} solves \MAXxSATProblem{2} in $\poly(s)\cdot 2^{(\matrixexponent/3)s}$ time.

These hypotheses reduce to the "orthogonal-vector hyperclique hypothesis".
For $k \ge 4$, the \SparseMAXxSATHypothesis{(k-1)} implies $\OVHCHyp{k}{k-1}{k}$, and the \SparseMAXxSATHypothesis{2} implies the \OVTriangle{} hypothesis, which is $\OVHCHyp{3}{2}{\matrixexponent}$~\cites[Proposition~14]{nakamuraFineGrainedDichotomyBoundedVariable2027}[Theorem~5]{almanOVGraphsAre2020}.
Through these implications, \cite[Theorem~8 and Corollary~9]{nakamuraFineGrainedDichotomyBoundedVariable2027} proves its lower bounds under the \SparseMAXxSATHypothesis{(k-1)}.

\AP
These hypotheses fail by recent announcements that also refute the ""exponential time hypothesis"" ("ETH").
OpenAI~\cite[Theorem~1.1]{openaiETHFalse2026} and Anthropic~\cite[Theorem~1]{anthropicETHFalse2026} announced subexponential algorithms for 3-SAT, which refute the "ETH"~\cite[\S1]{almanFindingHypercliquesFaster2026}.
Then \MAXxSATProblem{r} with $\asympO(s)$ "clauses@@propositional" on $s$ "variables@@propositional" is in $2^{o(s)}$ time, which refutes the \SparseMAXxSATHypothesis{r} for every $r$~\cite[\S1]{almanFindingHypercliquesFaster2026}.
This refutation removes the derivations above, but by itself it does not refute the "orthogonal-vector hyperclique hypothesis".

\begin{figure}[!b]
\centering
\footnotesize
\colorlet{tcyan}{blue!10}\colorlet{torange}{orange!18}\colorlet{tgray}{black!5}
\renewcommand{\arraystretch}{1.2}
\edef\hrowA{\the\dimexpr 1.4\baselineskip\relax}\edef\hrowB{\the\dimexpr 3.3\baselineskip\relax}%
\edef\hrowAll{\the\dimexpr\hrowA+2\dimexpr\hrowB\relax+2\arrayrulewidth\relax}%
\newcommand{\cellL}[2]{\parbox[c][#1][c]{1.5cm}{\centering #2}}
\newcommand{\cellR}[2]{\parbox[c][#1][c]{3.95cm}{\centering #2}}
\setlength{\tabcolsep}{2pt}
\newcommand{\dichohead}{\parbox{0.55cm}{\centering $k$} & $\sigarity{\sig} \le 1$ & $\sigarity{\sig} \ge 2$ \\ \hline}
\begin{subfigure}[b]{0.465\textwidth}
\centering
\begin{tabular}{c|c|c}
\dichohead
$2$ & \cellcolor{tgray}\cellL{\hrowA}{} & \cellcolor{tcyan}\cellR{\hrowA}{$2^{\asympO(\len{\fml})} m$, via $\mathrm{ML}^{\star}$} \\ \hhline{->{\arrayrulecolor{tgray}}->{\arrayrulecolor{black}}-}
$3$ & \cellcolor{tgray}\cellL{\hrowB}{} & \cellcolor{tcyan}\cellR{\hrowB}{$2^{\asympO(\len{\fml})} m^{\matrixexponent}$, via $\CoR$;\\ not $\asympO(m^{\matrixexponent-\eps})$ under the \SparseMAXxSATHypothesis{2}} \\ \hhline{->{\arrayrulecolor{tgray}}->{\arrayrulecolor{black}}-}
$\ge 4$ & \cellcolor{tgray}\cellL{\hrowB}{\raisebox{\dimexpr 0.5\dimexpr\hrowA\relax+0.5\dimexpr\hrowB\relax+\arrayrulewidth\relax}[0pt][0pt]{\parbox{1.5cm}{\centering\color{black!65}$2^{\asympO(\len{\fml})} m$, via $\mathrm{C}^{1}$}}} & \cellcolor{torange}\cellR{\hrowB}{$\asympO_k(\len{\fml}\, m^{k})$ (bottom-up);\\ not $\asympO(m^{k-\eps})$ under the \SparseMAXxSATHypothesis{(k-1)}} \\
\end{tabular}
\caption{\cite[Table~1 and Corollary~9]{nakamuraFineGrainedDichotomyBoundedVariable2027}.}
\end{subfigure}%
\hfill\raisebox{6\baselineskip}{\tikz\draw[-{Stealth[length=2.5mm,width=3.5mm]}, line width=1.6pt, black!60] (0,0) -- (0.5,0);}\hfill
\begin{subfigure}[b]{0.465\textwidth}
\centering
\begin{tabular}{c|c|c}
\dichohead
$\ge 2$ & \cellcolor{tgray}\cellL{\hrowAll}{\color{black!65}$2^{\asympO(\len{\fml})} m$, via $\mathrm{C}^{1}$~\cite{nakamuraFineGrainedDichotomyBoundedVariable2027}} & \cellcolor{tcyan}\cellR{\hrowAll}{\mbox{$2^{\asympO_k(\len{\fml})}(n^{\omegak{k-1}} + m)$, via $\kCoR{k-1}$;}\\ not $\asympO(m^{\omegak{k-1}-\eps})$ under $\OVHCHyp{k}{k-1}{\omegak{k-1}}$ (for $k \ge 3$)} \\
\end{tabular}
\caption{This paper (\cref{cor:fok-upper} and \cref{thm:lower-summary}).}
\end{subfigure}
\caption{Fine-grained complexity of $\kFO{k}$ "query evaluation" for "signatures" of the maximum "arity" $\sigarity{\sig}$, on "structures" with $n$ "elements" and $m$ tuples.
$\mathrm{C}^{1}$ is the one-variable counting logic and $\mathrm{ML}^{\star}$ is the Boolean modal logic (\cite{nakamuraFineGrainedDichotomyBoundedVariable2027}), which serve there as normal forms as $\CoR$ does for $k = 3$.
``Not $\asympO(m^{\gamma-\eps})$'': some fixed "sentence" has no $\asympO(m^{\gamma-\eps})$-time evaluation for any $\eps > 0$.}
\label{fig:nu27}
\Description{Two tables side by side, with an arrow from the left one to the right one, rows k = 2, 3, at least 4, columns maximum arity at most 1 and at least 2. Gray cells, the same in both, with time m for arity at most 1, spanning all rows. Before, a blue cell for k = 2 and arity at least 2 with time m via ML-star. Before (Nakamura and Uezato): a blue cell with m to the omega via CoR for k = 3, and an orange cell for k at least 4 with the bottom-up time m to the k, not improvable polynomially under the Sparse MAX-(k-1)-SAT hypothesis. After (this paper): one row for k at least 2; a blue cell for arity at least 2, n to the omega_{k-1} plus m via CoR^{k-1}, not improvable polynomially under OVHC with exponent omega_{k-1} for k at least 3.}
\end{figure}
 
\begin{remark}\label{rem:ovhc}
For $\OVHCHyp{k}{k-1}{\gamma}$, the exponent $\gamma = \omegak{k-1}$ is natural in the following sense:
\begin{itemize}
    \item For $\KrOVHC$, the explicit $r$-uniform hypergraph of "orthogonal" $r$-sets can be built in $\asympO(N^r d)$ time, after which any "hyperclique" algorithm applies.
    For $r = k-1$, one "$(k-1)$-wise matrix product" gives $N^{\omegak{k-1}}$ time (\cref{sec:gp}).
    Hence $\OVHCHyp{k}{k-1}{\gamma}$ is false for $\gamma > \omegak{k-1}$, and $\OVHCHyp{k}{k-1}{\omegak{k-1}}$ states that this upper bound is optimal for $\OVHyperCliqueProblem{(k,k-1)}$ of "dimension" $c\log N$.

    \item For $k = 3$, $\OVHCHyp{3}{2}{\matrixexponent}$ is the \OVTriangle{} hypothesis~\cite[\S4.1]{nakamuraFineGrainedDichotomyBoundedVariable2027}, which is stated for "well-formed" instances.
So it implies that Boolean $n \times n$ matrix multiplication cannot be done in $\asympO(n^{\matrixexponent-\eps})$ time for any $\eps > 0$, since such an algorithm would solve \OVTriangle{} of "dimension" $c\log N$ in $\asympO(N^2\log N + N^{\matrixexponent-\eps})$ time, which is $\asympO(N^{\matrixexponent-\eps/2})$ as $\matrixexponent-\eps \ge 2$.
\end{itemize}
\end{remark}

Recent preprints announced faster algorithms for "hypercliques"~\cite{almanFindingHypercliquesFaster2026,fischerHypercliqueHypothesisFalse2026,chanThreeUniformHypercliqueHypothesis2026}.
They refute the hypothesis of Lincoln et al.~\cite[Hypothesis~1.4]{lincolnTightHardnessShortest2018} that $k$-"hypercliques" in $(k-1)$-"uniform hypergraphs" cannot be detected in $\asympO(n^{k-\eps})$ time for any $\eps > 0$.
In particular, Alman et al.~\cite[Theorem~3]{almanFindingHypercliquesFaster2026} announced that $\MP_{k-1}$ of $0/1$ tensors can be computed in $\asympO(n^{k-\eps})$ time for some $\eps > 0$, so that $\omegak{k-1} < k$.
Since one "$(k-1)$-wise matrix product" detects "orthogonal-vector hypercliques" (\cref{rem:ovhc}), $\OVHCHyp{k}{k-1}{k}$ then fails.
The \SparseMAXxSATHypothesis{(k-1)} also fails by this algorithm alone, through the reduction of~\cite[\S3]{williamsNewAlgorithmOptimal2005} and~\cite[\S8 and Lemma~9.1]{lincolnTightHardnessShortest2018} from \MAXxSATProblem{(k-1)} to $\MP_{k-1}$, which takes $\poly(s)\cdot 2^{(\omegak{k-1}/k)s}$ time.

Our lower bound uses $\OVHCHyp{k}{k-1}{\omegak{k-1}}$ instead (\cref{sec:lower-summary}), which these announcements do not refute.
Whether $\OVHCHyp{k}{k-1}{\omegak{k-1}}$ holds is open, and further algorithmic progress may refute it as well.
The reduction behind \cref{thm:lower-summary}, however, holds for every exponent $\gamma$.

\Cref{fig:nu27} contrasts the bounds of~\cite{nakamuraFineGrainedDichotomyBoundedVariable2027}, stated under these hypotheses, with ours.
\clearpage
\appendixgroup{sec:cork}
\section{Proof of \cref{prop:cork-basics}: Expressive Power Equivalence of Tarski's CoR and \texorpdfstring{$\kCoRcf{2}$}{CoR\textunderscore 2}}\label{app:guard-free}

\AP
We recall "Tarski's calculus of relations"~\cite{tarskiCalculusRelations1941}, with "projections@@CoR" as in~\cite[\S2]{nakamuraExpressivePowerSuccinctness2022}.
Its "terms@@CoR" over a binary "signature" $\sig$ are generated by
\[
  \termA ~\Coloneqq~ R \mid \intro*\corid \mid \cortop \mid \termA \corcup \termA \mid \termA \corcap \termA \mid \corcompl{\termA} \mid \corproj{\termA}{\pi} \mid \termA \intro*\compo \termA \mid \termA \intro*\cordagger \termA \qquad (R \in \sig,\ \pi \in \set{11, 12, 21, 22}),
\]
with the "identity@@CoR" $\corid$, the ""projections@@CoR"" $\intro*\corproj{-}{\pi}$ for the maps $\pi \colon \rangeone{2} \to \rangeone{2}$, written as the words $\pi(1)\pi(2)$, the "composition@@CoR" $\compo$ (relative product), and its "dual", the ""relative sum"" $\cordagger$.
The "converse" $\intro*\corconv{\termA}$ is the "projection@@CoR" $\corproj{\termA}{21}$.
Tarski's original calculus has the "converse" but no other "projections@@CoR"; the other "projections@@CoR" are expressible, as $\corproj{\termA}{12} = \termA$, $\corproj{\termA}{11} \semeq (\termA \corcap \corid) \compo \cortop$ and $\corproj{\termA}{22} \semeq \cortop \compo (\termA \corcap \corid)$, but they are included so that the expressive power matches level by level in the "quantifier-alternation hierarchy"~\cite[Remark~2.2 and Corollary~3.14]{nakamuraExpressivePowerSuccinctness2022}.
Given a "structure" $\struc$, their "semantics@@CoR" $\sem{\termA}^{\struc} \subseteq \univ{\struc}^{2}$ is defined by
\begin{align*}
  \sem{R}^{\struc} &\defeq R^{\struc}, \quad \sem{\corid}^{\struc} \defeq \set{(x,y) \mid x = y}, \quad \sem{\cortop}^{\struc} \defeq \univ{\struc}^{2},\\
  \sem{\corproj{\termA}{\pi}}^{\struc} &\defeq \set{(x_1,x_2) \mid (x_{\pi(1)},x_{\pi(2)}) \in \sem{\termA}^{\struc}},\\
  \sem{\termA \corcup \termB}^{\struc} &\defeq \sem{\termA}^{\struc} \cup \sem{\termB}^{\struc}, \quad \sem{\termA \corcap \termB}^{\struc} \defeq \sem{\termA}^{\struc} \cap \sem{\termB}^{\struc}, \quad \sem{\corcompl{\termA}}^{\struc} \defeq \univ{\struc}^{2} \setminus \sem{\termA}^{\struc},\\
  \sem{\termA \compo \termB}^{\struc} &\defeq \set{(x,y) \mid \exists z,~ (x,z) \in \sem{\termA}^{\struc} \text{ and } (z,y) \in \sem{\termB}^{\struc}},\\
  \sem{\termA \cordagger \termB}^{\struc} &\defeq \set{(x,y) \mid \forall z,~ (x,z) \in \sem{\termA}^{\struc} \text{ or } (z,y) \in \sem{\termB}^{\struc}}.
\end{align*}

\AP
A $\CoR$-"term@@CoR" is in ""projection normal form"" \cite[Proposition~5.2]{nakamuraExpressivePowerSuccinctness2022} if its only "projections@@CoR" are "converses" $\corconv{R}$ of "relation symbols" $R \in \sig$, that is, if it is generated by $\termA \Coloneqq R \mid \corconv{R} \mid \corid \mid \cortop \mid \termA \corcup \termA \mid \termA \corcap \termA \mid \corcompl{\termA} \mid \termA \compo \termA \mid \termA \cordagger \termA$.
As for the positive calculus of relations~\cite[Proposition~5.2]{nakamuraExpressivePowerSuccinctness2022}, every $\CoR$-"term@@CoR" is translated into a "semantically equivalent" "term@@CoR" in "projection normal form": first replace $\corproj{\termA}{12}$ by $\termA$, $\corproj{\termA}{11}$ by $(\termA \corcap \corid) \compo \cortop$ and $\corproj{\termA}{22}$ by $\cortop \compo (\termA \corcap \corid)$; then push the "converses" down to the "relation symbols" by $\corconv{(\corconv{\termA})} \to \termA$, $\corconv{\corid} \to \corid$, $\corconv{\cortop} \to \cortop$, $\corconv{(\termA \corcup \termB)} \to \corconv{\termA} \corcup \corconv{\termB}$, $\corconv{(\termA \corcap \termB)} \to \corconv{\termA} \corcap \corconv{\termB}$, $\corconv{(\corcompl{\termA})} \to \corcompl{(\corconv{\termA})}$, $\corconv{(\termA \compo \termB)} \to \corconv{\termB} \compo \corconv{\termA}$ and $\corconv{(\termA \cordagger \termB)} \to \corconv{\termB} \cordagger \corconv{\termA}$.
Each "node" yields at most two "nodes", for the "term@@CoR" and its "converse", and each rule adds $\asympO(1)$ "nodes", so the translation takes linear time and gives a "term@@CoR" of linear "size"; a "tree-represented" "term@@CoR" stays "tree-represented", as each "node" is rewritten once.

\Cref{fig:cor3} defines $\intro*\trtwo$ for the "terms@@CoR" in "projection normal form" and $\intro*\trtarski$.

\begin{figure}[!h]
\footnotesize\setlength{\jot}{0pt}
\begin{subfigure}[t]{0.555\textwidth}
\begin{rulesbox}[equal height group=cor3, valign=center, left=.5mm, right=.5mm, top=0mm, bottom=0mm]
\centering
$\displaystyle
\begin{gathered}
\begin{alignedat}{2}
  \trtwo(R) &\defeq \relatom{R}{12} &\;\; \trtwo(\corconv{R}) &\defeq \relatom{R}{21}\\
  \trtwo(\corid) &\defeq \cordiag{1}{2} &\;\; \trtwo(\cortop) &\defeq \cordiag{1}{1}\\
  \trtwo(\termA \corcup \termB) &\defeq \trtwo(\termA) \corcup \trtwo(\termB) &\;\; \trtwo(\termA \corcap \termB) &\defeq \trtwo(\termA) \corcap \trtwo(\termB)
\end{alignedat}
\\
\begin{aligned}
  \trtwo(\corcompl{\termA}) &\defeq \corcompl{\trtwo(\termA)}\\
  \trtwo(\termA \compo \termB) &\defeq \gcomp(\trtwo(\termB), \trtwo(\termA))\\
  \trtwo(\termA \cordagger \termB) &\defeq \gcompdual(\trtwo(\termB), \trtwo(\termA))
\end{aligned}
\end{gathered}
$
\end{rulesbox}
\caption{$\trtwo$: Translation from $\CoR$-"terms@@CoR" in "projection normal form" into $\kCoRcf{2}$.}
\label{fig:cor3-to}
\end{subfigure}%
\hfill
\begin{subfigure}[t]{0.435\textwidth}
\begin{rulesbox}[equal height group=cor3, valign=center, left=.5mm, right=.5mm, top=0mm, bottom=0mm]
\centering
$\displaystyle
\begin{gathered}
\begin{alignedat}{2}
  \trtarski(\relatom{R}{\bar\imath}) &\defeq \corproj{R}{\bar\imath} &\;\; & \\
  \trtarski(\cordiag{i}{j}) &\defeq \corid \ (i \ne j) &\;\; \trtarski(\cordiag{i}{i}) &\defeq \cortop
\end{alignedat}
\\
\begin{aligned}
  \trtarski(\corcompl{\termA}) &\defeq \corcompl{\trtarski(\termA)}\\
  \trtarski(\termA \corcup \termB) &\defeq \trtarski(\termA) \corcup \trtarski(\termB)\\
  \trtarski(\termA \corcap \termB) &\defeq \trtarski(\termA) \corcap \trtarski(\termB)\\
  \trtarski(\gcomp(\termA_1, \termA_2)) &\defeq \trtarski(\termA_2) \compo \trtarski(\termA_1)\\
  \trtarski(\gcompdual(\termA_1, \termA_2)) &\defeq \trtarski(\termA_2) \cordagger \trtarski(\termA_1)
\end{aligned}
\end{gathered}
$
\end{rulesbox}
\caption{$\trtarski$: Translation from $\kCoRcf{2}$ into $\CoR$.}
\label{fig:cor3-back}
\end{subfigure}
\caption{The translations between $\CoR$ and $\kCoRcf{2}$ (\cref{prop:cork-basics}).}
\label{fig:cor3}
\Description{Two inductive definitions side by side. Left: the translation Tr_1 of CoR-terms in projection normal form, in which the only projections are converses of relation symbols, into CoR^2-terms: a relation symbol R goes to R_12 and its converse to R_21, the identity to the diagonal D_12, the full relation to D_11, Boolean operators are kept, and composition and relative sum become the 2-wise composition and its dual with the arguments swapped. Right: the translation Tr_2 of CoR^2-terms without conditions into CoR-terms: a relation atom R_i goes to the projection of R by the same pair i of positions, the diagonals to the identity or the full relation, and the 2-wise composition and its dual to composition and relative sum with the arguments swapped.}
\end{figure}
 
\begin{claim}
For every $\CoR$-"term@@CoR" $\termA$ in "projection normal form", $\trtwo(\termA)(x_1,x_2) \semeq \termA(x_1,x_2)$.
\end{claim}
\begin{claimproof}
By induction on $\termA$.
For $\corconv{R}$, $\relatom{R}{21}(x_1,x_2)$ holds iff $(x_2,x_1) \in R$.
The only nontrivial case is $\compo$, as $\cordagger$ is dual.
By the "semantics@@CoR" of $\gcomp$ and the induction hypothesis,
\[
  \gcomp(\trtwo(\termB), \trtwo(\termA))(x_1,x_2) \;\semeq\; \exists z.\, \bigl(\termB(z,x_2) \land \termA(x_1,z)\bigr) \;\semeq\; (\termA \compo \termB)(x_1,x_2). \qedhere
\]
\end{claimproof}

\begin{claim}
For every $\kCoRcf{2}$-"term@@CoRk" $\termA$, $\trtarski(\termA)(x_1,x_2) \semeq \termA(x_1,x_2)$.
\end{claim}
\begin{claimproof}
By induction on $\termA$.
The only nontrivial case is "compositions", as "duals" are dual.
By the "semantics@@CoR" of $\compo$ and the induction hypothesis,
\[
  (\trtarski(\termA_2) \compo \trtarski(\termA_1))(x_1,x_2) \;\semeq\; \exists z.\, \bigl(\termA_2(x_1,z) \land \termA_1(z,x_2)\bigr) \;\semeq\; \gcomp(\termA_1,\termA_2)(x_1,x_2). \qedhere
\]
\end{claimproof}

\restatestatement{prop:cork-basics}{sec:cork}

\begin{proof}
By the two claims, the "projection normal form" followed by $\trtwo$, and $\trtarski$, preserve the "semantics@@CoR".
Each "node" is mapped to $\asympO(1)$ "nodes", so memoizing one "term@@CoR" for each "node" gives linear "size" and time; "tree-represented" "terms@@CoR", whose "nodes" are translated once, stay "tree-represented".
\end{proof}
\clearpage
\appendixgroup{sec:translation}
\section{Proof of \cref{prop:cor-to-fo}: \texorpdfstring{From $\kCoR{k-1}$ to $\kFO{k}$}{From CoR\textasciicircum(k-1) to FO\textasciicircum k}}\label{app:cor-to-fo}
Fix $k \ge 2$ and "variables" $x_1,\dots,x_k$.
We compute "quantifier languages" bottom-up: "atoms" of $\kFO{k}$-"formulas" and "atoms@@CoR" of $\kCoR{k-1}$-"terms@@CoRk" have only the empty word; $\land$, $\lor$, $\corcap$ and $\corcup$ take the union of the words of their arguments; $\lnot$ and "complement" swap $\exists$ and $\forall$ in every word; and $\exists x$ and $\gcomp_{\Gamma}$ (resp.\ $\forall x$ and $\gcompdual_{\Gamma}$) keep the words of their arguments and add them with $\exists$ (resp.\ $\forall$) in front.

\restatestatement{prop:cor-to-fo}{sec:translation}
\begin{proof}
This direction is shown by the standard translation.
\Cref{fig:cor-to-fo} defines, for every "position assignment" $\bar v$, a "formula" $\intro*\trfo{\bar v}(\termA)$ with $k$ "variables" by induction on "terms@@CoRk" $\termA$, where $\trfo{\bar v v_k}$ applies these rules with "positions" in $\rangeone{k}$ to the "condition" $\Gamma$, a $\kCoR{k}$-"term@@CoRk".

\begin{figure}[h]
\begin{rulesbox}[left=.5mm, right=.5mm]
\small
\centering
$\displaystyle
\begin{gathered}
\begin{alignedat}{3}
  \trfo{\bar v}(\relatom{R}{i_1 i_2 \cdots i_{\arity{R}}}) &\defeq R(v_{i_1},v_{i_2},\dots,v_{i_{\arity{R}}}) &\quad \trfo{\bar v}(\termA \corcap \termB) &\defeq \trfo{\bar v}(\termA) \land \trfo{\bar v}(\termB) &\quad \trfo{\bar v}(\corcompl{\termA}) &\defeq \lnot \trfo{\bar v}(\termA)\\
  \trfo{\bar v}(\cordiag{i}{j}) &\defeq (v_i = v_j) &\quad \trfo{\bar v}(\termA \corcup \termB) &\defeq \trfo{\bar v}(\termA) \lor \trfo{\bar v}(\termB) & &
\end{alignedat}
\\
\trfo{\bar v}(\gcomp_{\Gamma}(\termA_1,\dots,\termA_{k-1})) \defeq \exists v_k.\, \bigl(\trfo{\bar v v_k}(\Gamma) \land \textstyle\bigwedge_{i} \trfo{\upd{\bar v}{i}{v_k}}(\termA_i)\bigr)
\\
\trfo{\bar v}(\gcompdual_{\Gamma}(\termA_1,\dots,\termA_{k-1})) \defeq \forall v_k.\, \bigl(\trfo{\bar v v_k}(\Gamma) \to \textstyle\bigvee_{i} \trfo{\upd{\bar v}{i}{v_k}}(\termA_i)\bigr)
\end{gathered}
$
\end{rulesbox}
\caption{$\trfo{\bar v}$: Translation from $\kCoR{k-1}$ into $\kFO{k}$ (\cref{prop:cor-to-fo}).}
\label{fig:cor-to-fo}
\Description{Inductive definition of the translation Tr_3^v of terms into k-variable formulas, with one case per operator: atoms become atoms over the variables v, diagonals equalities, intersection, union and complement become conjunction, disjunction and negation, a composition with a condition becomes an existential quantifier over v_k of the condition and the arguments translated with v_k at their position, and a dual becomes a universal quantifier over v_k of the condition implying the disjunction of the arguments.}
\end{figure}
 
\begin{claim}
For every "term@@CoRk" $\termA$ and "position assignment" $\bar v$, $\trfo{\bar v}(\termA) \semeq \termA(\bar v)$.
\end{claim}
\begin{claimproof}
By induction on $\termA$.
In particular, the cases of $\gcomp_{\Gamma}$ and $\gcompdual_{\Gamma}$ are \eqref{eq:comp} and \eqref{eq:dual}, with $z$ renamed to $v_k$.
\end{claimproof}
\begin{claim}
For every "term@@CoRk" $\termA$ and "position assignment" $\bar v$, the "quantifier language" of $\trfo{\bar v}(\termA)$ is that of $\termA$.
\end{claim}
\begin{claimproof}
By induction on $\termA$: the two definitions of "quantifier languages" match rule by rule.
Indeed, $\gcomp_{\Gamma}$ and $\gcompdual_{\Gamma}$ become $\exists$ and $\forall$ in front of Boolean combinations of the translated arguments and of the "quantifier-free" $\trfo{\bar v v_k}(\Gamma)$, which adds only the empty word, already in every "quantifier language".
\end{claimproof}

\begin{claim}
For every "term@@CoRk" $\termA$ and "position assignment" $\bar v$, the "formula" $\trfo{\bar v}(\termA)$ has "DAG size" $k!\cdot\asympO(k\len{\termA}) = \asympO_k(\len{\termA})$ and is computed in the same time.
If $\termA$ is "tree-represented", then so is $\trfo{\bar v}(\termA)$, with "size" $\asympO(k\len{\termA})$.
\end{claim}
\begin{claimproof}
We memoize one "formula" for each "node" of $\termA$ and each "position assignment", i.e.\ at most $k!$ "formulas" per "node".
Each rule of \cref{fig:cor-to-fo} adds $\asympO(k)$ "nodes" on top of the memoized "formulas" of the arguments and of the "literals@@CoR" of the "condition".
Hence the "DAG size" is at most $k!\cdot\asympO(k\len{\termA})$, and so is the time.
If $\termA$ is "tree-represented", each "node" of $\termA$ is translated under one "position assignment" only, so no memoization is needed and the "formula" is "tree-represented" with "size" $\asympO(k\len{\termA})$.
\end{claimproof}
By these claims for $\bar v = y_1 \cdots y_{k-1}$, the "formula" $\trfo{\bar v}(\termA)$ is as required.
\end{proof}

\section{Proof of \cref{lem:fo-to-cor}: \texorpdfstring{From $\kFO{k}$ to $\kCoR{k-1}$}{From FO\textasciicircum k to CoR\textasciicircum(k-1)}}\label{app:fo-to-cor}
We use the "position assignments" $\bar v$, the notation $\termA(\bar v)$ and the translation $\trans{\bar v}$ of \cref{sec:translation} and \cref{fig:translation}.
\restatestatement{lem:fo-to-cor}{sec:translation-def}
\begin{proof}
Let $\fml$ have $\FV(\fml) \subseteq Y = \set{y_1,\dots,y_{k-1}}$ for distinct "variables" $y_i$.
The "variables" of $\fml$ outside $Y$ occur only bound, and there are at most $k - \card{\vars(\fml) \cap Y}$ of them.
We rename them injectively to the $y_i$ that do not occur in $\fml$ and one further "variable".
This gives a "semantically equivalent" "formula" with the same "quantifier language".
So we may assume that $\vars(\fml) \cup Y$ has at most $k$ "variables", and name them $x_1,\dots,x_k$.
We replace $\fml$ by its "NNF", which has the same "variables" and "quantifier language".
We show that $\trans{y_1 \cdots y_{k-1}}(\fml)$ is the required "term@@CoRk".
\begin{claim}
For every "position assignment" $\bar v$ and every "formula" $\fml[2]$ in "NNF" with $\vars(\fml[2]) \subseteq \set{x_1,\dots,x_k}$ and $\FV(\fml[2]) \subseteq \set{v_1,\dots,v_{k-1}}$, we have $\trans{\bar v}(\fml[2])(\bar v) \semeq \fml[2]$, and the "quantifier language" of $\trans{\bar v}(\fml[2])$ is included in that of $\fml[2]$.
\end{claim}
\begin{claimproof}
By induction on $\fml[2]$, simultaneously for all $\bar v$.

\proofcase{"Atoms" and Boolean connectives}
By the "semantics@@CoR" of $\relatom{R}{\bar\imath}$, $\cordiag{i}{j}$, "complement", $\corcap$ and $\corcup$ (\cref{def:cork}).

\proofcase{Existential "quantifiers@@fo" over $v_k$}
Let $\fml[2] = \exists v_k.\,\theta$, and let $\Gamma_0,\dots,\Gamma_k$ be the "parts" of a $\Gamma \in \DNF(\theta)$ (\cref{sec:translation-def}).
Then
\begin{align*}
  \trans{\bar v}(\fml[2])(\bar v)
  &\;\semeq\; \textstyle\bigvee_{\Gamma \in \DNF(\theta)} \bigl(\trans{\bar v}(\Gamma_k)(\bar v) \land \exists v_k.\, \bigl(\Gamma_0 \land \bigwedge_{i \in \rangeone{k-1}} \trans{\upd{\bar v}{i}{v_k}}(\Gamma_i)(\upd{\bar v}{i}{v_k})\bigr)\bigr)\\
  &\;\semeq\; \textstyle\bigvee_{\Gamma \in \DNF(\theta)} \exists v_k.\, \Gamma \;\semeq\; \exists v_k.\,\theta.
\end{align*}
The first equivalence is \eqref{eq:comp}, with $z$ renamed to $v_k$.
The second holds by induction, as the "q-literals" of $\Gamma_i$ are "subformulas" of $\fml[2]$ with "free variables" among $\upd{\bar v}{i}{v_k}$ for $i \in \rangeone{k-1}$ and among $\bar v$ for $i = k$, so that those of $\Gamma_k$ do not have $v_k$ free.
As "conditions" are "quantifier-free", the words of the "term@@CoRk" are the words $w$ of the "terms@@CoRk" of the "q-literals" of $\theta$, with or without $\exists$ in front; by induction, these words $w$ are words of the "q-literals", so all are words of $\exists v_k.\,\theta$.

\proofcase{Universal "quantifiers@@fo" over $v_k$}
Dual, with $\CNF(\theta)$ and the "intersection" of "duals".

\proofcase{Quantifiers over $v_i$ with $i \in \rangeone{k-1}$}
Then $\trans{\bar v}(\fml[2]) = \trans{\bar v'}(\fml[2])$ for $\bar v' \defeq \upd{\bar v}{i}{v_k}$, whose remaining "variable" is $v_i$, so the two cases above for $\bar v'$ give $\trans{\bar v}(\fml[2])(\bar v') \semeq \fml[2]$.
As neither $v_i$ nor $v_k$ is free in $\fml[2]$, replacing $v_k$ by $v_i$ at "position" $i$ gives $\trans{\bar v}(\fml[2])(\bar v) \semeq \fml[2]$.
\end{claimproof}
For $\bar v = y_1 \cdots y_{k-1}$, the claim shows that $\trans{\bar v}(\fml)$ "expresses" $\fml$ and that its "quantifier language" is included in that of $\fml$.

For the "size", we memoize one "term@@CoRk" for each "node" of $\fml$ and each "position assignment", i.e.\ at most $k!$ "terms@@CoRk" per "node"; the "free variables" of all "nodes" are computed bottom-up over the "DAG" of $\fml$, and hence the "parts" of the elements of $\DNF(\theta)$ and $\CNF(\theta)$.
At a "quantifier@@fo" $\exists v_k.\,\theta$ (dually $\forall v_k.\,\theta$, with $\CNF(\theta)$), let $p_\theta \defeq \card{\QLit(\theta)} \le \len{\fml}$.
Then $\DNF(\theta)$ has at most $2^{p_\theta}$ conjunctions, computed in $2^{\asympO(p_\theta)}\cdot\len{\theta}$ time, and each conjunction adds $\asympO(k + p_\theta)$ edges that refer to the memoized "terms@@CoRk" of the "q-literals" and to the "literals@@CoR" of its "condition", which are built once for each "q-literal" and "position assignment".
As $p_\theta \le \len{\fml}$, summing over the at most $\len{\fml}$ "quantifiers@@fo" and the at most $k!$ "position assignments" gives "DAG size" and time $k\cdot k!\cdot 2^{\asympO(\len{\fml})} = 2^{\asympO_k(\len{\fml})}$.
\end{proof}

\section{A Subexponential Bound over a Fixed Finite Signature}\label{app:sizes-fixed}
Over a fixed finite "signature", the translation of \cref{thm:fok-to-cork} also runs in time subexponential in the "tree size", by the following lemma; for "tree-represented" "formulas" this improves the bound of \cref{thm:fok-to-cork}.

\begin{lemma}\label{lem:few-literals}
\savestatement{lem:few-literals}{Fix $k \ge 2$ and a finite "signature" $\sig$.
Every $\kFO{k}\sigres{\sig}$-"formula" $\theta$ in "NNF" satisfies $\card{\QLit(\theta)} = \asympO_{k,\sig}(\treelen{\theta}/\log\treelen{\theta})$.}
\end{lemma}
\begin{proof}
The "q-literals" of $\theta$ are "atoms", negated "atoms" and quantified "subformulas".
There are only $\asympO_{k,\sig}(1)$ "atoms" over $k$ "variable" names, and as many negated "atoms".
Let $p$ be the number of quantified "q-literals" of $\theta$.
Since only $k$ "variable" names occur and $\sig$ is fixed, the unfolded trees of "formulas" are trees over a fixed finite alphabet.
Thus, for every integer $s \ge 1$, the number of "formulas" of "tree size" at most $s$ is $2^{\asympO_{k,\sig}(s)}$, so $p$ syntactically distinct "formulas" have total "tree size" $\Omega_{k,\sig}(p \log p)$.
As no quantified "q-literal" of $\theta$ lies inside another, each of them occurs as a subtree of the unfolded tree of $\theta$, and these subtrees are disjoint, so $p \log p = \asympO_{k,\sig}(\treelen{\theta})$.
Thus, $p = \asympO_{k,\sig}(\treelen{\theta}/\log\treelen{\theta})$.
\end{proof}

\begin{corollary}\label{cor:sizes-fixed}
\savestatement{cor:sizes-fixed}{Fix $k \ge 2$ and a finite "signature" $\sig$.
For every $\kFO{k}\sigres{\sig}$-"formula" $\fml$ with at most $k-1$ "free variables",
a $\kCoR{k-1}$-"term@@CoRk" "expressing" $\fml$ is computed in $2^{\asympO_{k,\sig}(\treelen{\fml}/\log\treelen{\fml})}$ time, so its "DAG size" is $2^{\asympO_{k,\sig}(\treelen{\fml}/\log\treelen{\fml})}$.}
\end{corollary}
\begin{proof}
The "NNF" of $\fml$ (after renaming bound "variables" as in the proof of \cref{lem:fo-to-cor}) has "tree size" $\asympO(\treelen{\fml})$, and so does every scope $\theta$ of a "quantifier@@fo" in it.
By \cref{lem:few-literals}, $\card{\QLit(\theta)} = \asympO_{k,\sig}(\treelen{\fml}/\log\treelen{\fml})$.
By the proof of \cref{lem:fo-to-cor} (\cref{app:fo-to-cor}), the step at $\theta$ in its construction then has "size" and time $2^{\asympO(\card{\QLit(\theta)})} \cdot \asympO(k + \len{\theta}) = 2^{\asympO_{k,\sig}(\treelen{\fml}/\log\treelen{\fml})}$, as $\len{\theta} \le \treelen{\theta}$.
Summing over the at most $\asympO(\len{\fml})$ "quantifiers@@fo", with $\len{\fml} \le \treelen{\fml}$, and the at most $k!$ "position assignments" gives $2^{\asympO_{k,\sig}(\treelen{\fml}/\log\treelen{\fml})}$.
\end{proof}

For $k = 3$ over finite binary "signatures", Uezato and Nakamura announced this bound~\cite[\S5.1]{uezatoExponentialSuccinctnessGap2026} and its optimality: over one binary "relation", some "tree-represented" "formulas" $\fml$ require "DAG-represented" "terms@@CoRk" of "size" $2^{\Omega(\treelen{\fml}/\log\treelen{\fml})}$~\cite[Theorem~1.3]{uezatoExponentialSuccinctnessGap2026}.
For $k \ge 4$, whether this bound is optimal over one binary "relation" is open.
\clearpage
\appendixgroup{sec:dimension}
\section{Proof of \cref{lem:dimension-sep}: Separating the CFI Structures}\label{app:cfi-sep}
The construction, the parity argument and the "flipping" of "bits" are from~\cite[Lemma~6.2]{caiOptimalLowerBound1992} and~\cite[Definition~5.4 and Lemma~5.5]{rossmanEquiRankHomomorphismPreservation2025}.

\AP
Let $G = (V,F)$ be the "Gaifman graph" of $\pathpow{L}{k-1}$ (\cref{sec:cfi}), so $V = \set{v_1,\dots,v_L}$.
For $u \in V$ and $e \in F$, let $\intro*\unitat{u}\colon V \to \mathbb{F}_2$ and $\unitat{e}\colon F \to \mathbb{F}_2$ be $1$ at $u$ and at $e$, respectively, and $0$ elsewhere, so that $\struc = \cfi{0}$ and $\struc[2] = \cfi{\unitat{u^{\ast}}}$.

\restatestatement{lem:dimension-sep}{sec:dimension}

\begin{proof}[Proof of \cref{lem:dimension-sep}]
\AP
The "structure" $\pathpow{L}{k-1}$ is a ""core"", that is, every ""endomorphism"" of $\pathpow{L}{k-1}$, a "structure-homomorphism" from $\pathpow{L}{k-1}$ to itself, is an ""automorphism"": an "endomorphism" maps each $v_i$ to some $v_{j_i}$ with $j_1 < j_2 < \dots < j_L$, since $E$-edges go from smaller to larger indices, so it is the identity.
Up to indexing the "bits" by edges instead of neighbors, $\cfi{\xi}$ is Rossman's "structure"~\cite[Definition~5.4]{rossmanEquiRankHomomorphismPreservation2025}: the "element" $(v,\chi)$ corresponds to $\langle v,\alpha\rangle$ with $\alpha(v) = 0$ and $\alpha(w) = \chi(\set{v,w})$ for the neighbors $w$ of $v$.
So the claim is \cite[Lemma~5.5]{rossmanEquiRankHomomorphismPreservation2025} for $\xi = 0$, whose sum is $0$ on every connected component of $G$, and for $\xi = \unitat{u^{\ast}}$, whose sum is $1$ on the component of $u^{\ast}$.
\end{proof}

\section{Proof of \cref{lem:twist}: The CFI Structures Are Isomorphic Except at the Twist}\label{app:cfi-maps}

\AP
We recall the notation of \cref{app:cfi-sep}.
For $\sigma \in \mathbb{F}_2^{F}$, we let
\[ (\intro*\cfibd{\sigma})(v) \defeq \textstyle\sum_{e \in \edgesat{v}} \sigma(e) \qquad\text{and}\qquad \intro*\cfiiso{\sigma}(v,\chi) \defeq (v, \chi + \sigma|_{\edgesat{v}}). \]
Thus $\cfibd{\sigma}$ is the boundary of $\sigma$ over $\mathbb{F}_2$, and $\cfiiso{\sigma}$ "flips" every edge $e$ with $\sigma(e) = 1$; it is an "isomorphism" by \cref{lem:cfi-twist}.

\begin{lemma}["Flipping", cf.~{\cite[Lemma~6.2]{caiOptimalLowerBound1992}}]\label{lem:cfi-twist}
For every $\xi$ and $\sigma$, $\cfiiso{\sigma}$ is an "isomorphism" from $\cfi{\xi}$ onto $\cfi{\xi + \cfibd{\sigma}}$.
In particular, if $\sigma = \unitat{e_1} + \dots + \unitat{e_\ell}$ for the edges $e_1,\dots,e_\ell$ of a path from $u$ to $u'$, then $\cfibd{\sigma} = \unitat{u} + \unitat{u'}$ and $\cfi{\unitat{u}} \intro*\isom \cfi{\unitat{u'}}$.
\end{lemma}

\begin{proof}
Adding $\sigma|_{\edgesat{v}}$ changes the parity of the "bits" at $v$ by $(\cfibd{\sigma})(v)$, so $\cfiiso{\sigma}$ maps the "elements" of $\cfi{\xi}$ with "base vertex" $v$ bijectively onto those of $\cfi{\xi+\cfibd{\sigma}}$.
For an edge $e = \set{v,w}$, both $\chi(e)$ and $\chi'(e)$ are shifted by the same "bit" $\sigma(e)$, so $\chi(e) = \chi'(e)$ iff the shifted "bits" agree, and $\cfiiso{\sigma}$ preserves $E$ in both directions.
On a path, every inner "vertex" has two edges with $\sigma = 1$ and each end "vertex" one, which gives $\cfibd{\sigma}$.
\end{proof}

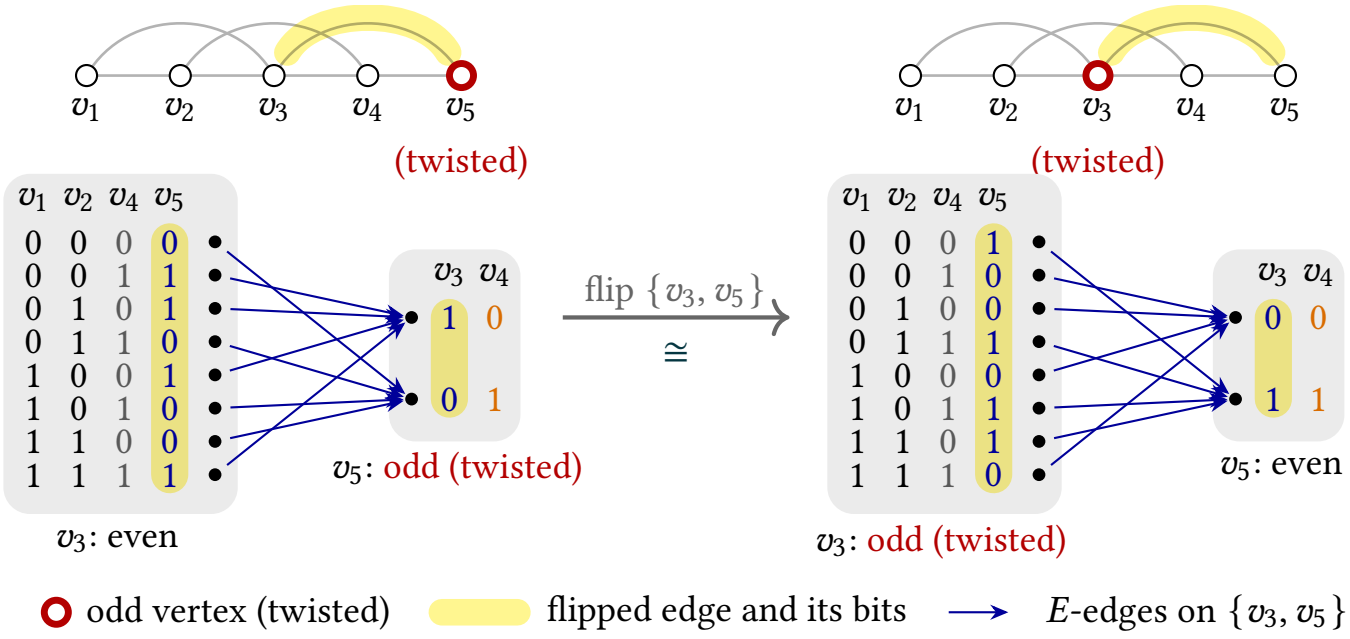
\begin{figure}[t]
\centering
\colorlet{HLC}{yellow!55}
\tikzset{every node/.style={font=\footnotesize},
  VX/.style={circle, fill=white, draw=black, inner sep=1.4pt},
  OD/.style={circle, fill=white, draw=red!70!black, line width=1.3pt, inner sep=1.6pt},
  GE/.style={black!30, line width=0.5pt},
  HL/.style={HLC, blend mode=multiply, line width=5pt, line cap=round, shorten <=5pt, shorten >=5pt},
  HC/.style={HLC, blend mode=multiply, line width=7pt, line cap=round},
  el/.style={circle, fill=black, inner sep=0pt, minimum size=2.4pt},
  BE/.style={->, blue!60!black, line width=0.4pt, shorten >=1.5pt, shorten <=1.5pt, >={Stealth[length=1.2mm, width=1mm]}},
  VL/.style={font=\scriptsize, inner sep=1pt},
  bits/.style={font=\scriptsize, inner sep=0pt}}
\newcommand{\cfiflippanel}[5]{%
  \foreach \i in {1,...,5} { \coordinate (g\i) at (#1+0.6+0.62*\i-0.62,3.2); }
  \foreach \i [evaluate=\i as \j using int(\i+1)] in {1,...,4} { \draw[GE] (g\i) -- (g\j); }
  \foreach \i [evaluate=\i as \j using int(\i+2)] in {1,...,3} { \draw[GE] (g\i) to[out=60, in=120, looseness=1.1] (g\j); }
  \draw[HL] (g3) to[out=60, in=120, looseness=1.1] (g5);
  \foreach \i in {1,...,5} { \node[VX] at (g\i) {}; \node[VL, below=3pt] at (g\i) {$v_{\i}$}; }
  \node[OD] at (g#2) {};
  \node[VL, text=red!70!black, below=12pt] at (g#2) {(twisted)};
  \fill[black!8, rounded corners=5pt] (#1+0.05,0.3) rectangle (#1+1.6,2.55);
  \fill[black!8, rounded corners=5pt] (#1+2.6,0.78) rectangle (#1+3.47,2.05);
  \draw[HC] (#1+1.15,2.1) -- (#1+1.15,0.56);
  \draw[HC] (#1+3.0,1.6) -- (#1+3.0,1.06);
  \foreach \x/\n in {0.25/1, 0.55/2, 0.85/4, 1.15/5} { \node[VL] at (#1+\x,2.38) {$v_{\n}$}; }
  \foreach \r/\a/\b/\c in {0/0/0/0, 1/0/0/1, 2/0/1/0, 3/0/1/1, 4/1/0/0, 5/1/0/1, 6/1/1/0, 7/1/1/1} {
    \pgfmathtruncatemacro{\bl}{mod(\a+\b+\c+#3,2)}
    \pgfmathtruncatemacro{\to}{mod(\bl+#3+1,2)}
    \pgfmathsetmacro{\yr}{2.1-0.22*\r}
    \node[bits] at (#1+0.25,\yr) {$\a$}; \node[bits] at (#1+0.55,\yr) {$\b$};
    \node[bits] at (#1+0.85,\yr) {$\color{black!65}\c$}; \node[bits] at (#1+1.15,\yr) {$\color{blue!60!black}\bl$};
    \node[el] (u\r) at (#1+1.45,\yr) {};
    \draw[BE] (u\r) -- (#1+2.75,{1.6-0.54*\to});
  }
  \foreach \x/\n in {3.0/3, 3.3/4} { \node[VL] at (#1+\x,1.88) {$v_{\n}$}; }
  \foreach \o in {0,1} {
    \pgfmathtruncatemacro{\bl}{mod(\o+#3+1,2)}
    \node[el] at (#1+2.75,{1.6-0.54*\o}) {};
    \node[bits] at (#1+3.0,{1.6-0.54*\o}) {$\color{blue!60!black}\bl$}; \node[bits] at (#1+3.3,{1.6-0.54*\o}) {$\color{orange!85!black}\o$};
  }
  \node[VL] at (#1+0.8,0.12) {$v_3$: #4};
  \node[VL] at (#1+3.05,0.6) {$v_5$: #5};
}
\begin{tikzpicture}
  \cfiflippanel{0}{5}{0}{even}{\textcolor{red!70!black}{odd (twisted)}}
  \draw[->, thick, black!60] (3.75,1.6) -- node[above, VL] {flip $\set{v_3,v_5}$} node[below=1pt, font=\footnotesize, text=black] {$\isom$} (5.25,1.6);
  \cfiflippanel{5.45}{3}{1}{\textcolor{red!70!black}{odd (twisted)}}{even}
  \node[OD] at (0.4,-0.35) {}; \node[VL, right=3pt] at (0.45,-0.35) {odd vertex (twisted)};
  \draw[HL, shorten <=0pt, shorten >=0pt] (2.95,-0.35) -- (3.45,-0.35); \node[VL, right=3pt] at (3.5,-0.35) {flipped edge and its bits};
  \draw[BE] (6.25,-0.35) -- (6.75,-0.35); \node[VL, right=3pt] at (6.8,-0.35) {$E$-edges on $\set{v_3,v_5}$};
\end{tikzpicture}
\caption{"Flipping" the edge $\set{v_3,v_5}$, an "isomorphism" from $\struc[2]$, "twisted" at $v_5$ (left), to the "CFI structure" "twisted" at $v_3$ (right); only the highlighted "bits" change, at both ends of the edge, so all $E$-edges stay. The tables list the "elements" over $v_3$ and $v_5$ with their "bits" (colors as in \cref{fig:cfi-example}).}
\label{fig:cfi-flip}
\Description{Two panels side by side, joined by an arrow labeled flip v3 v5 and the isomorphism sign. Each panel shows on top the five vertices v1 to v5 of the square of a path, with gray edges between neighbors and arcs between vertices two apart; the arc from v3 to v5 is highlighted. In the left panel v5 has a red rim and the label twisted below its name, in the right panel v3. Below, a table of the eight elements of v3, one per row, with their bits on the edges to v1, v2, v4 (gray) and v5 (blue), and a table of the two elements of v5 with their bits on the edges to v3 (blue) and v4 (orange); the blue columns are highlighted. The tables lie on gray backgrounds, as the gadgets of Figure 2. Blue arrows lead from each element of v3 to the element of v5 with the same blue bit. Left: v3 is even and v5 odd. Right: the bits on v1, v2 and v4 are the same in every row, the blue bits are inverted in both tables, and the arrows are the same; v3 is odd and v5 even. A key below explains the red rim (odd vertex, the twist), the highlight (flipped edge and its bits) and the blue arrows (E-edges on v3 v5).}
\end{figure}

\noindent
By \cref{lem:dimension-sep}, $\struc$ and $\struc[2]$ are not "isomorphic", although, by \cref{lem:cfi-twist}, $\struc[2]$ is "isomorphic" to the "CFI structure" "twisted" at any "vertex" of the component of $u^{\ast}$.
\Cref{fig:cfi-flip} shows one flip, which moves the "twist" from $v_5$ to $v_3$ in the "CFI structures" of \cref{fig:cfi-example}.

\restatestatement{lem:twist}{sec:dimension}

\begin{proof}[Proof of \cref{lem:twist}]
We describe the partial isomorphisms in $\twistmaps$ in these terms.
Moving the "twist" from $u^{\ast}$ to $u$ along a walk "flips" each edge as often as the walk traverses it, so the resulting map is $\cfiiso{\sigma}$ for the map $\sigma$ that is $1$ exactly on the edges that the walk traverses an odd number of times; for a walk from $u^{\ast}$ to $u$, $\cfibd{\sigma} = \unitat{u^{\ast}} + \unitat{u}$, and every such $\sigma$ arises from a walk, as $G$ is connected.
Let $\sigma \in \mathbb{F}_2^{F}$ with $\cfibd{\sigma} = \unitat{u^{\ast}} + \unitat{u}$.
By \cref{lem:cfi-twist}, $\cfiiso{\sigma}$ is an "isomorphism" from $\struc$ to $\cfi{\unitat{u^{\ast}} + \unitat{u}}$, which has the same "elements" and the same "relation" as $\struc[2]$ at all "base vertices" other than $u$.
Likewise, $\cfiiso{\sigma}$ is an "isomorphism" from $\struc[2] = \cfi{\unitat{u^{\ast}}}$ to $\cfi{\unitat{u}}$, the "CFI structure" "twisted" at $u$.
Thus $\cfiiso{\sigma}$ is an "isomorphism" from $\cfidel{\struc}{u}$ to $\cfidel{\struc[2]}{u}$, which proves \cref{lem:twist}.
\end{proof}

\noindent
Thus the partial isomorphisms in $\twistmaps$ with "twist" $u$ are the maps $\cfiiso{\sigma}$ on $\cfidel{\struc}{u}$ with $\cfibd{\sigma} = \unitat{u^{\ast}} + \unitat{u}$, and $\twistmaps$ contains $\cfiiso{0}$ on $\cfidel{\struc}{u^{\ast}}$, with "twist" $u^{\ast}$.
A partial isomorphism in $\twistmaps$ determines $u$, the only "base vertex" outside its domain.
\section{Proof of \cref{lem:matched}: Terms Do Not Distinguish the CFI Structures}\label{app:dimension}

We prove \cref{lem:matched}, the main step of the proof of \cref{thm:dimension} outlined in \cref{sec:twist}.
The proof uses the notation of \cref{app:cfi-sep,app:cfi-maps}; \cref{app:cfi-move} shows how the "twist" of a partial isomorphism in $\twistmaps$ moves.
\Cref{app:cfi-game} gives a strategy for "Duplicator" along a long path.
\Cref{app:cfi-proof} finds such a path, because $k-2$ "vertices" do not separate $G$, and proves \cref{lem:matched} by induction over "terms@@Ops", with a new game for each "operator@@CFI".

\subsection{Moving the twist}\label{app:cfi-move}
\AP
For $U \subseteq V$, we write $\intro*\gdel{G}{U}$ for the \intro[induced subgraph]{subgraph of $G$ induced} on $V \setminus U$.
The proof uses one property of $G$.
If $\card{U} \le k-2$, the "vertices" of $V \setminus U$, in increasing order of their indices, form a path of $\gdel{G}{U}$, since two consecutive ones have indices that differ by at most $\card{U}+1 \le k-1$ and are therefore adjacent.

\begin{lemma}[Moving the "twist"]\label{lem:cfi-move}
Let $\pi \in \twistmaps$ with "twist" $u$, let $U \subseteq V \setminus \set{u}$, and let $u'$ lie in the connected component of $\gdel{G}{U}$ that contains $u$.
Then some $\pi' \in \twistmaps$ with "twist" $u'$ agrees with $\pi$ on all "elements" with "base vertex" in $U$.
\end{lemma}

\begin{proof}
Let $\pi$ be such an $\cfiiso{\sigma}$ on $\cfidel{\struc}{u}$, let $U \subseteq V$ with $u \notin U$, and let $u'$ be a "vertex" of the component of $\gdel{G}{U}$ that contains $u$.
Let $\sigma' = \sigma + \unitat{e_1} + \dots + \unitat{e_\ell}$ for the edges $e_1,\dots,e_\ell$ of a path from $u$ to $u'$ inside this component.
Then $\cfibd{\sigma'} = \unitat{u^{\ast}} + \unitat{u'}$ by \cref{lem:cfi-twist}, and $\sigma'$ agrees with $\sigma$ on all edges at "vertices" of $U$, since the path avoids $U$.
So $\cfiiso{\sigma'}$ agrees with $\cfiiso{\sigma}$ on the "elements" with "base vertex" in $U$.
\end{proof}

\noindent
\Cref{lem:cfi-move} is the heart of the proof of \cref{thm:dimension}.
Think of $U$ as the "vertices" inspected so far, by a tuple or by the "quantifiers" of a "formula"; over $U$, $\pi$ relates $\struc$ and $\struc[2]$.
\Cref{lem:cfi-move} replaces $\pi$ by a partial isomorphism in $\twistmaps$ whose "twist" is any "vertex" of the component of $u$ in $\gdel{G}{U}$, without changing $\pi$ over $U$, so whatever "vertex" is inspected next, $\pi$ can first be replaced by a partial isomorphism in $\twistmaps$ that is defined there.

\subsection{Duplicator's strategy}\label{app:cfi-game}
We use the "EF game" of \cref{sec:twist}~\cite[\S2.2]{ebbinghausFiniteModelTheory1995}.

\begin{lemma}["Duplicator"'s strategy, cf.~{\cite[Lemma~5.7]{rossmanEquiRankHomomorphismPreservation2025}}]\label{lem:duplicator}
Let $\struc$, $\struc[2]$ and $\twistmaps$ be as in \cref{sec:twist}, and let $q \ge 0$.
Expand $\struc$ and $\struc[2]$ by $(k-2)$-ary "relations" $X_1,\dots,X_p$ such that $\bar c \in X_i^{\struc} \Leftrightarrow \pi(\bar c) \in X_i^{\struc[2]}$ for all $i$, all $\pi \in \twistmaps$ and all $(k-2)$-tuples $\bar c$ at which $\pi$ is defined.
Let $\pi_0 \in \twistmaps$ with "twist" $u_0$, let $\bar a$ be a tuple of "elements" of $\struc$ at which $\pi_0$ is defined, and let $U_0$ be the set of their "base vertices".
If some path of $\gdel{G}{U_0}$ with at least $2^q$ "vertices" contains $u_0$, then $\bar a$ and $\pi_0(\bar a)$ satisfy the same "formulas" of "quantifier rank" at most $q$ in the expanded "structures".
\end{lemma}

\begin{proof}
We give a "winning strategy" for "Duplicator" in the $q$-round "EF game" from $(\bar a,\pi_0(\bar a))$.
After $i$ "rounds@@EF", let $U_i$ be the set of "base vertices" of the picked "elements", including the entries of $\bar a$.
"Duplicator" maintains some $\pi_i \in \twistmaps$ with "twist" $u_i$ such that
\begin{itemize}
\item every picked pair, including the initial ones, is $(c,\pi_i(c))$; and
\item $u_i$ lies on a path $Q_i$ of $\gdel{G}{U_i}$ with at least $2^{q-i}$ "vertices".
\end{itemize}
This holds for $i = 0$ by assumption.

In "round@@EF" $i+1$, let $v$ be the "base vertex" of the "element" picked by "Spoiler", in either "structure".

\proofcase{$v$ is not on $Q_i$}
Let $\pi_{i+1} \defeq \pi_i$, $u_{i+1} \defeq u_i$ and $Q_{i+1} \defeq Q_i$, which is still a path of $\gdel{G}{(U_i \cup \set{v})}$.

\proofcase{$v$ is on $Q_i$}
Removing $v$ splits $Q_i$ into at most two paths, and the longer one, $Q_{i+1}$, has at least $\lceil (2^{q-i}-1)/2 \rceil = 2^{q-i-1}$ "vertices" (\cref{fig:twist-game}).
It is a path of $\gdel{G}{(U_i \cup \set{v})}$.
Let $u_{i+1}$ be any "vertex" of $Q_{i+1}$.
It is joined to $u_i$ by a subpath of $Q_i$, which avoids $U_i$, so by \cref{lem:cfi-move} some $\pi_{i+1} \in \twistmaps$ with "twist" $u_{i+1}$ agrees with $\pi_i$ on the "elements" over $U_i$.

In both cases $v \ne u_{i+1}$, so $\pi_{i+1}$ is defined at the "elements" over $v$, and "Duplicator" answers $\pi_{i+1}(c)$ to $c$ in $\struc$, and $\pi_{i+1}^{-1}(d)$ to $d$ in $\struc[2]$.
The earlier pairs lie over $U_i$, where $\pi_{i+1}$ agrees with $\pi_i$, so the invariant holds after $i+1$ "rounds@@EF".

After $q$ "rounds@@EF", all picked pairs are $(c,\pi_q(c))$ for the map $\pi_q$, a "partial isomorphism" from $\struc$ to $\struc[2]$ defined at all of them, so they preserve "equality" and $E$.
Any $k-2$ picked "elements", with repetitions and in any order, form a tuple $\bar c$ at which $\pi_q$ is defined, so the picked pairs also preserve each $X_i$.
Hence they form a "partial isomorphism" of the expanded "structures", and "Duplicator" wins.
\end{proof}

\subsection{Induction over terms}\label{app:cfi-proof}
As in \cref{sec:dimension}, the game is restarted for every "operator@@CFI", from the $k-2$ pairs of the two tuples alone. This is possible because the values of the arguments are $(k-2)$-ary "relations" preserved by every partial isomorphism in $\twistmaps$.

\restatestatement{lem:matched}{sec:dimension}

\begin{proof}
We use induction on $\termA = g(\termA_1,\dots,\termA_p)$ (with $p = 0$ for an "operator@@CFI" without arguments).
Expand $\struc$ and $\struc[2]$ by interpreting $X_i$ as $\sem{\termA_i}^{\struc}$ and $\sem{\termA_i}^{\struc[2]}$, respectively.
By the induction hypothesis, $\bar c \in X_i^{\struc} \Leftrightarrow \pi(\bar c) \in X_i^{\struc[2]}$ for all $i$, all $\pi \in \twistmaps$ and all $(k-2)$-tuples $\bar c$ at which $\pi$ is defined.
Let $\pi \in \twistmaps$ with "twist" $u_0$ be defined at the entries of $\bar a$.
Let $U_0$ be the set of "base vertices" of the entries of $\bar a$.
As $\card{U_0} \le k-2$, the "vertices" of $V \setminus U_0$ in increasing order form a path of $\gdel{G}{U_0}$ with at least $L-(k-2) \ge 2^q$ "vertices", and $u_0$ lies on it.
By \cref{lem:duplicator}, $\bar a$ and $\bar b = \pi(\bar a)$ satisfy the same "formulas" of "quantifier rank" at most $q$ in the expanded "structures", in particular $\fml[2]_g$.
So $\bar a \in \sem{\termA}^{\struc}$ iff $\bar b \in \sem{\termA}^{\struc[2]}$.
\end{proof}

\clearpage
\appendixgroup{sec:eval}
\section{Proof of \cref{thm:transfer}: Evaluating \texorpdfstring{$\kCoR{r}$}{CoR\textasciicircum r}}\label{app:eval}
\restatestatement{thm:transfer}{sec:eval}

\begin{proof}
We evaluate $\termA$ bottom-up on the "DAG".
We represent the value of a "node" (outside the "conditions"), a subset of $\univ{\struc}^{r}$, by a Boolean array with $n^{r}$ entries.

\proofcase{"Atoms@@CoR" and Boolean operators}
A "relation atom" $\alpha = \relatom{R}{\bar\imath}$ is filled in from the tuples of $R^{\struc}$ in $\asympO(\len{\alpha}\cdot m + n^{r})$ time, and "diagonals" and Boolean operators take $\asympO(n^{r})$ time.

\proofcase{"Compositions"}
Consider $\gcomp_{\Gamma}(\termB_1,\dots,\termB_{r})$.
Once for each "atom@@CoR" $\alpha$ of a "condition", we list the tuples $(\bar a, c) \in \univ{\struc}^{r+1}$ at which $\alpha$ holds. As all $r+1$ "positions" occur in $\alpha$, each tuple of $\struc$ gives at most one of them, so the list has at most $m + n$ tuples and is computed in $\asympO(\len{\alpha}\cdot m + n)$ time. One radix sort of all these lists numbers the distinct listed tuples, so that we can test in $\asympO(1)$ time whether a listed tuple is in a given list.\footnote{For $r = 1$, the list of the "diagonal" $\cordiag{1}{2}$ consists of the $n$ tuples $(a,a)$.}
We then distinguish the following two cases, depending on whether $\Gamma$ has a "positive literal@@CoR" or only "negative literals@@CoR".

\subproofcase{$\Gamma$ has a "positive literal@@CoR"}
We select the listed tuples of such a "positive literal@@CoR" at which $\Gamma$ holds, once for each "condition", in $\asympO(m + n)$ time per "literal@@CoR" of $\Gamma$; every "witness" $c$ at $\bar a$ has $(\bar a, c)$ among them. We then check $\upd{\bar a}{i}{c} \in \sem{\termB_i}^{\struc}$ for all $i$ at the selected tuples, in $\asympO(n^{r} + (r+1)(m + n))$ time.

\subproofcase{$\Gamma$ has only "negative literals@@CoR"}
We merge the lists of the "atoms@@CoR" $\alpha$ with $\corcompl{\alpha} \in \Gamma$ without repetitions, once for each "condition", in $\asympO(m + n)$ time per "negative literal@@CoR" of $\Gamma$; $\Gamma$ fails exactly at the tuples of the merged list, which has at most $(r+1)^{r+1} m + n$ tuples, as one tuple of $\struc$ gives at most $(r+1)^{r+1}$ tuples $(\bar a, c)$. We compute $\MP_{r}(\sem{\termB_1}^{\struc},\dots,\sem{\termB_{r}}^{\struc})(\bar a)$, the number of $c$ with $\upd{\bar a}{i}{c} \in \sem{\termB_i}^{\struc}$ for all $i$, for all $\bar a$ in $\asympO(n^{\omegak{r}})$ time, and the number of such $c$ with $(\bar a, c)$ in the merged list by one scan of the list, in $\asympO((r+1)((r+1)^{r+1} m + n))$ time. Then $\bar a$ is in the value iff the former number exceeds the latter.

\proofcase{"Duals"}
They reduce to "compositions" with the same "condition" by "complement": $\gcompdual_{\Gamma}(\termB_1,\dots,\termB_{r}) \semeq \corcompl{\gcomp_{\Gamma}(\corcompl{\termB_1},\dots,\corcompl{\termB_{r}})}$.
The "complements" of the arrays take $\asympO(n^{r})$ time.

In total, each "node" takes $\asympO(n^{\omegak{r}})$ time, as $n^{r} \le n^{\omegak{r}}$. A "composition" with a "condition" takes $\asympO((r+1)((r+1)^{r+1} m + n))$ more time, that is, $\asympO((r+1)^{r+1} m + n)$ time for each of its $r+1$ edges, which the "size" $\len{\termA}$ counts; selecting and merging take $\asympO(m + n)$ time per edge to a "literal@@CoR" of a "condition"; the list of the "atom@@CoR" $\alpha$ of a "literal@@CoR" $\alpha$ or $\corcompl{\alpha}$ of a "condition" and its part of the radix sort take $\asympO(\len{\alpha}\cdot (m + n))$ time, as the sort takes $\asympO(r+1)$ time per listed tuple and $r+1 \le \len{\alpha}$; and a "relation atom" $\alpha$ outside the "conditions" takes $\asympO(\len{\alpha}\cdot m)$ time. As $n \le n^{\omegak{r}}$, the total is $\asympO(\len{\termA}\cdot(n^{\omegak{r}} + (r+1)^{r+1} m))$.
\end{proof}

\clearpage
\pagenumbering{roman}
\printcontents

\end{document}